\documentclass[preprint,12pt]{elsarticle}

\usepackage{lmodern}
\usepackage{amssymb}
\usepackage{amsmath}
\usepackage{graphicx}      
\usepackage{multirow}      
\usepackage{booktabs}      
\usepackage{subcaption}
\usepackage{xcolor}
\usepackage{bm}
\usepackage{hyperref}
\usepackage{pgfplots}
\pgfplotsset{compat=1.18}
\journal{}
\hypersetup{hidelinks}
\AtBeginDocument{\lefthyphenmin=2\righthyphenmin=3\relax}
\begin{document}

\begin{frontmatter}

\title{A zoned non-stationary cross-correlated random field for stochastic phase-field fracture of surface-weakened brittle materials}

\author[address1]{Yanpeng Gong}
\ead{yanpeng.gong@bjut.edu.cn}
\author[address1]{Yuzhe Zhang}
\author[address1]{Zhen Wang\corref{mycorrespondingauthor}}
\ead{zhen.wang@bjut.edu.cn}
\address[address1]{Department of Mechanics, Beijing University of Technology, Beijing, 100124, China}

\cortext[mycorrespondingauthor]{Corresponding author}

\begin{abstract}
Stationary random fields commonly used in stochastic phase-field fracture
models cannot represent the depth-dependent material statistics associated
with surface damage in brittle solids. This work extends the stochastic
phase-field cohesive zone model by introducing a zoned, non-stationary,
cross-correlated random field for tensile strength and fracture energy.
Partition-of-unity weight functions are used to interpolate the statistical
parameters in log space, allowing the marginal distributions to vary
continuously with depth while preserving the stationary correlation
structure of the underlying standardized Gaussian fields. The formulation
enables surface weakening to be characterized independently of the
loading-induced stress gradient and retains the original Karhunen--Lo\`{e}ve
basis without requiring a mesh conforming to the zone boundaries.
Three-point bending experiments and Monte Carlo simulations are conducted on
aluminum nitride ceramics and aluminosilicate glass. The predicted flexural
strength distributions and Weibull parameters agree well with the
experimental results for both materials. For glass, incorporating surface
weakening while keeping the core statistics fixed brings the predicted mean
and standard deviation of flexural strength closer to the measured values.
The model also captures the variability in crack initiation locations around
midspan and qualitatively reproduces the observed crack deflection in glass.
\end{abstract}


\end{frontmatter}

\section{Introduction}
\label{sec:introduction}

Nominally identical glass and ceramic specimens can differ in both
flexural strength and the location of crack initiation. In aluminum
nitride (AlN) ceramics, which combine high strength with high thermal
conductivity~\cite{baek2022aln}, variations in the size and location of
internal defects contribute to the scatter in flexural
strength~\cite{okuma2024synchrotron,wang2024aln}. Modeling how these
defects influence crack initiation and growth requires a spatial
description of fracture resistance~\cite{rohracker2026efficient}.
In machined glass, flaws may be concentrated near the surface. Random
fluctuations in fracture resistance can then coexist with a systematic
decrease in strength toward the surface.

Phase-field models describe crack initiation, growth and branching
without explicitly tracking crack
surfaces~\cite{wang2026cmame,gong2024thermomechanical,hageman2026ice,Su2026cs,Ren2024CS,Kumar2020jmps}.
Griffith's energy criterion~\cite{griffith1921vi} balances the energy
released by crack extension against the energy required to create new
crack surfaces. Francfort and Marigo~\cite{Francfort_Marigo1998} formulated
quasistatic brittle fracture as an energy minimization problem subject
to crack irreversibility. Using the regularization of Ambrosio and
Tortorelli~\cite{AmbrosioTortorelli1990}, Bourdin et al.~\cite{Bourdin2000}
approximated the crack surface energy by a volume integral involving a
continuous phase field and its gradient. The regularization length controls
the width of the resulting diffuse crack band~\cite{Bourdin2008}.

Miehe et al.~\cite{Miehe2010} developed a thermodynamically consistent
variational formulation and a multifield finite element implementation.
Borden et al.~\cite{borden2012} extended the approach to dynamic brittle
fracture. Wu~\cite{Wu2017jmps} incorporated cohesive softening into the
phase-field framework. In the phase-field cohesive zone model (PF-CZM)
used here, the tensile strength $f_{\mathrm{t}}$ sets the peak traction,
and the fracture energy $G_{\mathrm{f}}$ equals the area under the
traction--separation curve. Applications of phase-field models include
mixed-mode fracture, Hertzian indentation and fracture in porous
materials~\cite{Wang2020cmame,wu2022hertzian,su2023ijss}. In electronic
packaging, thermomechanical formulations have been used to study crack
growth in porous sintered silver~\cite{gong2025sintered} and damage due to
thermal expansion mismatch in through-glass via
structures~\cite{gong2026variational}.

Resolving the diffuse crack band with a uniformly fine mesh
is costly in Monte Carlo (MC) simulations because each realization
requires a separate fracture analysis. Adaptive mesh refinement reduces
this cost by concentrating degrees of freedom near evolving cracks. In topology optimization for
brittle fracture resistance, Zhang et al.~\cite{Zhang2024adaptive} refined
both the analysis and design meshes to resolve cracks and structural
boundaries. Kiran et al.~\cite{Kiran2025adaptive} and Nguyen-Thanh
et al.~\cite{NguyenThanh2026adaptive} used the phase field and its gradient
to guide local refinement in simulations of electromechanical fracture in
homogeneous and functionally graded piezoceramics, respectively. For the
three-point bending simulations in this study, we use a fixed mesh
refined locally near midspan so that all realizations for a given
specimen geometry share the same integration points.

With the mesh fixed, variability among specimens enters our
simulations through the material properties assigned to these points.
Previous studies have examined how heterogeneity affects crack
paths~\cite{nguyen2016complex}, how uncertainty in material parameters
affects damage evolution~\cite{barros2021integrated} and how to ensure
mesh objectivity in stochastic fracture simulations~\cite{gorgogianni2022jmps}.
At the microstructural scale, Noii et al.~\cite{noii2022probabilistic}
used MC sampling to study fracture in solids containing randomly
distributed inclusions and voids. At the continuum scale, Hai et al.~\cite{hai2022modeling} modeled
tensile fracture in quasi-brittle materials using a stochastic phase-field model.
Wu et al.~\cite{Wu2023} represented $f_{\mathrm{t}}$ and $G_{\mathrm{f}}$
as cross-correlated random fields in the PF-CZM and examined the relation
between the phase-field length scale and the correlation length.

In a stationary random field, local properties fluctuate from
point to point, but each property has the same marginal distribution
at every depth. This assumption can be restrictive when scratches
and subsurface damage are concentrated near a machined
surface~\cite{he2022humidity,pan2024assessment,yin2018subsurface}. In glass,
edge flaws and surface scratches can reduce the load required for
fracture~\cite{wang2026edge,pan2024scratch}. Machining can also introduce
residual stresses in ceramics~\cite{johnson1986residual}. Here, surface weakening
refers specifically to a reduction in local fracture resistance due to
surface damage.

Experiments on glass have mapped the sizes and locations of
surface flaws~\cite{wereszczak2014method,Tekseth2023APL} and shown that
the failure load in bending depends on the location of a
scratch~\cite{pan2024assessment}. In three-point bending, the tensile
stress is highest at the lower surface, where machining damage may also
reduce the local tensile strength. The initiation site alone therefore
cannot distinguish the effects of the stress and strength gradients. A separately calibrated stationary field may reproduce the
measured flexural strength distribution without representing a strength
gradient. A zoned field allows us to vary the surface properties
while holding the core statistics fixed and to examine how the stress
distribution affects the competition between surface and internal
crack initiation.

We extend the stochastic PF-CZM of Wu et al.~\cite{Wu2023} by
introducing a zoned, non-stationary, cross-correlated random field.
For both $f_{\mathrm{t}}$ and $G_{\mathrm{f}}$, partition-of-unity
weights interpolate the log-space mean and standard deviation across
layers.
The marginal distributions of both properties thus vary continuously
with depth, while the underlying standardized Gaussian fields retain
their stationary correlation structure and Karhunen--Lo\`{e}ve basis.
The formulation accommodates an arbitrary number of layers
$N_{\mathrm{L}}$ without requiring a mesh that conforms to their
boundaries. For identical layer statistics, it reduces to the stationary
model of Ref.~\cite{Wu2023}.

We compare flexural strength distributions and fitted Weibull
parameters from three-point bending tests and MC simulations of AlN
ceramic and aluminosilicate glass. We use a stationary field for AlN.
For glass, the zoned model assigns one set of statistical parameters to
the core and another to the two surface layers. To quantify the effect
of the prescribed surface weakening, we compare this model with a
stationary control that uses the core statistics throughout the glass
specimen.
The comparison with the glass experiments is quantitative for
the distribution of crack initiation offsets from midspan and
qualitative for crack deflection.

Section~\ref{sec:model} presents the stochastic PF-CZM and the construction
of the zoned random field. Section~\ref{sec:results} describes the experiments
and numerical results. Section~\ref{sec:conclusion} summarizes the findings.

\section{Stochastic phase-field model}
\label{sec:model}

We first describe the PF-CZM for prescribed local values of tensile strength and
fracture energy. We then introduce a stationary random field for these two properties
and extend it to account for systematic variations with depth.

\subsection{Phase-field cohesive zone model}
\label{sec:pfczm}

\begin{figure}[htbp]
  \centering
  \begin{subfigure}[b]{0.48\textwidth}
    \centering
    \includegraphics[trim={1.6bp 2.3bp 4.2bp 1.45bp},clip,width=0.575\textwidth]{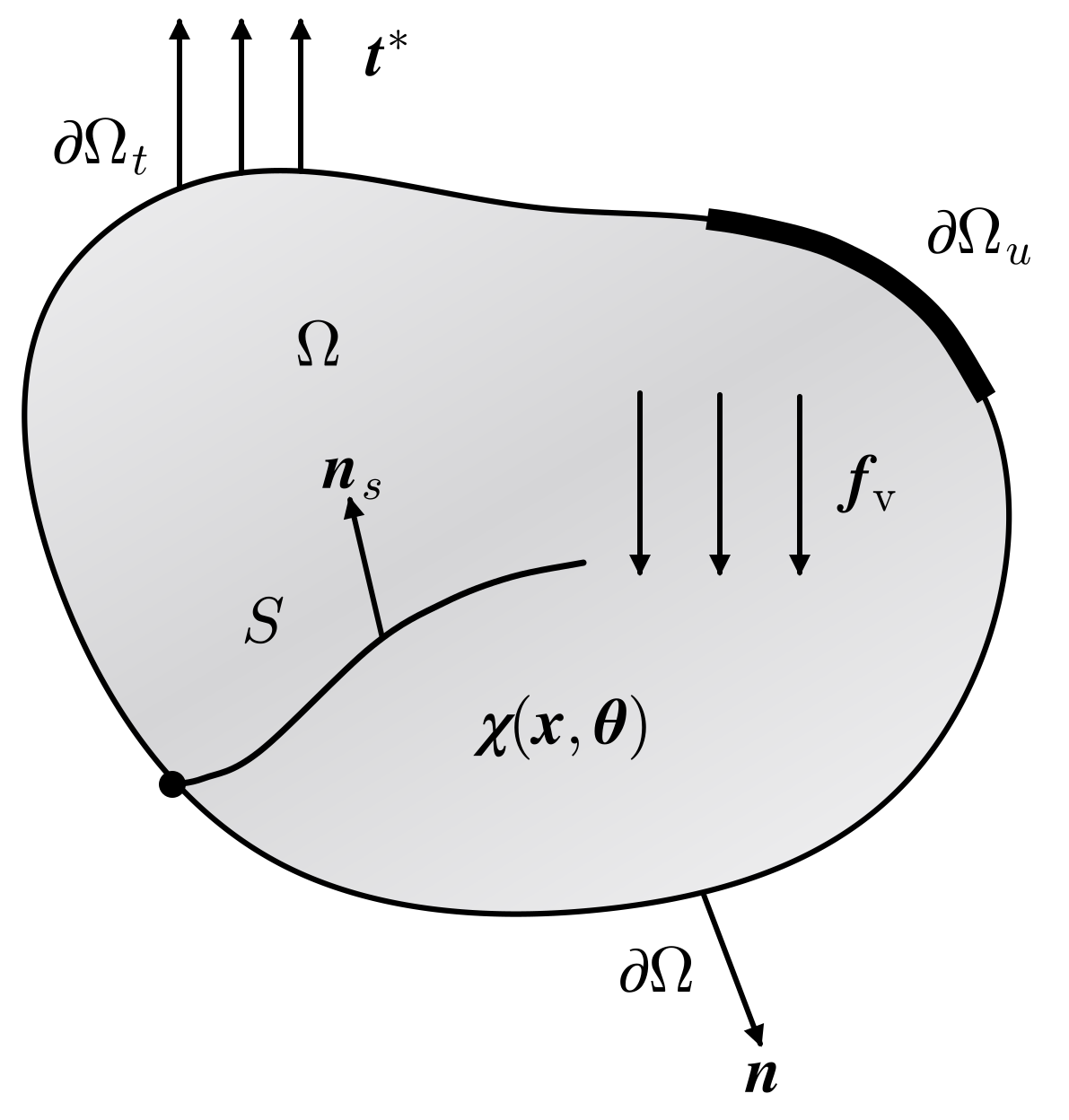}
    \caption{A solid with sharp cracks}
    \label{fig:solid_sharp}
  \end{subfigure}
  \hfill
  \begin{subfigure}[b]{0.48\textwidth}
    \centering
    \includegraphics[width=0.93\textwidth]{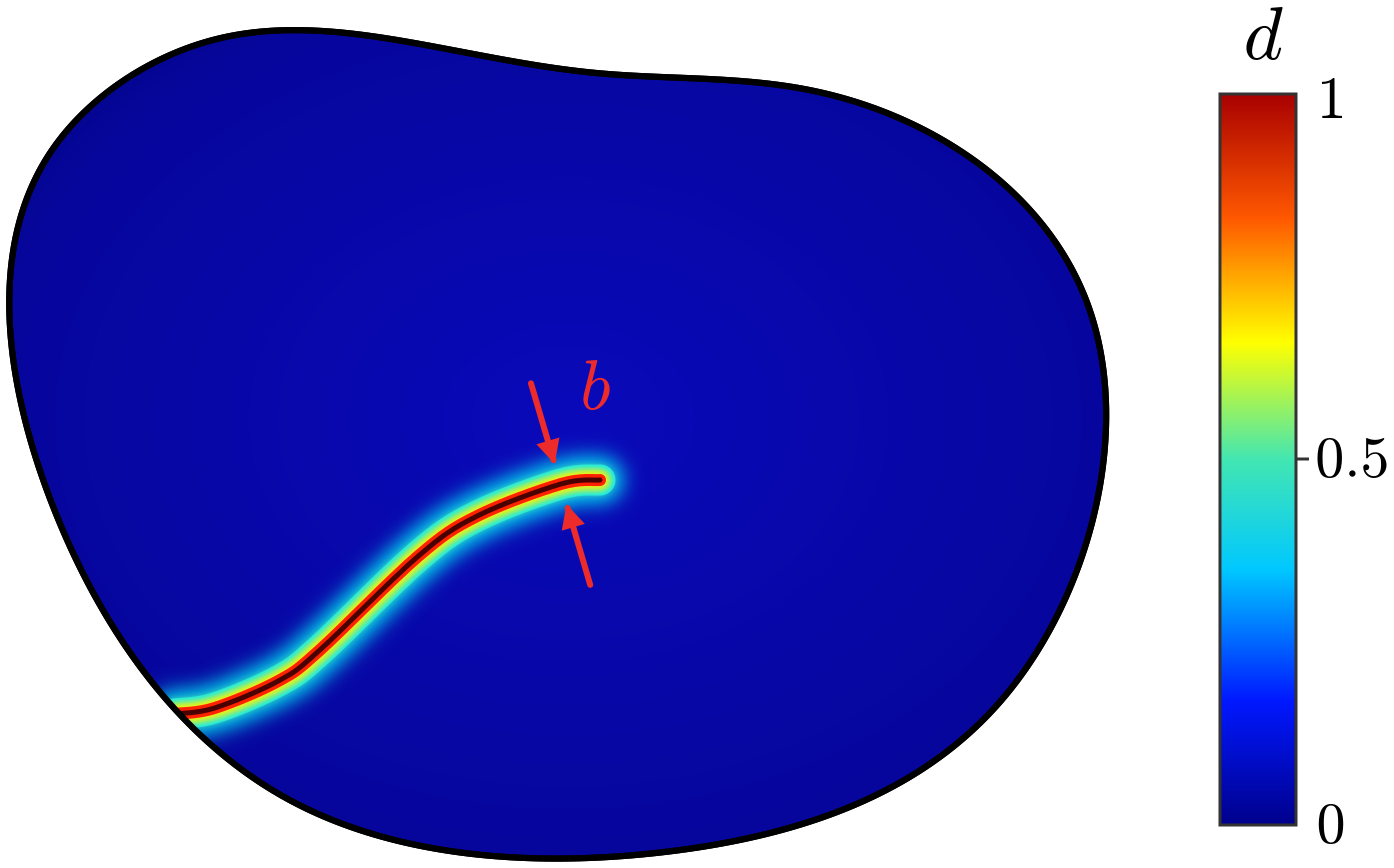}
    \caption{A solid with geometrically regularized cracks}
    \label{fig:solid_regularized}
  \end{subfigure}
\caption{A cracking solid with spatially random properties $\boldsymbol{\chi}(\boldsymbol{x},\boldsymbol{\theta})$: (a) a sharp crack $S$ and (b) its geometric regularization.}
  \label{fig:cracking_solid}
\end{figure}

Let $\Omega \subset \mathbb{R}^{n_{\mathrm{dim}}}$ denote the reference
configuration of the solid shown in Fig.~\ref{fig:solid_sharp}. Its external
boundary $\partial\Omega$ has outward unit normal $\boldsymbol{n}$.
The body force (per unit volume) $\boldsymbol{f}_\mathrm{v}$ is distributed over the whole domain $\Omega$, and the prescribed tractions $\boldsymbol{t}^*$ are applied on the part of the boundary
$\partial\Omega_t \subset \partial\Omega$. The deformation of the solid is described by the
displacement field $\boldsymbol{u}(\boldsymbol{x})$ and the (infinitesimal) strain field
$\boldsymbol{\epsilon}(\boldsymbol{x}) := \nabla^{\mathrm{sym}}\boldsymbol{u}(\boldsymbol{x})$,
where $\nabla^{\mathrm{sym}}(\cdot)$ is the symmetric gradient operator with respect to the
spatial coordinate $\boldsymbol{x}$. To ensure well-posedness of the boundary value problem,
the prescribed displacements $\boldsymbol{u}^*$ are imposed on the complementary boundary
$\partial\Omega_u = \partial\Omega \backslash \partial\Omega_t$. Let $S$ denote the union of the sharp crack surfaces in the solid and
$\boldsymbol{n}_S$ the local unit normal to $S$.

In the phase-field description, the sharp crack $S$ is replaced by a diffuse
band $\mathcal{B} \subset \Omega$ (Fig.~\ref{fig:solid_regularized}). The damage field
$d(\boldsymbol{x}): \mathcal{B} \rightarrow [0,1]$ localizes in this
band~\cite{Bourdin2008,Miehe2010} and satisfies the irreversibility condition
$\dot{d}(\boldsymbol{x}) \geq 0$, where the dot denotes a time derivative.
The length scale $b$ controls the band width, with the sharp crack recovered
as $b \rightarrow 0$. We denote the outer boundary of the band by
$\partial\mathcal{B}$ and its outward unit normal by $\boldsymbol{n}_{\mathcal{B}}$.

Under purely mechanical loading, the governing equations are
\begin{subequations}\label{eq:governing}
\begin{align}
  \begin{cases}
    \nabla \cdot \boldsymbol{\sigma} + \boldsymbol{f}_\mathrm{v} = \boldsymbol{0} & \text{in } \Omega \\
    \boldsymbol{\sigma} \cdot \boldsymbol{n} = \boldsymbol{t}^* & \text{on } \partial\Omega_t
  \end{cases} \label{eq:governing_a}\\[4pt]
  \begin{cases}
    \nabla \cdot \boldsymbol{q} + Q \leq 0 & \text{in } \mathcal{B} \\
    \boldsymbol{q} \cdot \boldsymbol{n}_{\mathcal{B}} \geq 0 & \text{on } \partial\mathcal{B}
  \end{cases} \label{eq:governing_b}
\end{align}
\end{subequations}
where the crack phase-field flux vector $\boldsymbol{q}$ and the source term $Q$ are given by
\begin{equation}\label{eq:flux}
  \boldsymbol{q} = \frac{2b}{c_\alpha} G_{\mathrm{f}} \nabla d, \qquad
  Q = -\bar{Y}\, \frac{\mathrm{d}\omega(d)}{\mathrm{d}d}
      - \frac{G_{\mathrm{f}}}{c_\alpha b}\, \frac{\mathrm{d}\alpha(d)}{\mathrm{d}d}
\end{equation}
Here $G_{\mathrm{f}}$ is the fracture energy, $\bar{Y}$ the crack driving force, $\alpha(d)$
the geometric crack function, $\omega(d)$ the damage function, and
$c_\alpha = 4\int_0^1 \sqrt{\alpha(d)}\,\mathrm{d}d$. The isotropic model~\cite{Wu2020cmame} is
adopted, i.e.,
\begin{equation}\label{eq:isotropic}
  \boldsymbol{\sigma} = \omega(d)\,\bar{\boldsymbol{\sigma}}, \qquad
  \bar{Y} = \frac{1}{2E_0}\langle \bar{\sigma}_1 \rangle^2
\end{equation}
where $\bar{\boldsymbol{\sigma}} = \mathbb{C}_0 : \boldsymbol{\epsilon}$ is the effective stress
tensor, $\mathbb{C}_0$ the fourth-order elasticity tensor, $E_0$ the Young's modulus of the
material, and $\bar{\sigma}_1$ the major principal value of the effective stress
$\bar{\boldsymbol{\sigma}}$; the Macaulay brackets are defined as $\langle x \rangle = \max(x,0)$.

As damage increases, the degradation function $\omega(d)$ decreases monotonically
and the geometric crack function $\alpha(d)$ increases monotonically.
We use the following forms~\cite{Wu2017jmps,Wu2018cmame}
\begin{equation}\label{eq:alpha_omega}
  \begin{cases}
    \alpha(d) = 2d - d^2 \\[4pt]
    \omega(d) = \dfrac{(1-d)^p}{(1-d)^p + a_1 d \cdot P(d)}
  \end{cases}
  \quad P(d) = 1 + a_2 d + a_3 d^2
\end{equation}
We adopt the linear traction--separation law $\sigma(w) = f_{\mathrm{t}}\max\!\big(1 - \tfrac{f_{\mathrm{t}}}{2G_{\mathrm{f}}}\,w,\,0\big)$. The corresponding parameters in Eq.~\eqref{eq:alpha_omega} are $p = 2$, $a_2 = -1/2$, $a_3 = 0$, and $a_1 = \frac{4}{\pi}\,\frac{\ell_{\mathrm{ch}}}{b}$, where the Irwin characteristic length $\ell_{\mathrm{ch}} := E_0 G_{\mathrm{f}} / f_{\mathrm{t}}^2$ is related to the length of the fracture process zone and $f_{\mathrm{t}}$ is the tensile strength of the material.

\subsection{Cross-correlated bivariate random field of the mechanical fracture properties}
\label{sec:randomfield}

The tensile strength $f_{\mathrm{t}}$ governs crack initiation, while the mode-I
fracture energy $G_{\mathrm{f}}$ determines the energy dissipated per unit area of
crack growth~\cite{Le2016jam,gorgogianni2022jmps}. We allow both properties to
vary in space and keep Young's modulus constant. As a reference, we consider
the stationary bivariate lognormal random field
$\{\boldsymbol{\chi}(\boldsymbol{x},\boldsymbol{\theta});\, \boldsymbol{x} \in \Omega \subseteq
\mathbb{R}^{n_{\mathrm{dim}}}\}$, where $\boldsymbol{\theta}$ is a set of random variables and
$n_{\mathrm{dim}} = 1,2,3$ is the geometrical dimension of $\Omega$.

At each point $\boldsymbol{x}_i$, we map the standardized Gaussian fields to
the two physical properties componentwise. For each property, let $F_\chi$
denote its marginal cumulative distribution function (CDF). The
isoprobabilistic transformation reads
\begin{equation}\label{eq:isoprob}
  \boldsymbol{\chi}(\boldsymbol{x},\boldsymbol{\theta})
  = F_\chi^{-1}\!\left[\Phi\!\left(\bar{\chi}(\boldsymbol{x},\boldsymbol{\theta})\right)\right]
\end{equation}
where $\Phi(\cdot)$ is the standard Gaussian CDF and $\bar{\chi}$ is the
corresponding standardized Gaussian field. For the lognormal field
$\boldsymbol{\chi}$, the components of $\tilde{\boldsymbol{\chi}} = \ln\boldsymbol{\chi}$,
namely $\tilde{\chi}_1 = \ln f_{\mathrm{t}}$ and $\tilde{\chi}_2 = \ln G_{\mathrm{f}}$,
are Gaussian with means and variances given by
\begin{equation}\label{eq:lognormal_param}
  \tilde{\mu}_i = \ln\mu_i - \frac{1}{2}\ln\!\left(1+\delta_i^2\right), \qquad
  \tilde{\sigma}_i^2 = \ln\!\left(1+\delta_i^2\right)
\end{equation}
where $\delta_i = \sigma_i/\mu_i\ (i=1,2)$ are the coefficients of variation (CoV) of
$f_{\mathrm{t}}$ and $G_{\mathrm{f}}$, respectively, and $\mu_i$, $\sigma_i$ are their
corresponding mean values and standard deviations.

The standardized Gaussian variable of $\tilde{\chi}_i$ is denoted by $\bar{\chi}_i$, i.e.,
$\bar{\chi}_i = (\tilde{\chi}_i - \tilde{\mu}_i)/\tilde{\sigma}_i$. $\bar{\chi}_i$ has
zero mean and unit standard deviation. The covariance function $C_{\bar{\chi}_i}$ of
$\bar{\chi}_i(\boldsymbol{x})$ is given by
\begin{equation}\label{eq:covariance}
  C_{\bar{\chi}_i}(\boldsymbol{x}_j,\boldsymbol{x}_k)
  = \sigma_{\bar{\chi}_i}(\boldsymbol{x}_j)\,\sigma_{\bar{\chi}_i}(\boldsymbol{x}_k)\,
    R_{\bar{\chi}_i}(\boldsymbol{x}_j,\boldsymbol{x}_k)
  = R_{\bar{\chi}_i}(\tau)
\end{equation}
Because the standardized fields have unit variance, their autocovariance
equals their autocorrelation. Under the assumptions of stationarity and isotropy,
$R_{\bar{\chi}_i}(\tau)$ depends only on the distance
$\tau = |\boldsymbol{x}_j - \boldsymbol{x}_k|$ between two points. We use a Gaussian
autocorrelation function that is differentiable at the origin and separable
in the coordinate directions,
\begin{equation}\label{eq:autocorr}
  R_{\bar{\chi}_i}(\tau)
  = \prod_{n=1}^{n_{\mathrm{dim}}}
    \exp\!\left[-\frac{\pi}{4}\left(\frac{\tau_n}{\ell_n}\right)^{2}\right]
  = \exp\!\left[-\frac{\pi}{4}\left(\frac{\tau}{\ell}\right)^{2}\right]
\end{equation}
where $\tau_n$ is the distance along the spatial direction $1 \leq n \leq n_{\mathrm{dim}}$, and
the correlation length $\ell_n$ characterizes the spatial variation along that direction. In
this work, an identical correlation length $\ell_n = \ell$ is adopted in all~spatial~dimensions.

It is assumed that $\bar{\chi}_1$ and $\bar{\chi}_2$ share the same correlation function
$R_{\bar{\chi}}(\tau)$. Accordingly, the cross-correlated structure can be represented by the
following correlation function matrix $\boldsymbol{C}_R$:
\begin{equation}\label{eq:CR}
  \boldsymbol{C}_R =
  \begin{bmatrix}
    C_{\bar{\chi}_1} & C_{\bar{\chi}_1\bar{\chi}_2} \\
    C_{\bar{\chi}_1\bar{\chi}_2} & C_{\bar{\chi}_2}
  \end{bmatrix}
  =
  \begin{bmatrix}
    C_{\bar{\chi}} & \bar{\rho}_{12}\,C_{\bar{\chi}} \\
    \bar{\rho}_{12}\,C_{\bar{\chi}} & C_{\bar{\chi}}
  \end{bmatrix}
  = C_{\bar{\chi}}\,\boldsymbol{C}_\rho
\end{equation}
with the correlation coefficient matrix $\boldsymbol{C}_\rho$ given by
\begin{equation}\label{eq:Crho}
  \boldsymbol{C}_\rho =
  \begin{bmatrix}
    1 & \bar{\rho}_{12} \\
    \bar{\rho}_{12} & 1
  \end{bmatrix}
\end{equation}
where $\bar{\rho}_{12} \in [-1,1]$ specifies the cross-correlation between the
standardized Gaussian fields $\bar{\chi}_1$ and $\bar{\chi}_2$ in log space.

We generate these fields using the Karhunen--Lo\`{e}ve (K--L)
expansion~\cite{spanos1989jem,phoon2002pem,ghanem2003stochastic}.
For a zero-mean stationary Gaussian field $\bar{\chi}(\boldsymbol{x},\boldsymbol{\theta})$,
the expansion reads
\begin{equation}\label{eq:KL}
  \bar{\chi}(\boldsymbol{x},\boldsymbol{\theta})
  = \sum_{k=1}^{\infty} \sqrt{\lambda_k}\,\zeta_k(\boldsymbol{\theta})\,\phi_k(\boldsymbol{x})
  \approx \sum_{k=1}^{K} \sqrt{\lambda_k}\,\zeta_k(\boldsymbol{\theta})\,\phi_k(\boldsymbol{x})
\end{equation}
where $\boldsymbol{\zeta}(\boldsymbol{\theta}) = \{\zeta_k(\boldsymbol{\theta})\}$
is a set of independent standard Gaussian variables. The eigenvalues $\lambda_k$
and eigenfunctions $\phi_k(\boldsymbol{x})$ of the covariance kernel $C_{\bar{\chi}}$
satisfy the Fredholm integral equation
\begin{equation}\label{eq:fredholm}
  \int C_{\bar{\chi}}(\boldsymbol{x}_i,\boldsymbol{x}_j)\,\phi_k(\boldsymbol{x}_j)\,
  \mathrm{d}\boldsymbol{x}_j = \lambda_k\,\phi_k(\boldsymbol{x}_i)
\end{equation}
where the eigenfunctions $\phi_k$ form an orthogonal basis~\cite{ghanem2003stochastic}.
We retain the $K$ largest eigenvalues and their eigenfunctions such that
$\sum_{k=1}^{K}\lambda_k$ exceeds $98.5\%$ of the trace of the covariance
matrix $C_{\bar{\chi}}$~\cite{vovrechovsky2008}.

The two standardized Gaussian fields $\bar{\chi}_1$ and $\bar{\chi}_2$ are built on the same
K--L basis $\{\lambda_k, \phi_k(\boldsymbol{x})\}$, since they share the same correlation
structure. Their prescribed cross-correlation $\bar{\rho}_{12}$, i.e., the off-diagonal entry of
$\boldsymbol{C}_\rho$ in Eq.~\eqref{eq:Crho}, is imposed directly on the K--L coefficient
vectors. For each realization, two independent standard Gaussian vectors
$\boldsymbol{\zeta}_1,\boldsymbol{\zeta}_{\mathrm{aux}} \sim
\mathcal{N}(\boldsymbol{0},\boldsymbol{I}_K)$ are drawn, and the coefficient vector of the second
field is formed by the linear combination
\begin{equation}\label{eq:zeta_corr}
  \boldsymbol{\zeta}_2 = \bar{\rho}_{12}\,\boldsymbol{\zeta}_1
                       + \sqrt{1-\bar{\rho}_{12}^2}\;\boldsymbol{\zeta}_{\mathrm{aux}},
\end{equation}
which yields zero-mean, unit-variance entries with mutual correlation $\bar{\rho}_{12}$ between
$\boldsymbol{\zeta}_1$ and $\boldsymbol{\zeta}_2$. Substituting $\boldsymbol{\zeta}_1$ and
$\boldsymbol{\zeta}_2$ separately into the K--L expansion~\eqref{eq:KL} gives the two
cross-correlated standardized Gaussian fields $\bar{\chi}_1(\boldsymbol{x})$ and
$\bar{\chi}_2(\boldsymbol{x})$. The cross-correlated bivariate random field of the tensile
strength and fracture energy is then given by
\begin{equation}\label{eq:field_ftGf}
  \boldsymbol{\chi}(\boldsymbol{x},\boldsymbol{\theta}) =
  \begin{Bmatrix} f_{\mathrm{t}}(\boldsymbol{x},\boldsymbol{\theta}) \\
                  G_{\mathrm{f}}(\boldsymbol{x},\boldsymbol{\theta}) \end{Bmatrix}
  \approx
  \begin{Bmatrix}
    \exp\!\left[\tilde{\mu}_1 + \tilde{\sigma}_1\,\bar{\chi}_1(\boldsymbol{x},\boldsymbol{\theta})\right] \\
    \exp\!\left[\tilde{\mu}_2 + \tilde{\sigma}_2\,\bar{\chi}_2(\boldsymbol{x},\boldsymbol{\theta})\right]
  \end{Bmatrix}
\end{equation}

\subsection{Zoned cross-correlated bivariate random field}
\label{sec:zoned}

\subsubsection{Effect of surface flaws and through-thickness gradient}

Scratches and subsurface machining damage can reduce fracture resistance
near the surface of a brittle specimen~\cite{kurkjian2003jns,wereszczak2014method,vandebroek2014}.
In the stationary model of Wu et al.~\cite{Wu2023}, the means and variances
of the fracture properties are independent of depth.
Although the bending stress gradient can favor crack initiation at the
tensile surface even in a stationary random field, such a field cannot
represent distinct probability distributions of tensile strength in the
surface layers and the core. This limitation motivates the introduction of
a zoned non-stationary random field with depth-dependent
statistical parameters.

\subsubsection{Spatial weight functions and the layered partition}

We partition the specimen into $N_{\mathrm{L}}$ layers through its thickness.
At coordinate $y$, the weights $\{\mathcal{W}_k(y)\}_{k=1}^{N_{\mathrm{L}}}$
specify how much each layer contributes to the local statistics.
We evaluate the weights at each material point, so the mesh need not
conform to the layer boundaries.
For a layer centered at $c_k$ with half-thickness $h_k$ and a transition
length $d_{\mathrm{tr}}>0$, the unnormalized and normalized weights are
\begin{equation}\label{eq:weight_general}
  \tilde{g}_k(y) = \exp\!\left(-\frac{\max\!\left(0,\,|y-c_k|-h_k\right)}{d_{\mathrm{tr}}}\right),
  \qquad
  \mathcal{W}_k(y) = \frac{\tilde{g}_k(y)}{\sum_{j=1}^{N_{\mathrm{L}}}\tilde{g}_j(y)} .
\end{equation}
Equation~\eqref{eq:weight_general} gives continuous, piecewise smooth
weights that sum to unity. Normalization does not in general remove the
changes in slope introduced by the maximum operator at layer boundaries.
Since each $\tilde{g}_k(y)$ is strictly positive, the surface layers
contribute to the local statistics even within the core.

\begin{figure}[htbp]
  \centering
  \includegraphics[trim={1bp 0.8bp 2.2bp 0.6bp},clip,width=0.5\linewidth]{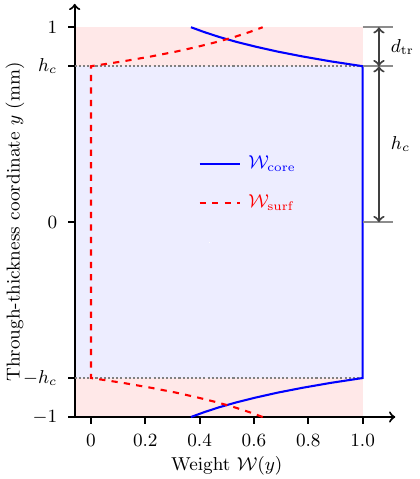}
  \caption{Core and surface weights from Eq.~\eqref{eq:core_surf_weight}
for the illustrative case $h_c=0.8$~mm and $d_{\mathrm{tr}}=0.2$~mm.}
  \label{fig:layered_weight}
\end{figure}

For glass, the two symmetric surface layers share one set of statistical
parameters. We use a different partition of unity to keep the core
statistics fixed as the surface parameters vary. With $y$ measured from
the mid-plane and $h_c$ denoting the core half-thickness, we define
$s(y)=\max(0,|y|-h_c)$ and prescribe the weights as follows.
\begin{equation}\label{eq:core_surf_weight}
  \mathcal{W}_{\mathrm{core}}(y) = \exp\!\left(-\frac{s(y)}{d_{\mathrm{tr}}}\right),
  \qquad
  \mathcal{W}_{\mathrm{surf}}(y) = 1 - \mathcal{W}_{\mathrm{core}}(y) .
\end{equation}
Equations~\eqref{eq:weight_general} and~\eqref{eq:core_surf_weight}
give different profiles even for identical $h_c$ and $d_{\mathrm{tr}}$.
As shown in Fig.~\ref{fig:layered_weight}, Eq.~\eqref{eq:core_surf_weight}
gives $\mathcal{W}_{\mathrm{core}}=1$ and $\mathcal{W}_{\mathrm{surf}}=0$
throughout $|y|\leq h_c$. Thus, $h_c$ sets where the transition begins,
and $d_{\mathrm{tr}}$ controls how rapidly the core weight decays
beyond this boundary. The weights are $C^0$ at $|y|=h_c$. This continuity
suffices because the finite element weak form uses $f_{\mathrm{t}}$ and
$G_{\mathrm{f}}$ at integration points and requires no spatial derivatives
of the weights.

\subsubsection{Spatial interpolation of the statistical parameters}\label{sec:interp}

The same weights determine the log-space mean $\tilde{\mu}_i(y)$ and
standard deviation $\tilde{\sigma}_i(y)$ of each property through
\begin{equation}\label{eq:interp}
  \tilde{\mu}_i(y) = \sum_{k=1}^{N_{\mathrm{L}}}\mathcal{W}_k(y)\,\tilde{\mu}_i^{(k)}, \qquad
  \tilde{\sigma}_i(y) = \sum_{k=1}^{N_{\mathrm{L}}}\mathcal{W}_k(y)\,\tilde{\sigma}_i^{(k)},
  \qquad i = 1, 2
\end{equation}
where the lognormal parameters of the $k$-th layer, $\tilde{\mu}_i^{(k)}$ and
$\tilde{\sigma}_i^{(k)}$, are obtained from its mean $\mu_i^{(k)}$ and CoV $\delta_i^{(k)}$ through Eq.~\eqref{eq:lognormal_param}. For the two-zone core--surface model, Eq.~\eqref{eq:interp} becomes
\begin{equation}\label{eq:interp_cs}
  \begin{aligned}
    \tilde{\mu}_i(y) &= \mathcal{W}_{\mathrm{core}}(y)\,\tilde{\mu}_i^{\mathrm{core}}
                     + \mathcal{W}_{\mathrm{surf}}(y)\,\tilde{\mu}_i^{\mathrm{surf}}, \\
    \tilde{\sigma}_i(y) &= \mathcal{W}_{\mathrm{core}}(y)\,\tilde{\sigma}_i^{\mathrm{core}}
                        + \mathcal{W}_{\mathrm{surf}}(y)\,\tilde{\sigma}_i^{\mathrm{surf}} .
  \end{aligned}
\end{equation}
An alternative is to interpolate the physical mean and CoV using the
same weights and then apply Eq.~\eqref{eq:lognormal_param} at each depth.
We chose log-space interpolation because, at any fixed percentile,
equal increments in the surface weight produce equal relative changes
in the property value. This choice also allows us to apply
Eq.~\eqref{eq:lognormal_param} only once per property and zone.

Substituting the spatially varying parameters $\tilde{\mu}_i(y)$ and $\tilde{\sigma}_i(y)$ into the
lognormal mapping~\eqref{eq:field_ftGf}, with the cross-correlated standardized Gaussian fields
$\bar{\chi}_1(\boldsymbol{x})$ and $\bar{\chi}_2(\boldsymbol{x})$ obtained from
Eqs.~\eqref{eq:KL} and~\eqref{eq:zeta_corr}, yields the zoned cross-correlated random field of the
tensile strength and fracture energy:
\begin{equation}\label{eq:phys_field}
  \small
  f_{\mathrm{t}}(\boldsymbol{x}) = \exp\!\left[\tilde{\mu}_1(y)
      + \tilde{\sigma}_1(y)\,\bar{\chi}_1(\boldsymbol{x})\right], ~
  G_{\mathrm{f}}(\boldsymbol{x}) = \exp\!\left[\tilde{\mu}_2(y)
      + \tilde{\sigma}_2(y)\,\bar{\chi}_2(\boldsymbol{x})\right] .
\end{equation}
For each property $i$, all zones use the same standardized Gaussian
value $\bar{\chi}_i(\boldsymbol{x})$ at a given point. Consequently,
Eq.~\eqref{eq:phys_field} gives the weighted geometric mean of the
zone-specific property values at the same percentile.

\begin{figure}[htbp]
  \centering
  \includegraphics[trim={9bp 9.5bp 0bp 4.5bp},clip,width=0.98\linewidth]{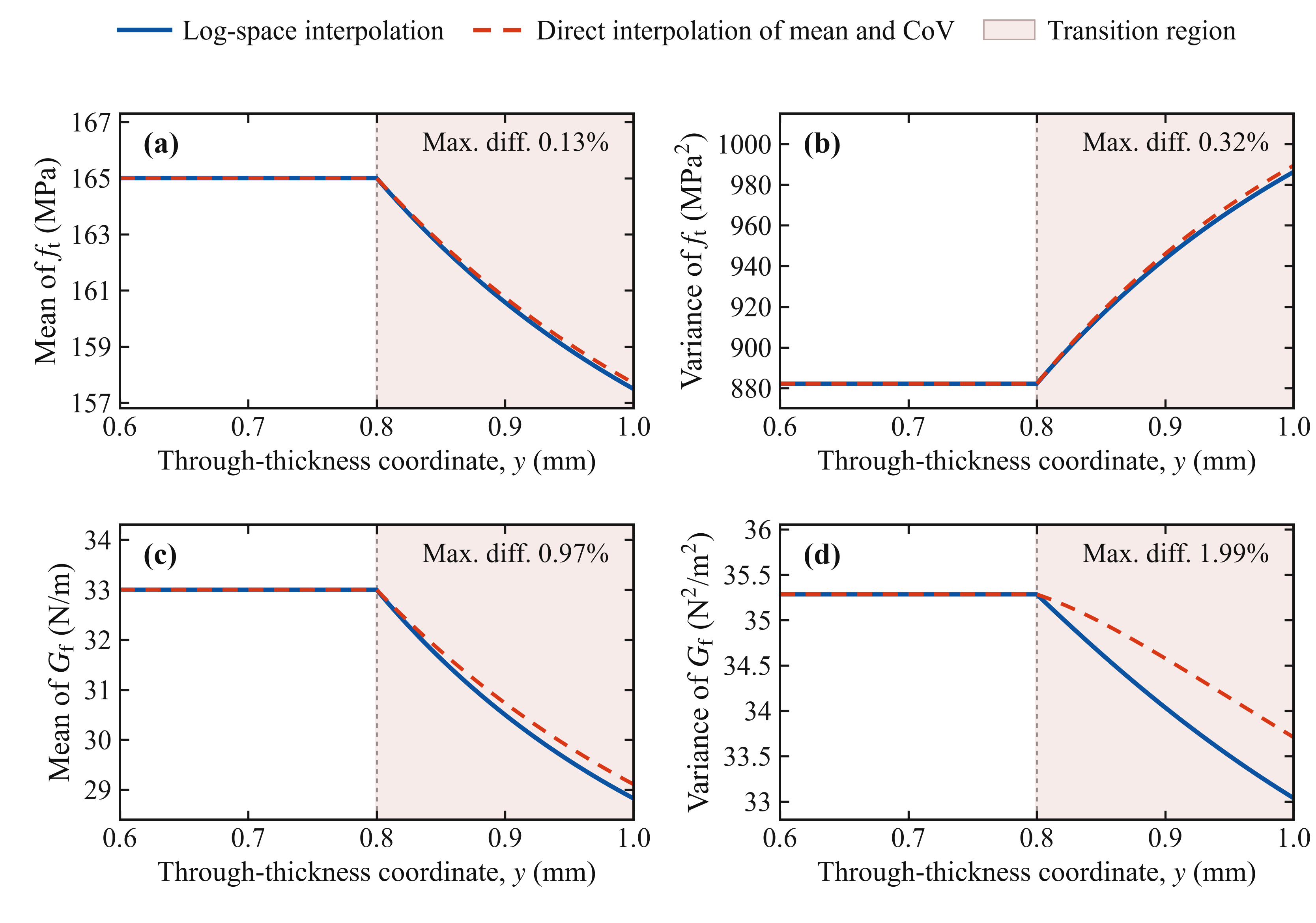}
  \caption{Effect of the interpolation scheme on the mean and variance profiles
of (a, b) tensile strength $f_{\mathrm{t}}$ and (c, d) fracture energy
$G_{\mathrm{f}}$ in aluminosilicate glass.}
  \label{fig:interpolation_profiles}
\end{figure}

Figure~\ref{fig:interpolation_profiles} compares the analytical mean and
variance profiles for the glass parameters in Table~\ref{tab:glass_params}.
The two schemes coincide in the core. In the transition region,
log-space interpolation gives slightly lower means and variances.
Relative to direct interpolation of the physical mean and CoV, the
maximum differences in the mean and variance are $0.13\%$ and $0.32\%$
for $f_{\mathrm{t}}$ and $0.97\%$ and $1.99\%$ for $G_{\mathrm{f}}$,
respectively. All four maxima occur at the outer surfaces
($|y|=1.0$~mm), where $\mathcal{W}_{\mathrm{surf}}=0.4866$.

\begin{figure}[htbp]
  \centering
  \begin{subfigure}{0.8\textwidth}\includegraphics[width=\linewidth]{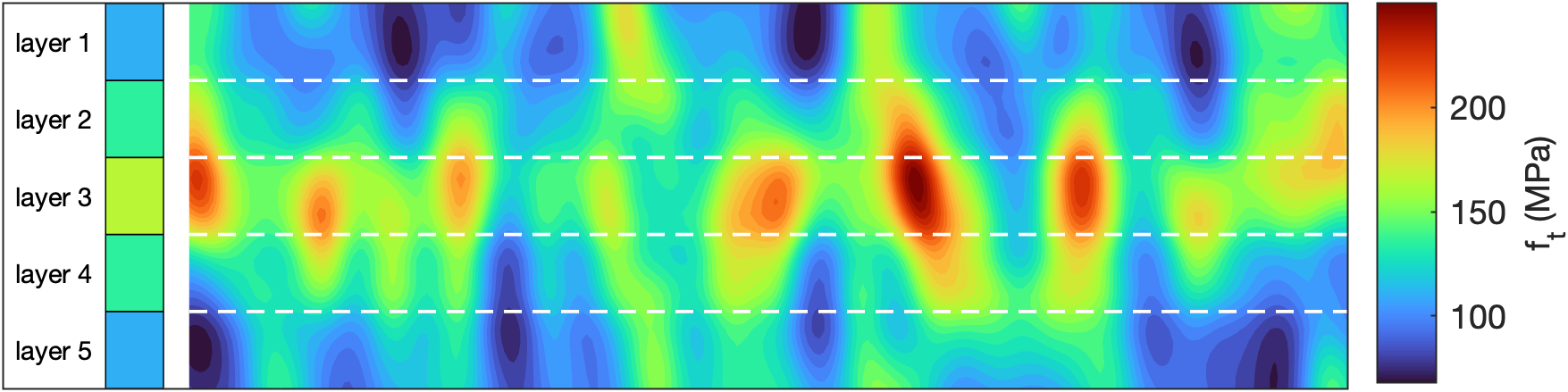}
    \caption{Tensile strength $f_{\mathrm{t}}$}\label{fig:mlf_ft}\end{subfigure}\\[2pt]
  \begin{subfigure}{0.8\textwidth}\includegraphics[width=\linewidth]{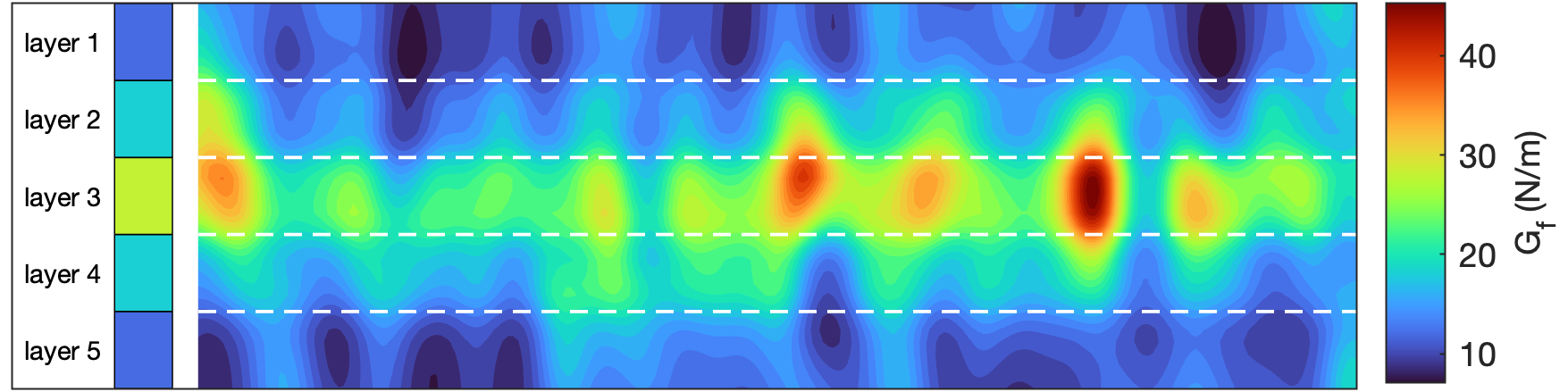}
    \caption{Fracture energy $G_{\mathrm{f}}$}\label{fig:mlf_Gf}\end{subfigure}
\caption{Spatial distribution of (a) the tensile strength $f_{\mathrm{t}}$ and (b) the fracture
  energy $G_{\mathrm{f}}$ for a representative five-layer sample ($N_{\mathrm{L}}=5$) of the zoned
  cross-correlated random field.}
  \label{fig:multilayer_field}
\end{figure}

The stationary field used for AlN follows by setting $N_{\mathrm{L}} = 1$, so that
$\tilde{\mu}_i(y) \equiv \tilde{\mu}_i$ and $\tilde{\sigma}_i(y) \equiv \tilde{\sigma}_i$.
Figure~\ref{fig:multilayer_field} illustrates a five-layer realization
($N_{\mathrm{L}} = 5$) generated with the normalized weights in
Eq.~\eqref{eq:weight_general}. The glass model in Section~\ref{sec:glass}
uses the core--surface weights instead.

For fixed $\ell$, all these models share the covariance kernel and
Karhunen--Lo\`{e}ve basis of the standardized Gaussian fields.
In the glass model, $h_c$ and $d_{\mathrm{tr}}$ describe the depth and
gradual transition of the weakened region associated with surface flaws
and machining damage~\cite{ahn1998basic,johnson1986residual,wereszczak2014method}.
We treated both as phenomenological parameters. Measurements of flaw depths
or through-thickness hardness profiles could help constrain their values.

\subsubsection{\texorpdfstring{Preservation of local admissibility}{Preservation of local admissibility}}
\label{sec:admissibility}

For the linear softening law used here, $\ell_{\mathrm{ch}}/b\geq\pi/2$
is equivalent to $G_{\mathrm{f}}\geq C f_{\mathrm{t}}^2$, where
$C=\pi b/(2E_0)$ is constant within each specimen. Suppose that the
grid values satisfy $G_i\geq C f_i^2$ and that both physical fields
are interpolated at $\boldsymbol{x}_q$ with the same weights
$N_i\geq 0$, $\sum_i N_i=1$. By Jensen's inequality,
\[
 G_{\mathrm{f}}(\boldsymbol{x}_q)
 =\sum_i N_iG_i
 \geq C\sum_i N_i f_i^2
 \geq C\left(\sum_i N_i f_i\right)^2
 =C f_{\mathrm{t}}^2(\boldsymbol{x}_q).
\]
Hence, $\ell_{\mathrm{ch}}(\boldsymbol{x}_q)/b\geq\pi/2$.

\subsection{Numerical implementation}
\label{sec:numimpl}

\begin{figure}[htbp]
  \centering
  \includegraphics[trim={0bp 4bp 0bp 0bp},clip,width=\textwidth]{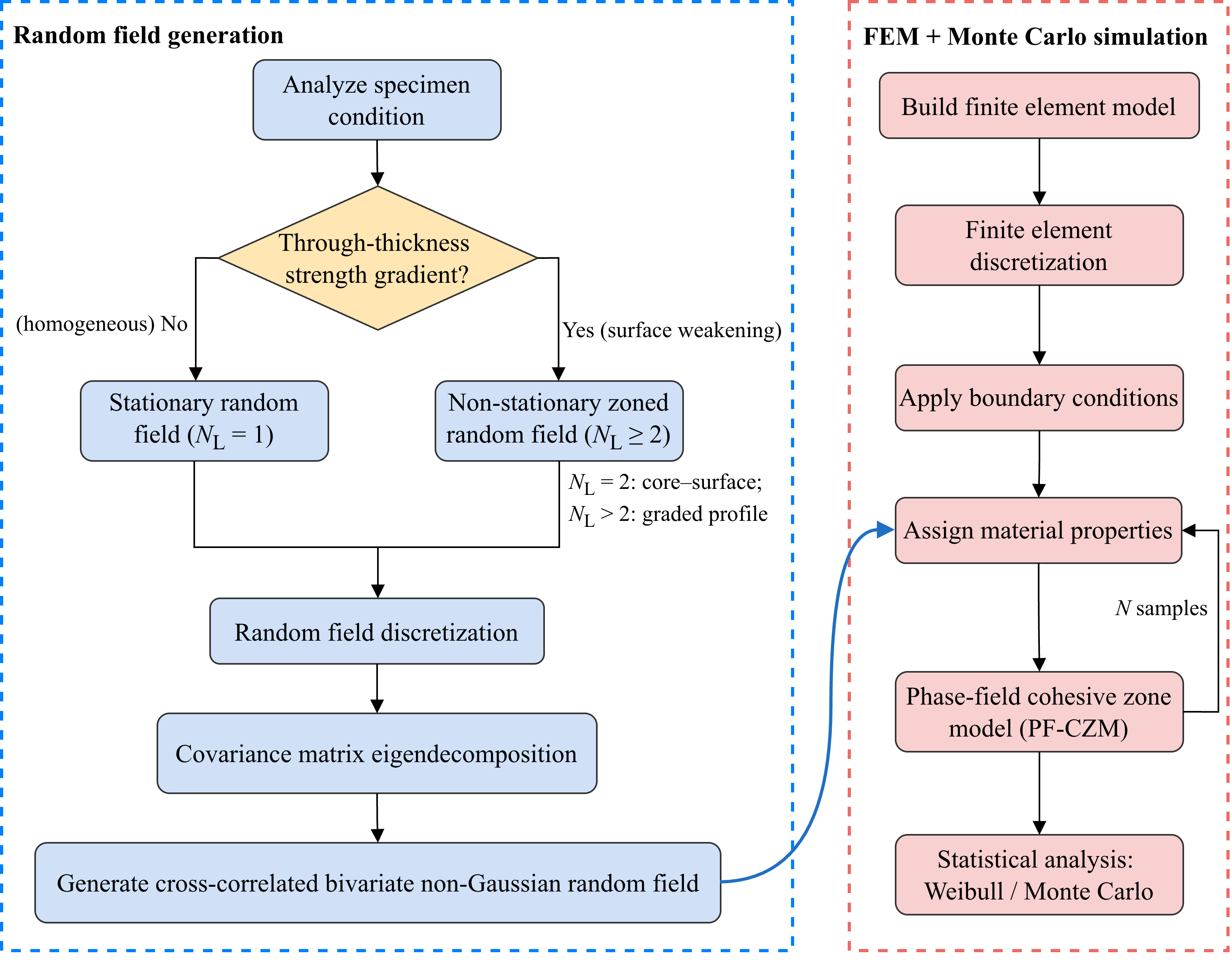}
  \caption{Flowchart of the numerical implementation of the stochastic phase-field model:
the left block generates the cross-correlated random field (stationary,
$N_{\mathrm{L}}=1$; or zoned, $N_{\mathrm{L}}\ge 2$), and the right block performs
the finite-element analysis and MC simulation over the $N$ samples.}
  \label{fig:flowchart}
\end{figure}

Figure~\ref{fig:flowchart} shows how each realization of the two fracture
properties enters the finite element analysis.

We generated the random fields in MATLAB. For each correlation length,
we solved Eq.~\eqref{eq:fredholm} for the common K--L basis and imposed the
cross-correlation $\bar{\rho}_{12}$ through Eq.~\eqref{eq:zeta_corr}.
We then obtained $f_{\mathrm{t}}$ and $G_{\mathrm{f}}$ from
Eq.~\eqref{eq:field_ftGf} for a stationary field or Eq.~\eqref{eq:phys_field}
for a zoned field. We used independent random seeds to generate the $N$
realizations for each case.

For each realization, we imported the physical fields into COMSOL
Multiphysics and interpolated them at the finite element integration points.
We used the same locally refined mesh for all realizations of a given case,
with the element size near midspan selected from the mesh study in
Section~\ref{sec:aln}. We solved the displacement and phase-field
equations in turn using the Segregated solver.
In the MC simulations, the crack mouth opening displacement (CMOD) was
prescribed at a rate of $0.05$~mm/s. Near the peak load, the pseudo-time
step was $10^{-3}$~s, corresponding to a CMOD increment of
$0.05~\mu\mathrm{m}$. The staggered iterations employed a relative
tolerance of $10^{-3}$ with the solution-or-residual termination criterion.

Each pass through the loop in Fig.~\ref{fig:flowchart} yielded one peak load,
from which we calculated the flexural strength. We monitored the running
mean and sample standard deviation as the sample size increased and fitted
a two-parameter Weibull distribution to the resulting strengths.

\section{Experimental testing and numerical simulation of the stochastic fracture behavior of typical brittle materials}
\label{sec:results}

\subsection{Three-point bending tests of brittle materials}

\begin{figure}[htbp]
  \centering
  \includegraphics[width=0.85\textwidth]{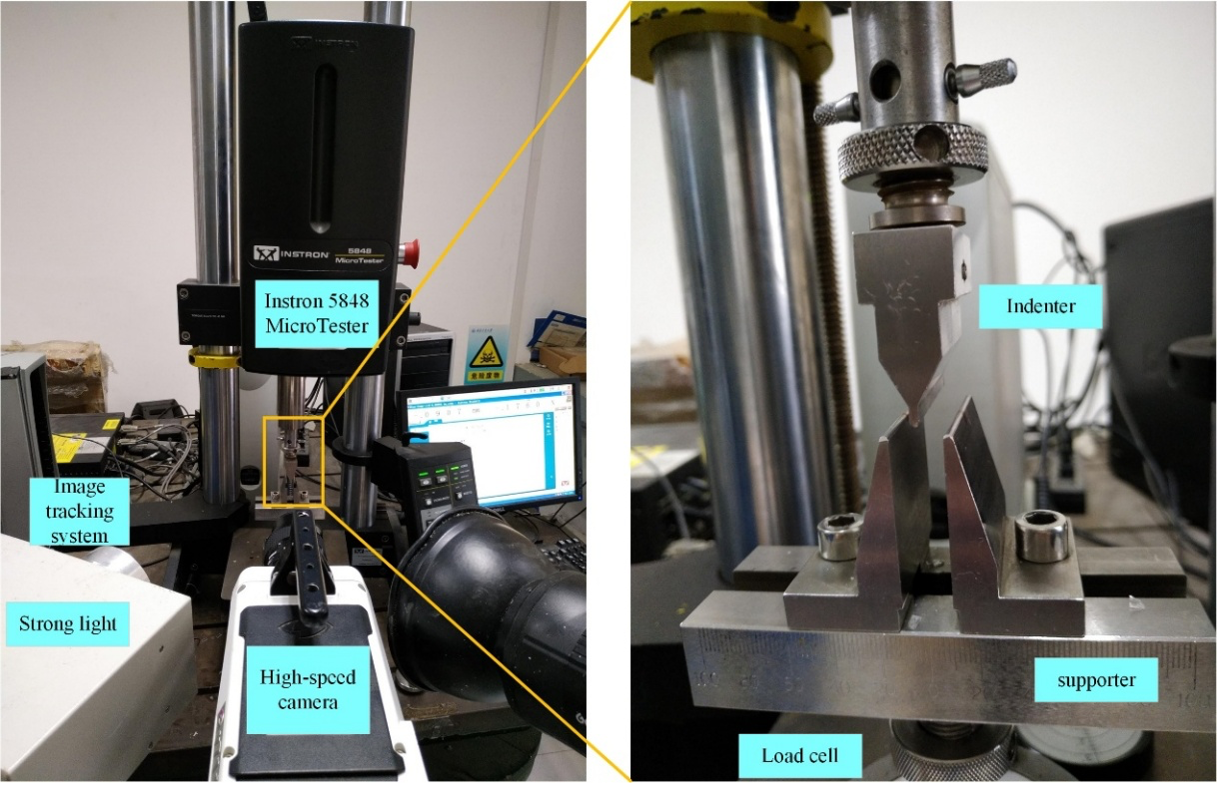}
  \caption{Experimental setup for the three-point bending tests.}
  \label{fig:setup}
\end{figure}

We tested $20$ AlN ceramic specimens and $20$ aluminosilicate glass specimens
in quasi-static three-point bending. All specimens measured
$18\,\mathrm{mm} \times 4\,\mathrm{mm} \times 2\,\mathrm{mm}$
(length $\times$ width $\times$ height). Figure~\ref{fig:setup} shows the
Instron-5848 testing machine and the three-point bending fixture.
We recorded the fracture of all $20$ glass specimens with a high-speed camera.

We calculated the flexural strength from the peak load using
\begin{equation}\label{eq:flexural}
  \sigma_f = \frac{3 F_{\max} L_{\mathrm{s}}}{2 B h^2},
\end{equation}
where $F_{\max}$ is the maximum load sustained by the specimen, and $B$, $h$, and $L_{\mathrm{s}}$
denote the width, thickness (height), and support span of the specimen, respectively. The support
span was $L_{\mathrm{s}} = 12\,$mm in all three-point bending tests.
We calculated the experimental means and sample standard deviations (SDs)
from the flexural strengths in Tables~\ref{tab:aln} and~\ref{tab:glass}
($20$ specimens per material). For both tests and simulations, we used
the divisor $n-1$ for the sample SD, where $n\geq 2$ is the sample size.
\begin{table}[htbp]
\centering
\footnotesize
\caption{Flexural strength of the AlN ceramic from 20 three-point bending tests.}
\label{tab:aln}
\begin{tabular}{cccc}
\toprule
No. & Strength (MPa) & No. & Strength (MPa) \\
\midrule
1  & 319.8 & 11 & 349.6 \\
2  & 329.6 & 12 & 351.6 \\
3  & 332.6 & 13 & 353.6 \\
4  & 332.6 & 14 & 355.1 \\
5  & 335.8 & 15 & 362.1 \\
6  & 338.2 & 16 & 363.8 \\
7  & 342.2 & 17 & 364.6 \\
8  & 343.1 & 18 & 367.2 \\
9  & 348.2 & 19 & 370.3 \\
10 & 348.8 & 20 & 370.3 \\
\midrule
\multicolumn{2}{c}{Mean (MPa)}      & \multicolumn{2}{c}{349.0} \\
\multicolumn{2}{c}{Sample SD (MPa)} & \multicolumn{2}{c}{14.6} \\
\bottomrule
\end{tabular}
\end{table}

\begin{table}[htbp]
\centering
\footnotesize
\caption{Flexural strength of the aluminosilicate glass from 20 three-point bending tests.}
\label{tab:glass}
\begin{tabular}{cccc}
\toprule
No. & Strength (MPa) & No. & Strength (MPa) \\
\midrule
1  & 104.5 & 11 & 169.1 \\
2  & 122.6 & 12 & 169.3 \\
3  & 130.4 & 13 & 174.0 \\
4  & 134.6 & 14 & 177.4 \\
5  & 148.4 & 15 & 180.7 \\
6  & 148.9 & 16 & 182.2 \\
7  & 150.1 & 17 & 185.0 \\
8  & 153.9 & 18 & 188.8 \\
9  & 156.5 & 19 & 197.5 \\
10 & 168.9 & 20 & 200.3 \\
\midrule
\multicolumn{2}{c}{Mean (MPa)}      & \multicolumn{2}{c}{162.2} \\
\multicolumn{2}{c}{Sample SD (MPa)} & \multicolumn{2}{c}{25.6} \\
\bottomrule
\end{tabular}
\end{table}

\newpage
We fitted a two-parameter Weibull distribution to the flexural strengths of
each material. The cumulative probability of failure at a flexural stress
$\sigma_f$ is~\cite{fu2014weibull,wang2021effect,benjeddou2020weibull}
\begin{equation}\label{eq:weibull}
  P = 1 - \exp\!\left[-\left(\frac{\sigma_f}{\sigma_0}\right)^{m}\right],
\end{equation}
where $\sigma_0$ is the characteristic strength and $m$ is the Weibull
modulus. Linearizing Eq.~\eqref{eq:weibull} gives
\begin{equation}\label{eq:weibull_lin}
  \ln\ln\!\left(\frac{1}{1-P}\right) = m\ln\sigma_f - m\ln\sigma_0.
\end{equation}
We estimated both parameters by least-squares regression of
Eq.~\eqref{eq:weibull_lin} using the median-rank plotting position
$P_i = (i-0.3)/(n+0.4)$, where $i$ is the rank in ascending order of
strength and $n$ is the sample size of the corresponding~dataset.

\begin{figure}[htbp]
  \centering
  \includegraphics[width=0.65\textwidth]{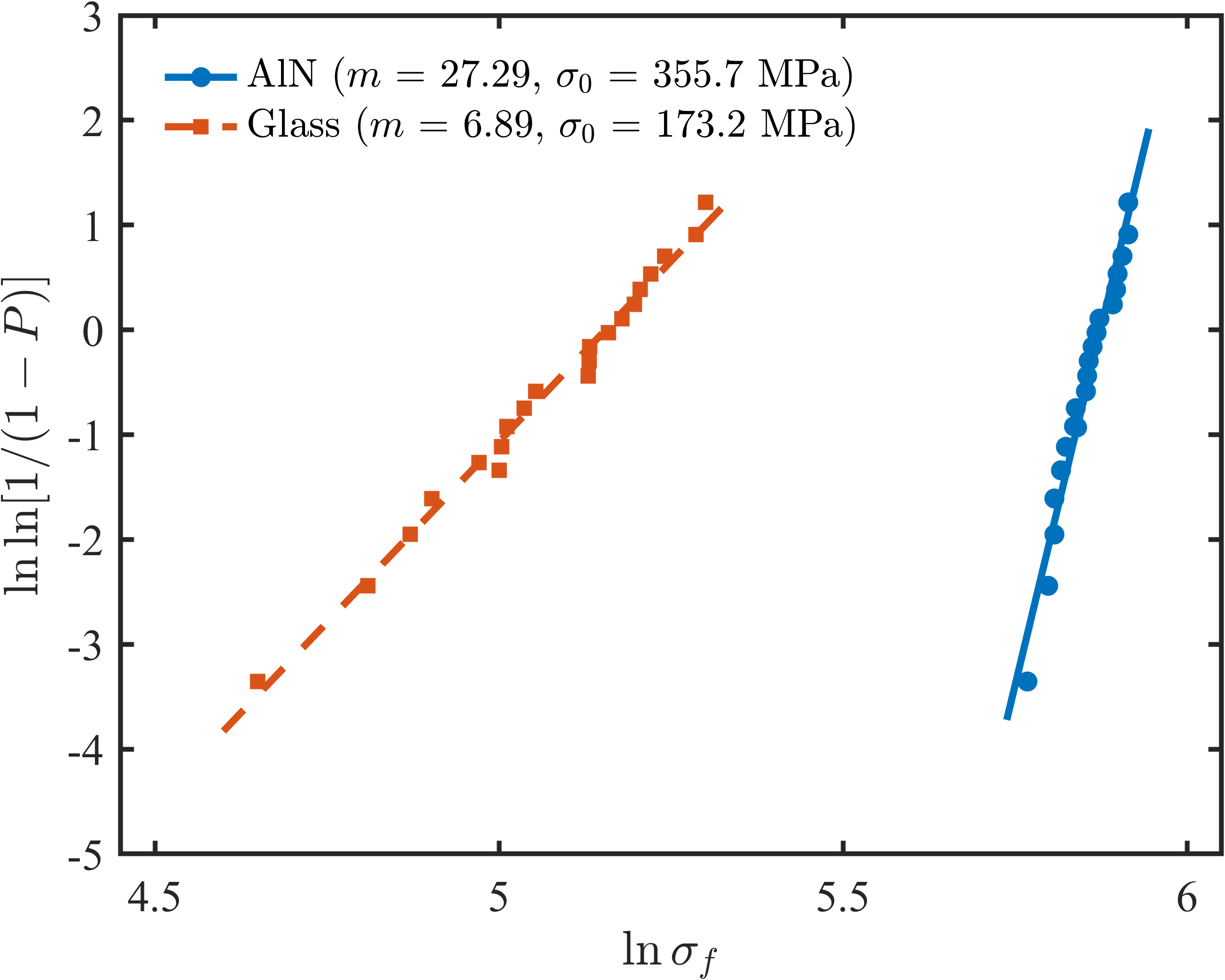}
  \caption{Weibull plots of the experimental flexural strength of the AlN ceramic and the
  aluminosilicate glass.}
  \label{fig:weibull}
\end{figure}

Figure~\ref{fig:weibull} shows the fitted distributions. The characteristic
flexural strength was $173.2$~MPa for glass and $355.7$~MPa for AlN. The
lower Weibull modulus for glass ($6.89$ compared with $27.29$ for AlN)
indicates greater relative scatter in its flexural strength.

Strength statistics alone do not identify how fracture resistance varies
with depth. For AlN, we assumed that the statistics of the fracture properties
were independent of depth. For glass, observations of surface
flaws~\cite{Tekseth2023APL} motivated a comparison between a zoned field
and a stationary control. We also examined where cracks initiated.
Because initiation depends on the local tensile stress relative to the
local tensile strength, a weak site can fail before the point of maximum
tensile stress at midspan.

\subsection{Three-point bending simulation of AlN with a stationary (non-layered) random field}
\label{sec:aln}

\begin{figure}[htbp]
  \centering
  \includegraphics[width=0.85\textwidth]{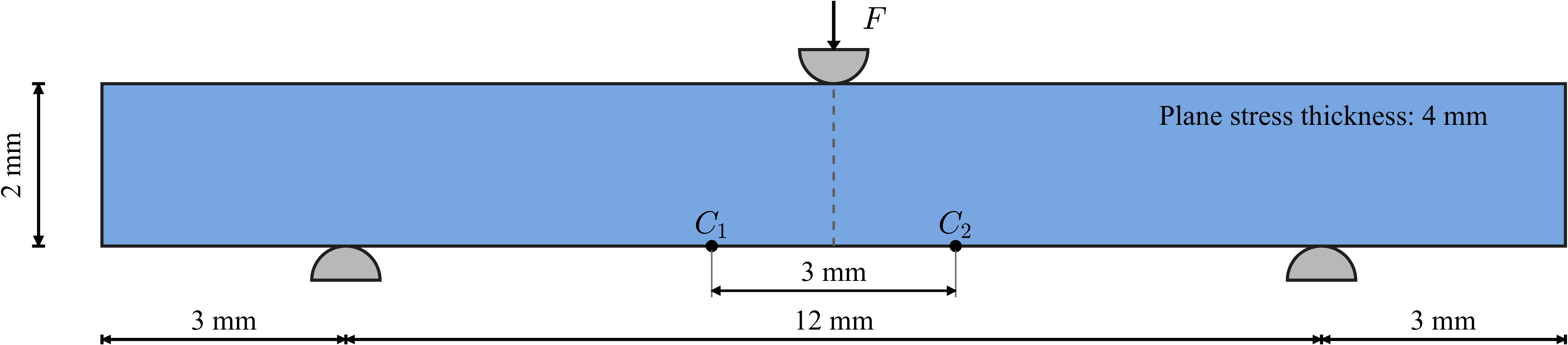}
  \caption{Geometry, loading, and boundary conditions of the unnotched ceramic (and glass)
  specimen under three-point bending.}
  \label{fig:geom}
\end{figure}

We used the same geometry and loading arrangement for AlN and glass
(Fig.~\ref{fig:geom}). The plane-stress assumption, mesh refinement and
solver settings described below apply to both materials.
A three-dimensional elastic analysis of the glass specimen showed that
the longitudinal tensile stress $\sigma_{xx}$ on the lower surface at
midspan varied little across the width and far exceeded the out-of-plane
stress $\sigma_{zz}$. We therefore adopted a two-dimensional plane-stress
model for the three-point bending simulations, as in Ref.~\cite{Wu2023}.

\begin{figure}[htbp]
  \centering
  \includegraphics[width=0.9\textwidth]{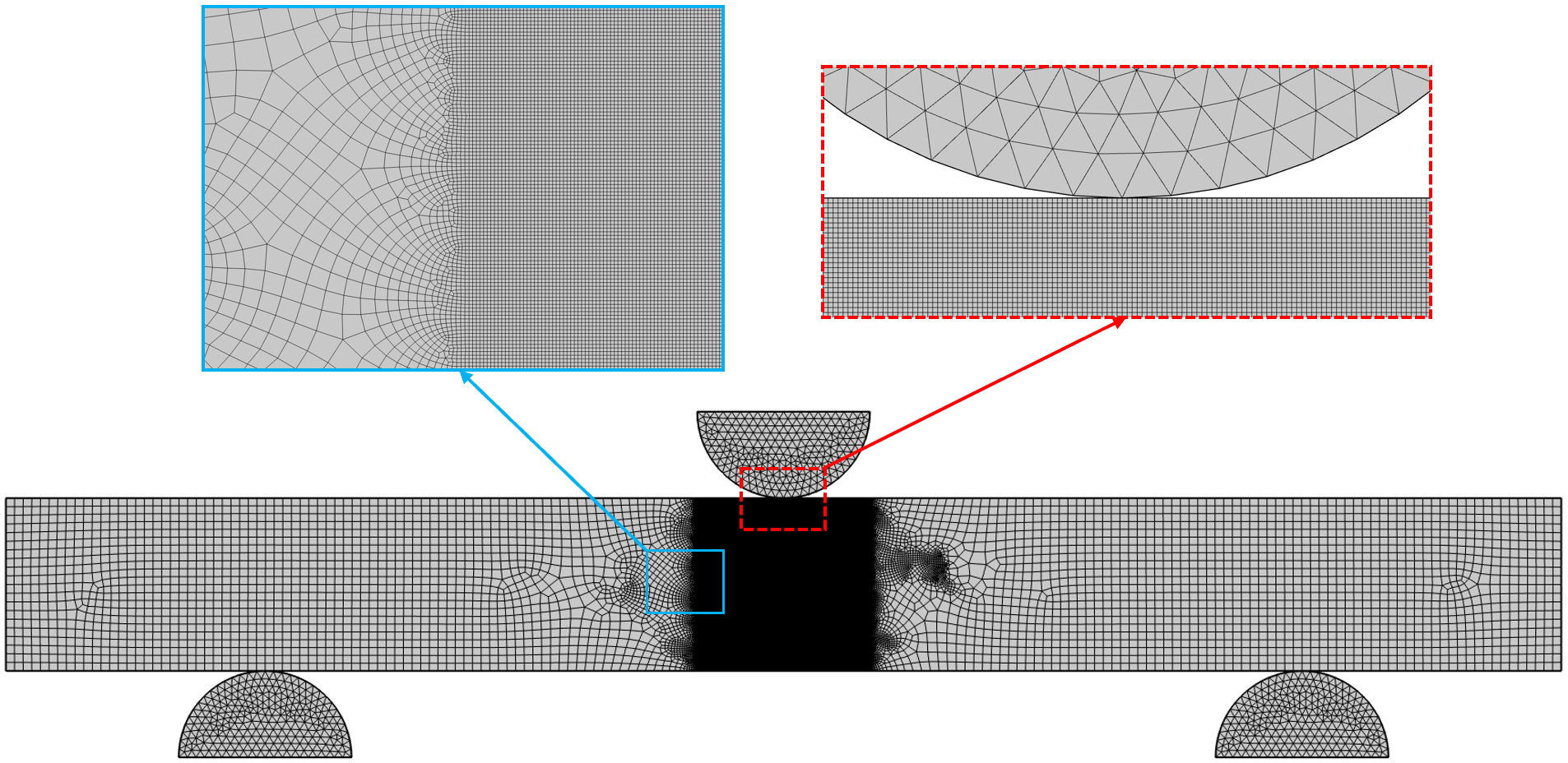}
  \caption{Finite element mesh of the three-point bending specimen.}
  \label{fig:mesh}
\end{figure}

\begin{figure}[htbp]
  \centering
  \begin{subfigure}{0.95\textwidth}
      \centering
    \includegraphics[width=0.9\linewidth]{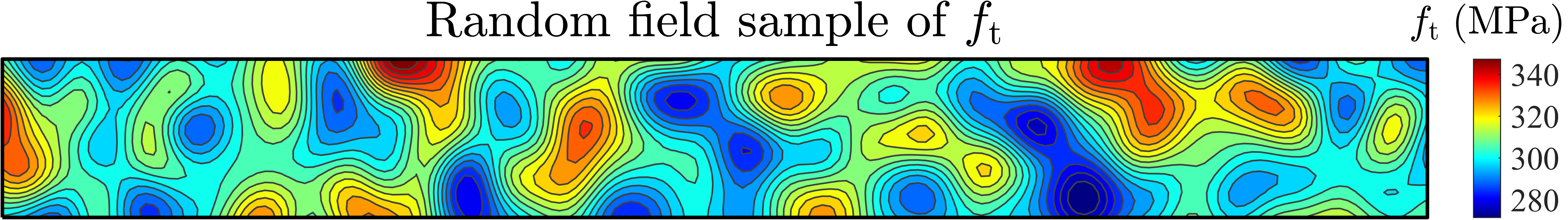}
    \caption{}\label{fig:rf_aln_ft}
  \end{subfigure}\\[4pt]
  \begin{subfigure}{0.95\textwidth}
      \centering
    \includegraphics[width=0.9\linewidth]{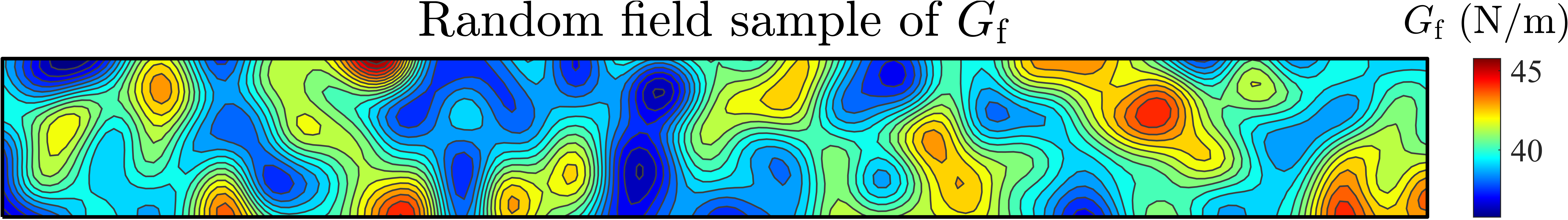}
    \caption{}\label{fig:rf_aln_Gf}
  \end{subfigure}
  \caption{A representative random field of the AlN ceramic: (a) tensile strength
  $f_{\mathrm{t}}$; (b) fracture energy $G_{\mathrm{f}}$.}
  \label{fig:rf_aln}
\end{figure}

To follow the post-peak response, we controlled the CMOD, defined as the
difference in horizontal displacement between points $C_1$ and $C_2$,
located symmetrically about midspan with a gauge length of $3$~mm.
Figure~\ref{fig:mesh} shows the finite element mesh, and
Fig.~\ref{fig:rf_aln} shows a realization of $f_{\mathrm{t}}$ and
$G_{\mathrm{f}}$ for AlN. For both materials, the random-field grid spacing
was $h_{\mathrm{s}}=0.1$~mm and the phase-field length scale was $b=0.02$~mm.
We used an isotropic correlation length of $\ell=1.5$~mm except where
$\ell$ was varied in Section~\ref{sec:glass}.


\begin{figure}[htbp]
  \centering
  \includegraphics[width=0.6\textwidth]{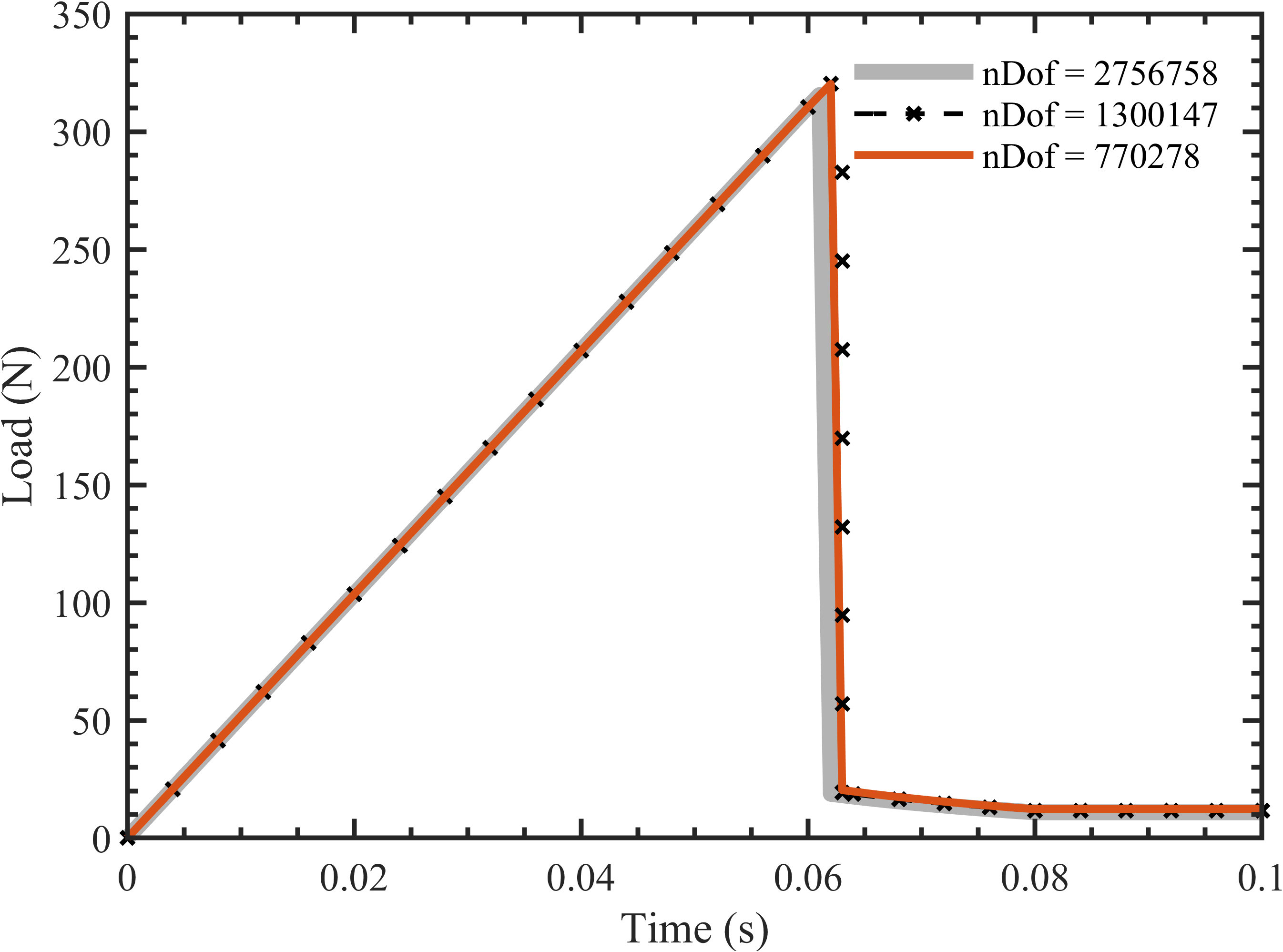}
  \caption{Load--time curves obtained with different mesh densities.}
  \label{fig:mesh_conv}
\end{figure}

We assessed mesh convergence for AlN using quadrilateral elements of size
$h_{\mathrm{e}}=0.01$, $0.0075$ and $0.005$~mm in the refined region.
The three meshes had $770{,}278$, $1{,}300{,}147$ and $2{,}756{,}758$
degrees of freedom and required $43$, $58$ and $82$~min, respectively,
on an Intel Core i7-12700H processor with 10 cores in parallel and
$16$~GB of memory. Halving the element size from $0.01$ to $0.005$~mm
changed the peak load by about $1.5\%$ (Fig.~\ref{fig:mesh_conv}) and
nearly doubled the solution time. We therefore used $h_{\mathrm{e}}=0.01$~mm
in the refined region for the MC simulations.

Although Eq.~\eqref{eq:isotropic} degrades all stress components, the
local crack driving force vanishes when the maximum effective principal
stress is nonpositive. In the present simulations, damage beneath the
loading roller was confined to shallow regions near the contact edges
and remained separate from the main crack.

We examined the sensitivity of the predicted flexural strength to the
CMOD increment and the staggered solver tolerance using one fixed
random-field realization per material (Table~\ref{tab:solver_sensitivity}). At a relative tolerance of
$10^{-3}$, reducing the CMOD increment from $0.05$ to $0.01~\mu\mathrm{m}$
reduced the predicted flexural strength of the AlN specimen by $0.33\%$.
At a fixed increment of $0.01~\mu\mathrm{m}$, the strengths predicted
with a tolerance of $10^{-3}$ exceeded those obtained with $10^{-5}$ by
$3.20\%$ for AlN and $0.76\%$ for glass. At $10^{-4}$, both differences
were below $1\%$.

\begin{table}[htbp]
  \centering
  \footnotesize
  \caption{Sensitivity of peak load and flexural strength to the CMOD increment
and the relative tolerance of the staggered solver.}
  \label{tab:solver_sensitivity}
  \setlength{\tabcolsep}{3pt}
  \renewcommand{\arraystretch}{1.1}
  \begin{tabular*}{\linewidth}{@{\extracolsep{\fill}}lccrrr@{}}
\toprule
Material & $\Delta\mathrm{CMOD}$ & Relative & $F_{\max}$ & $\sigma_f$ & Relative deviation \\
 & ($\mu$m) & tolerance & (N) & (MPa) & (\%) \\
\midrule
AlN & 0.05 & $10^{-3}$ & 320.31 & 360.35 & $+3.54$ \\
    & 0.01 & $10^{-3}$ & 319.26 & 359.17 & $+3.20$ \\
    & 0.01 & $10^{-4}$ & 312.37 & 351.42 & $+0.98$ \\
    & 0.01 & $10^{-5}$ & 309.35 & 348.02 & Reference \\
\addlinespace[3pt]
Glass & 0.01 & $10^{-3}$ & 130.49 & 146.80 & $+0.76$ \\
      & 0.01 & $10^{-4}$ & 129.50 & 145.69 & $<0.01$ \\
      & 0.01 & $10^{-5}$ & 129.50 & 145.69 & Reference \\
\bottomrule
\end{tabular*}
\end{table}

\newpage
For the stationary AlN field, we used the parameters in
Table~\ref{tab:aln_params}. Young's modulus was $E_0=310$~GPa and
Poisson's ratio was $\nu_0=0.22$. The mean values of $f_{\mathrm{t}}$ and
$G_{\mathrm{f}}$ were taken from Refs.~\cite{li2015microstructure,xu2011effects}.
\begin{table}[htbp]
\footnotesize
  \centering
  \caption{Material and random-field parameters for the AlN ceramic.}
  \label{tab:aln_params}
  \begin{tabular}{lccc}
    \toprule
    Parameter & Symbol & Value & Unit \\
    \midrule
    Elastic modulus               & $E_0$                      & 310   & GPa \\
    Poisson's ratio               & $\nu_0$                    & 0.22  & --  \\
    Mean tensile strength         & $\mu_{f_{\mathrm{t}}}$     & 310   & MPa \\
    CoV of tensile strength       & $\delta_{f_{\mathrm{t}}}$  & 0.045 & --  \\
    Mean fracture energy          & $\mu_{G_{\mathrm{f}}}$     & 40    & N/m \\
    CoV of fracture energy        & $\delta_{G_{\mathrm{f}}}$  & 0.045 & --  \\
    Correlation length            & $\ell$                     & 1.5   & mm  \\
    Phase-field length scale      & $b$                        & 0.02  & mm  \\
    Random-field grid size        & $h_{\mathrm{s}}$           & 0.1   & mm  \\
    Cross-correlation coefficient & $\bar{\rho}_{12}$          & 0.5   & --  \\
    \bottomrule
  \end{tabular}
\end{table}

\begin{figure}[htbp]
  \centering
  \begin{subfigure}{0.48\textwidth}
    \includegraphics[trim={9bp 9bp 9bp 9bp},clip,width=\linewidth]{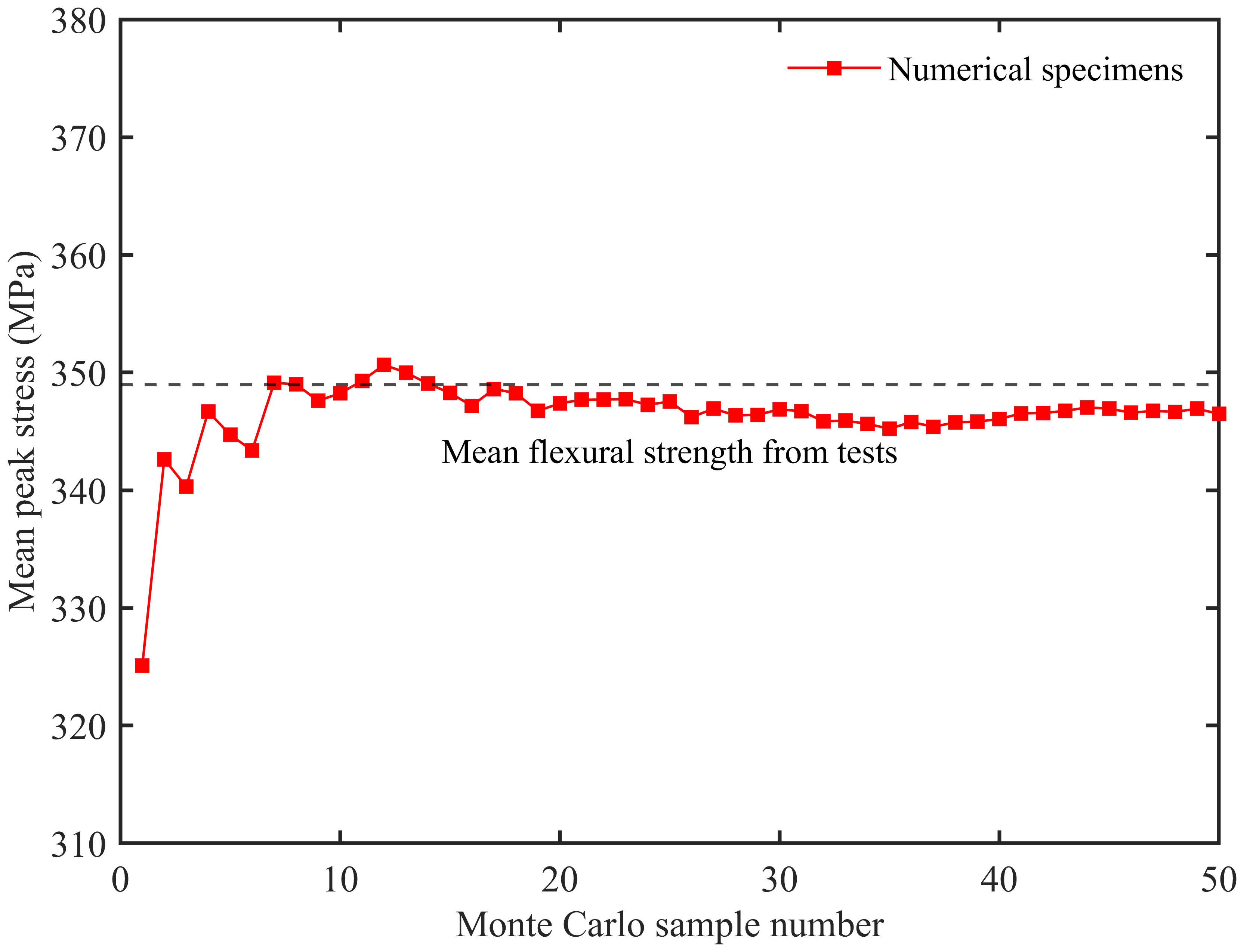}
    \caption{}\label{fig:aln_mean}
  \end{subfigure}\hfill
  \begin{subfigure}{0.48\textwidth}
    \includegraphics[trim={9bp 9bp 9bp 9bp},clip,width=\linewidth]{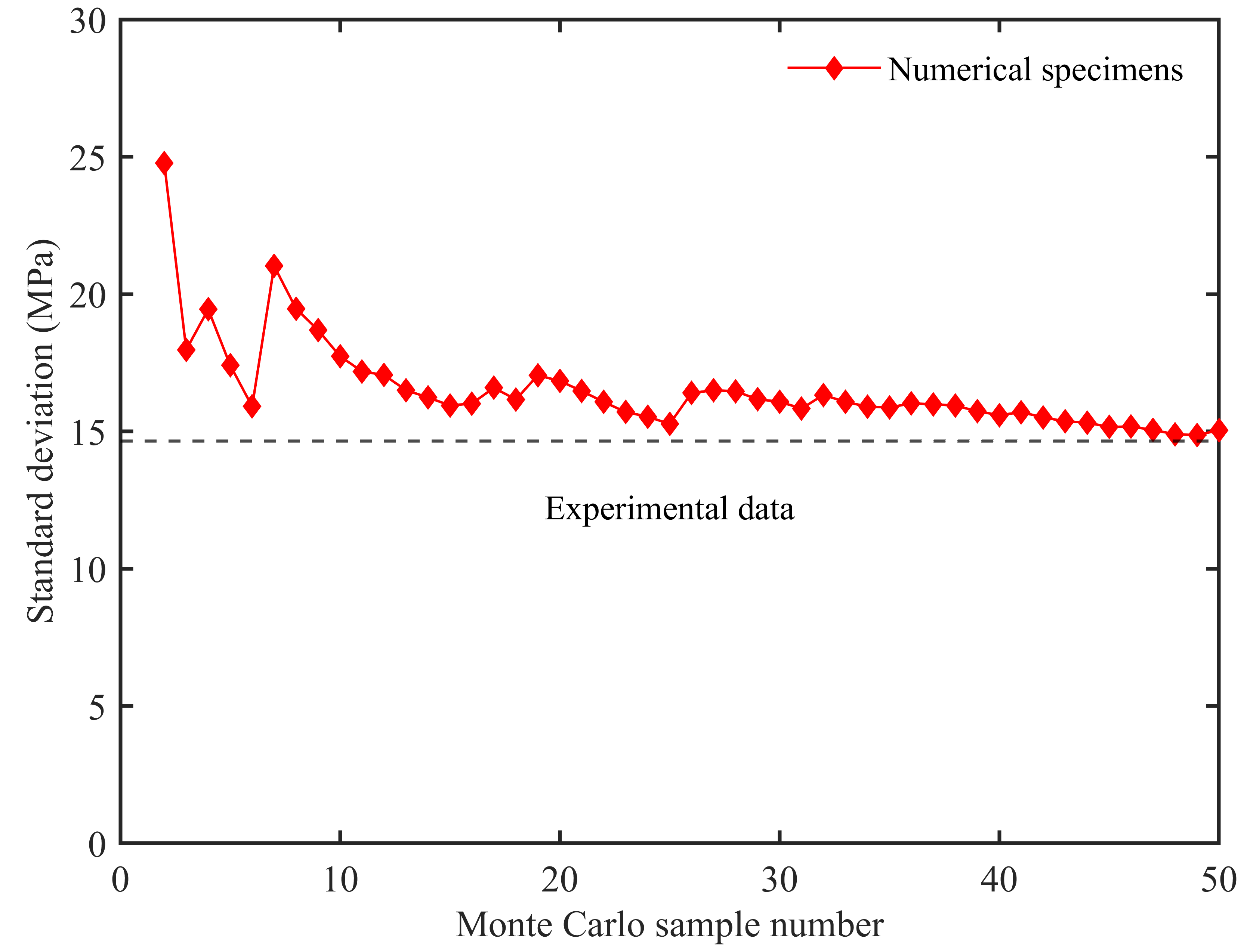}
    \caption{}\label{fig:aln_std}
  \end{subfigure}

  \vspace{6pt}

  \begin{subfigure}{0.48\textwidth}
    \includegraphics[trim={9bp 9bp 9bp 9bp},clip,width=\linewidth]{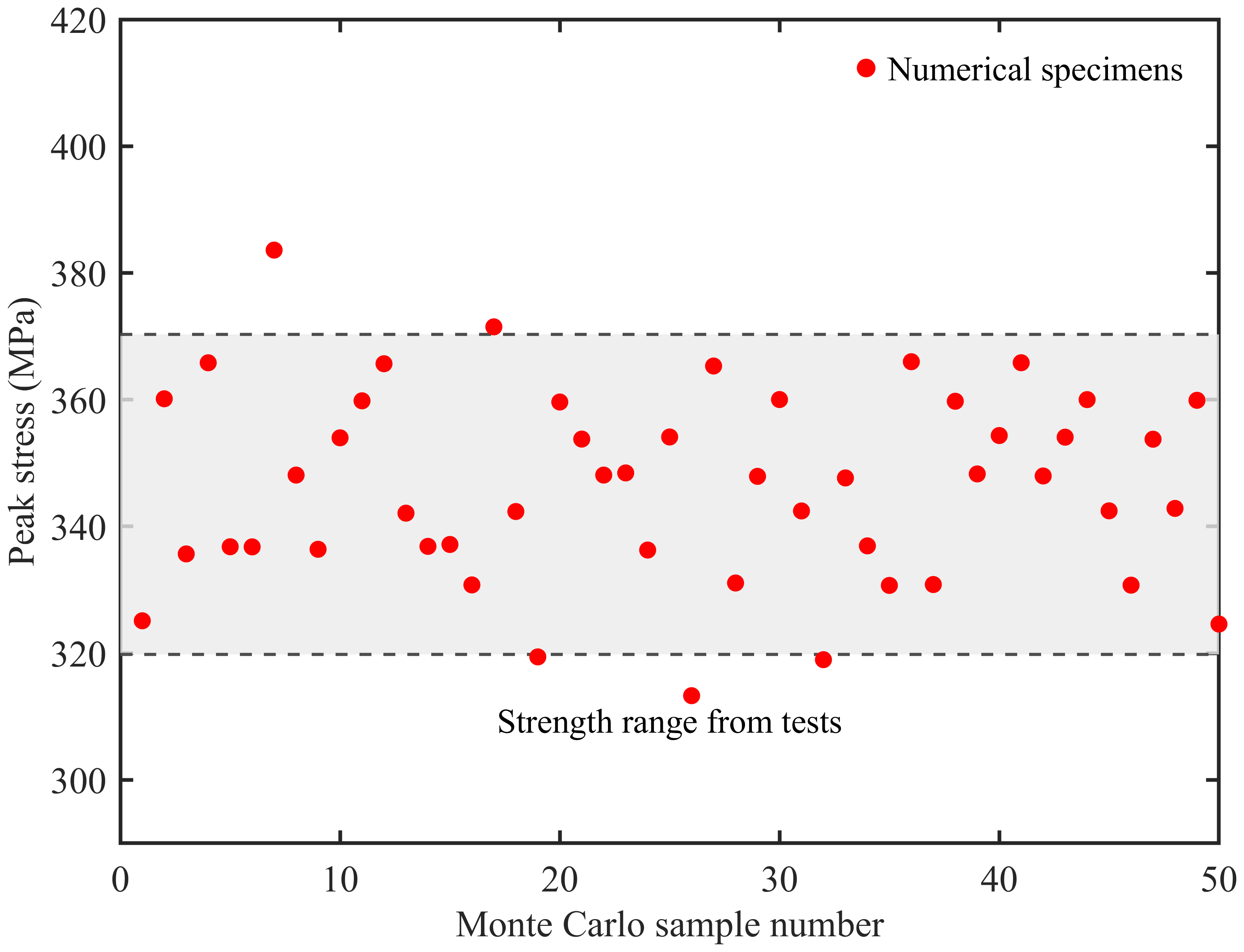}
    \caption{}\label{fig:aln_range}
  \end{subfigure}\hfill
  \begin{subfigure}{0.48\textwidth}
    \includegraphics[trim={9bp 9bp 9bp 9bp},clip,width=\linewidth]{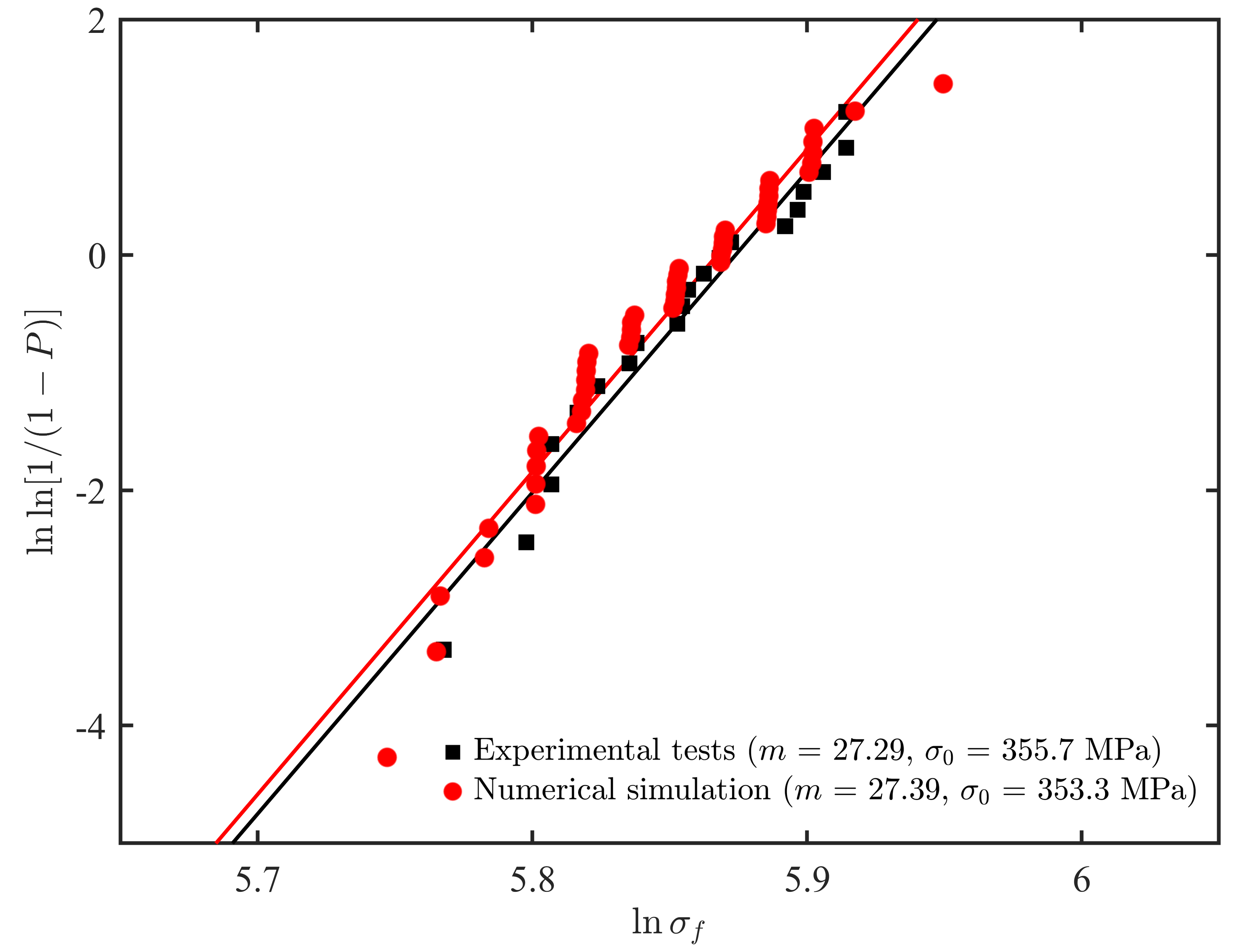}
    \caption{}\label{fig:aln_weibull}
  \end{subfigure}
  \caption{Flexural strength of AlN in three-point bending.
  (a) Running mean and (b) running sample SD of the simulated strengths.
  Dashed lines mark the corresponding values from $20$ tests.
  (c) Simulated strengths and measured range. (d) Weibull plots for the
  tests and simulations.}
  \label{fig:aln_comparison}
\end{figure}

Figures~\ref{fig:aln_mean} and~\ref{fig:aln_std} show the running mean
and sample SD of flexural strength. For $50$ realizations, the mean flexural
strength was $346.47$~MPa and the sample SD was $15.04$~MPa. The corresponding
values for the $20$ tests were $349.0$ and $14.6$~MPa, respectively.
Figure~\ref{fig:aln_range} compares the
individual simulated strengths with the measured range.

\begin{figure}[htbp]
  \centering
  \begin{subfigure}{0.48\textwidth}
    \centering
    \includegraphics[trim={30bp 12bp 51bp 10bp},clip,height=0.74\linewidth]{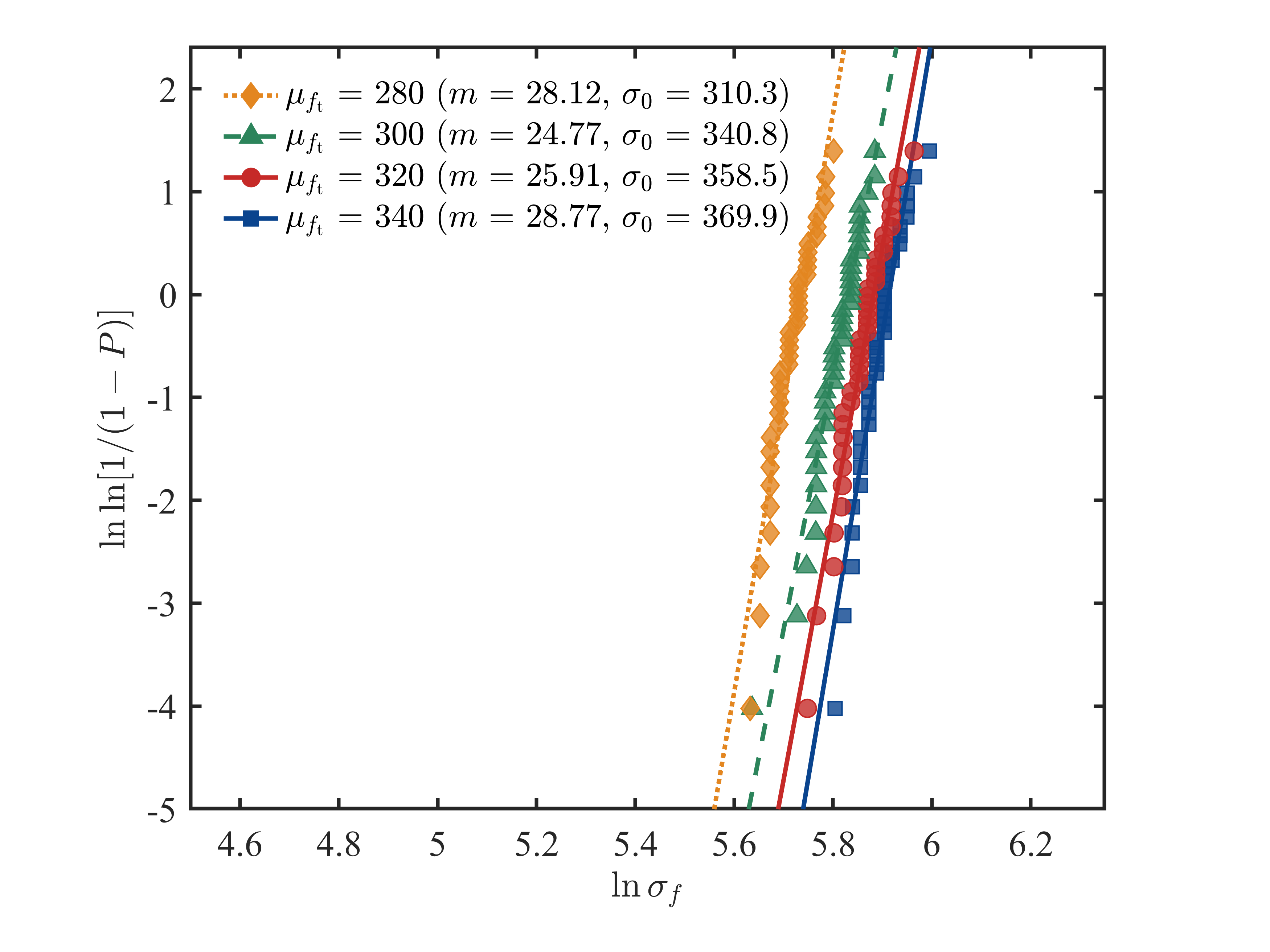}\caption{}\label{fig:param_a}
  \end{subfigure}\hfill
  \begin{subfigure}{0.48\textwidth}
    \centering
    \includegraphics[trim={30bp 12bp 51bp 10bp},clip,height=0.74\linewidth]{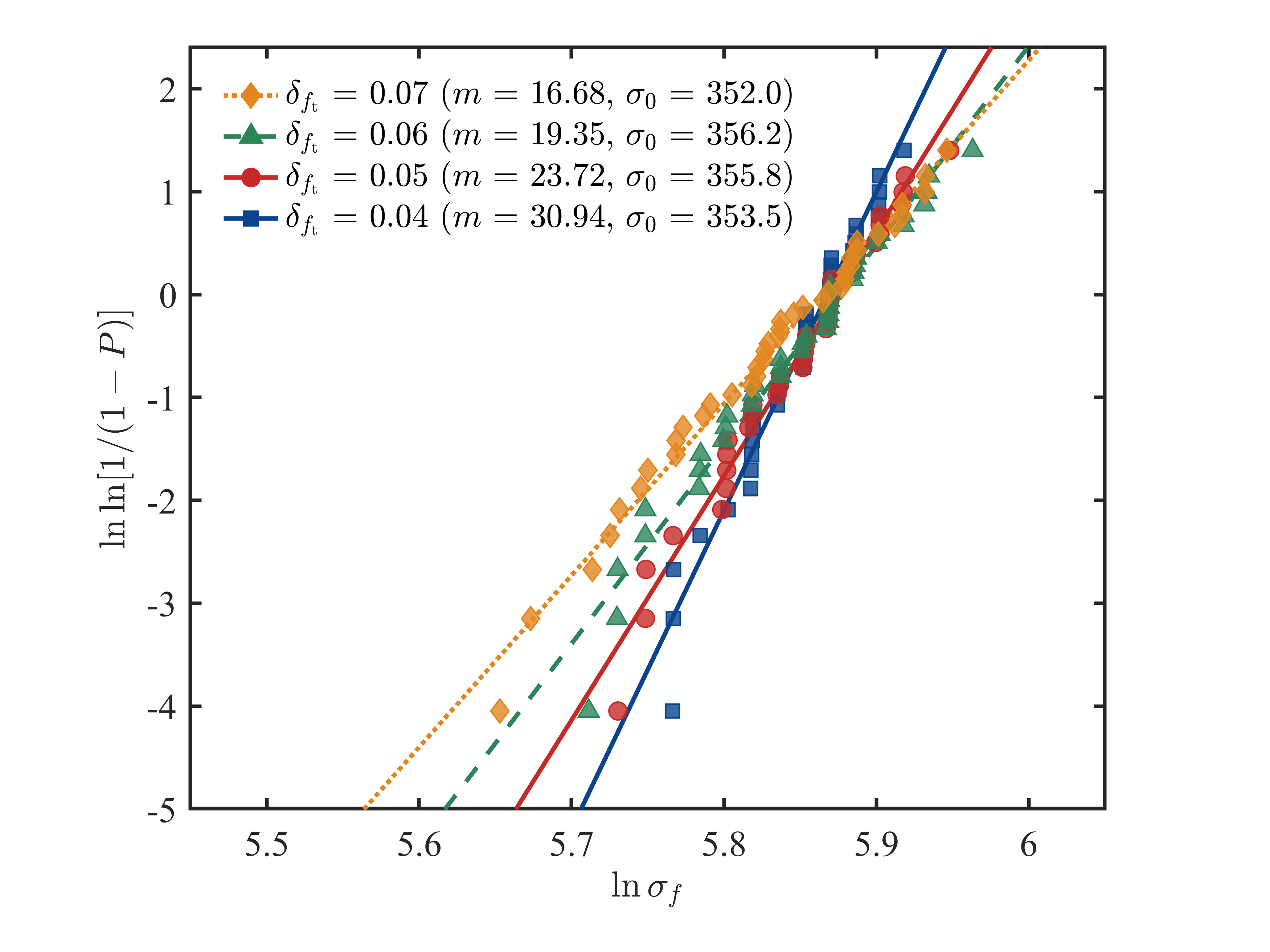}\caption{}\label{fig:param_b}
  \end{subfigure}

  \vspace{6pt}

  \begin{subfigure}{0.48\textwidth}
    \centering
    \includegraphics[trim={21bp 11bp 19bp 11bp},clip,height=0.74\linewidth]{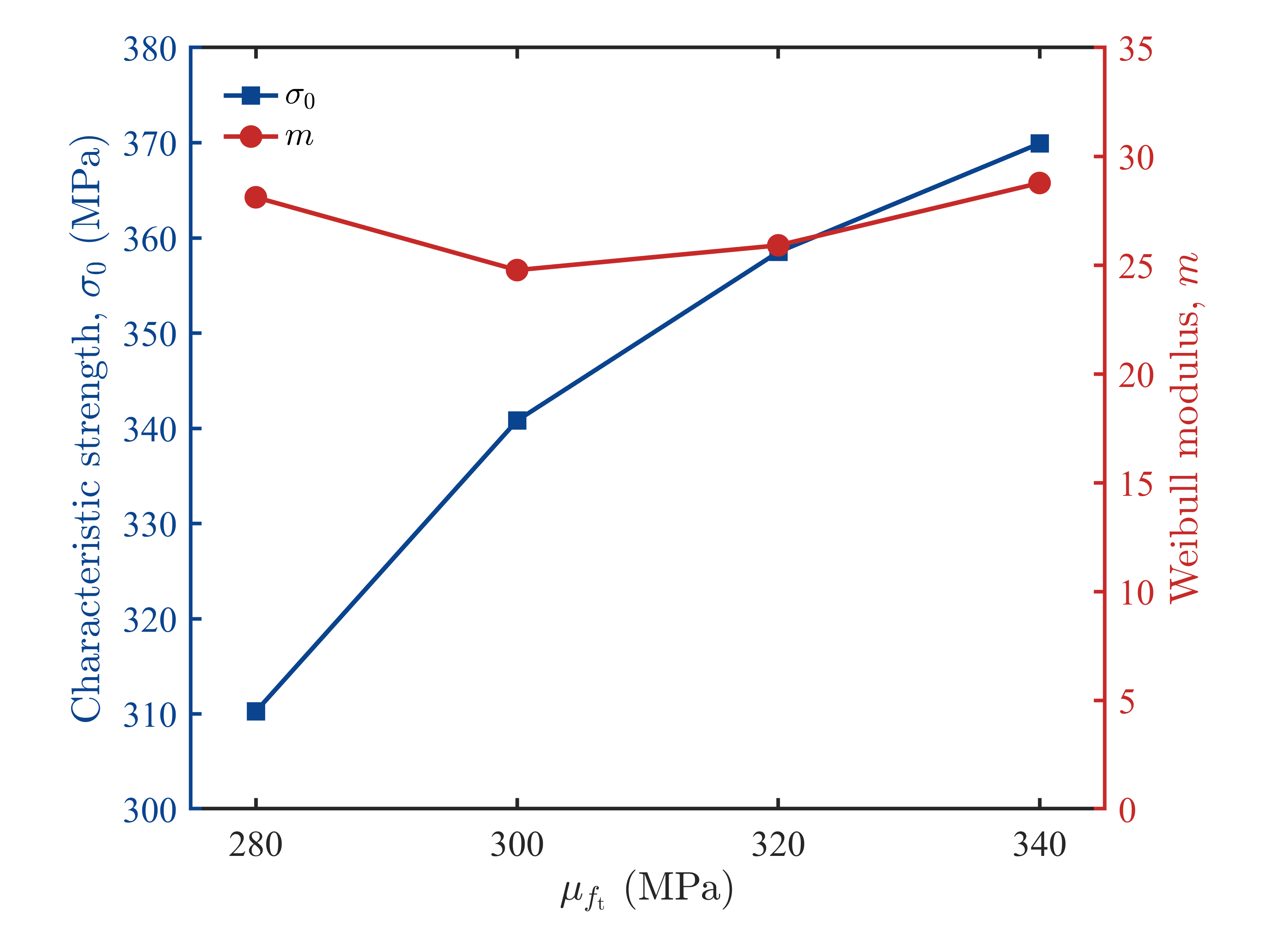}\caption{}\label{fig:param_c}
  \end{subfigure}\hfill
  \begin{subfigure}{0.48\textwidth}
    \centering
    \includegraphics[trim={21bp 11bp 19bp 11bp},clip,height=0.74\linewidth]{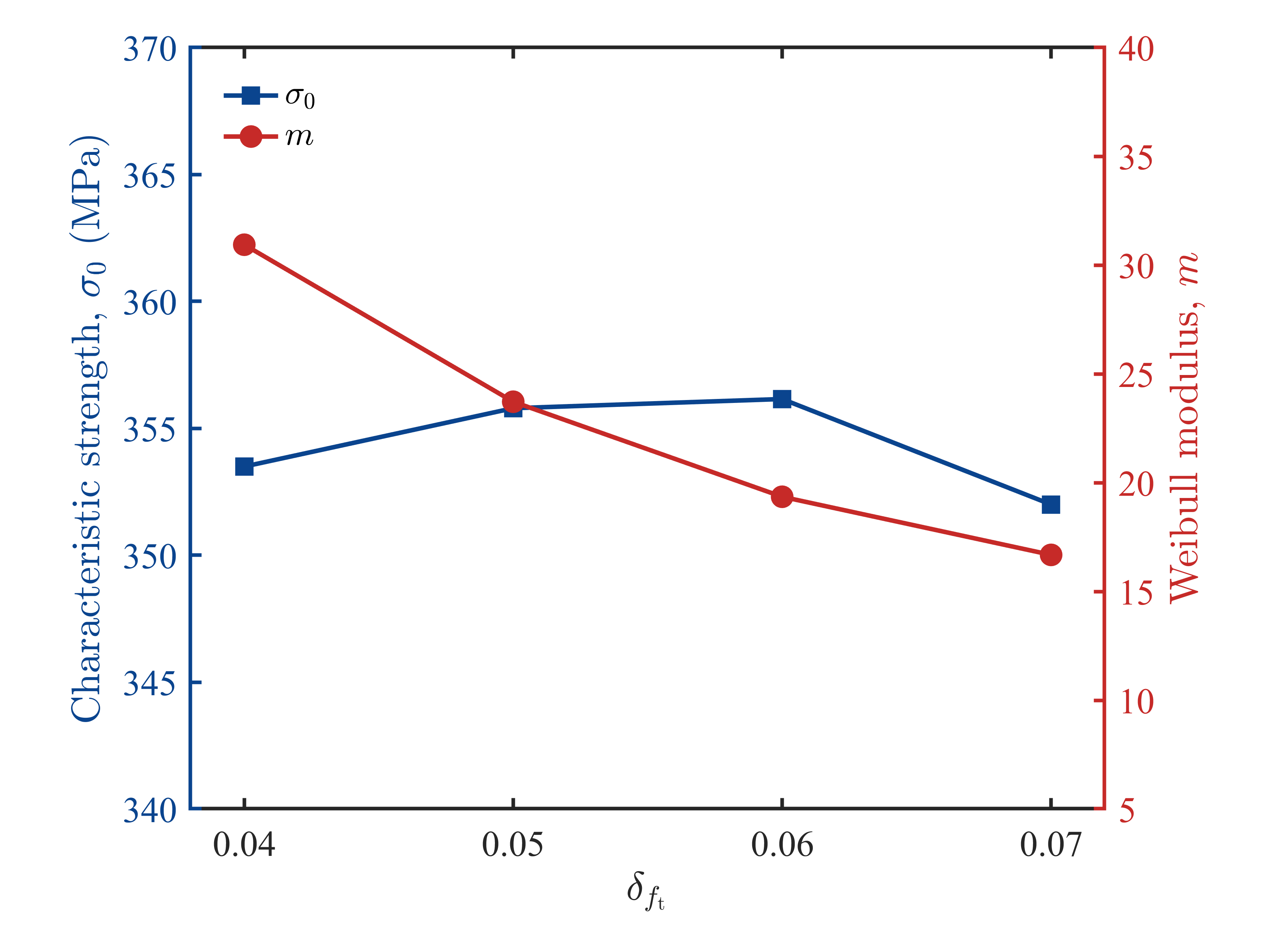}\caption{}\label{fig:param_d}
  \end{subfigure}
  \caption{Parametric study of the Weibull parameters: (a) Weibull plots for different mean tensile
  strengths ($\delta_{f_{\mathrm{t}}} = 0.045$); (b) Weibull plots for different coefficients of
  variation ($\mu_{f_{\mathrm{t}}} = 310$~MPa); (c) Weibull parameters versus the mean strength;
  (d) Weibull parameters versus the CoV.}
  \label{fig:param}
\end{figure}

\newpage
The Weibull fit to the simulated strengths (Fig.~\ref{fig:aln_weibull})
gave a modulus of $27.39$ and a characteristic strength of $353.3$~MPa.
These differed from the experimental estimates by $0.37\%$ and $0.67\%$,
respectively. The stationary field captures the observed scatter
because the local fracture properties vary between realizations even though
their probability distributions are the same at every point. A model with
fixed, spatially uniform properties gives a single strength for the same
geometry and loading.
We next varied the mean tensile strength $\mu_{f_{\mathrm{t}}}$ and its
CoV $\delta_{f_{\mathrm{t}}}$ separately, using $40$ realizations for each
parameter combination in Fig.~\ref{fig:param}. The first group covered mean
strengths of $280$, $300$, $320$ and $340$~MPa at a fixed CoV of $0.045$.
The second group covered CoVs of $0.04$, $0.05$, $0.06$ and $0.07$ at
a fixed mean of $310$~MPa.

Increasing $\mu_{f_{\mathrm{t}}}$ raised the characteristic flexural strength
$\sigma_0$, while the Weibull modulus $m$ ranged from $24.77$ to $28.77$
(Fig.~\ref{fig:param_a} and \ref{fig:param_c}). Increasing
$\delta_{f_{\mathrm{t}}}$ had a greater effect on the scatter
(Fig.~\ref{fig:param_b} and \ref{fig:param_d}). The characteristic strength
remained within $352.0$--$356.2$~MPa, whereas $m$ decreased
from $30.94$ to $16.68$.

\subsection{Three-point bending simulation of aluminosilicate glass with a zoned non-stationary
random field}
\label{sec:glass}

\begin{figure}[htbp]
  \centering
  \includegraphics[width=0.8\textwidth]{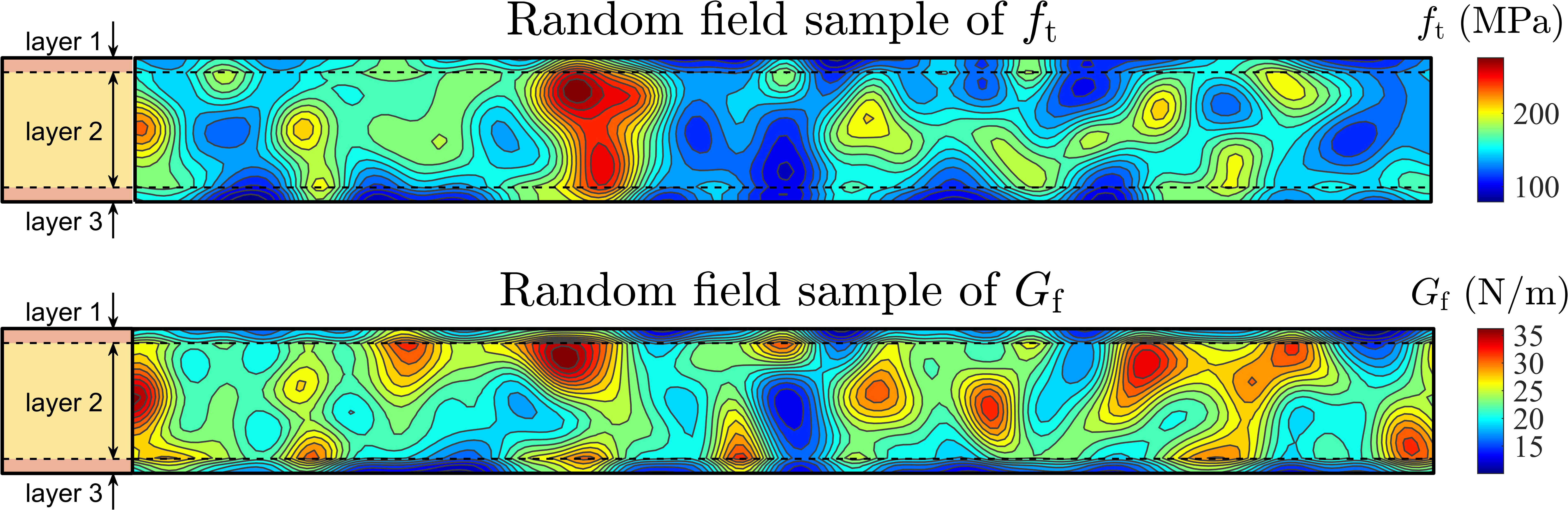}
  \caption{A representative zoned random field of the aluminosilicate glass: (top) tensile strength
  $f_{\mathrm{t}}$ and (bottom) fracture energy $G_{\mathrm{f}}$. Layer~2 is the core, and layers~1
  and 3 are the surface layers, which share the same (weaker) statistical parameters.}
  \label{fig:glass_rf}
\end{figure}

For glass, we compared a zoned non-stationary field with a stationary
control to assess the effect of surface weakening.
Figure~\ref{fig:glass_rf} shows the core (layer~2) between two symmetric
surface layers (layers~1 and~3). The surface layers share one set of
statistical parameters, giving two distinct zones ($N_{\mathrm{L}}=2$).
We prescribed lower mean values and higher CoVs of both tensile strength
and fracture energy for the surface zone than for the core.

\begin{figure}[htbp]
  \centering
  \captionsetup[subfigure]{skip=2.5pt}
  \begin{subfigure}{0.39\textwidth}
    \centering
    \includegraphics[trim={30bp 12bp 45bp 10bp},clip,height=0.715\linewidth]{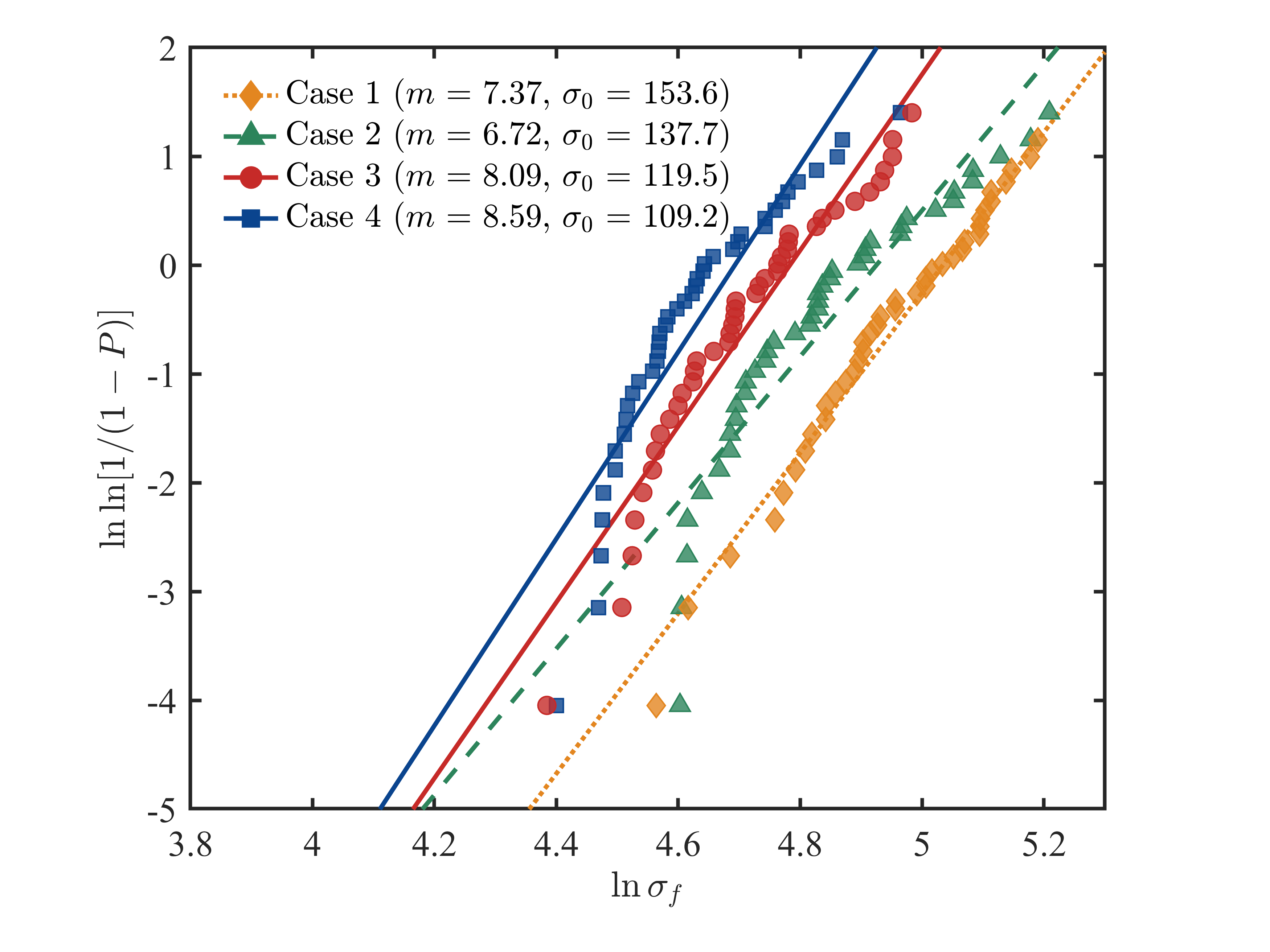}
    \caption{}\label{fig:glass_g1}
  \end{subfigure}\hspace{0.02\textwidth}
  \begin{subfigure}{0.39\textwidth}
    \centering
    \includegraphics[trim={21bp 12bp 11bp 10bp},clip,height=0.715\linewidth]{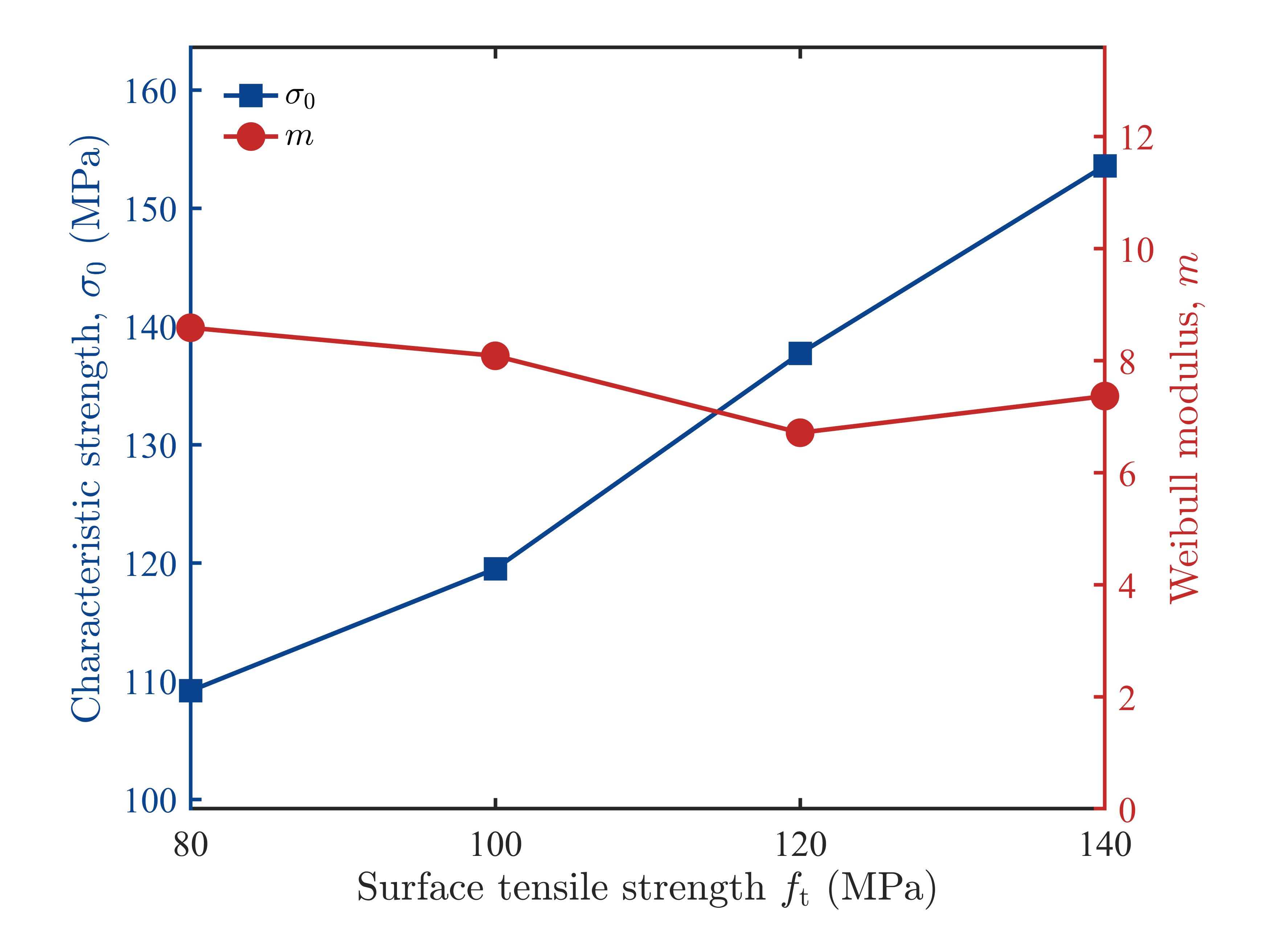}
    \caption{}\label{fig:glass_ft}
  \end{subfigure}\par

  \begin{subfigure}{0.39\textwidth}
    \centering
    \includegraphics[trim={30bp 12bp 45bp 10bp},clip,height=0.715\linewidth]{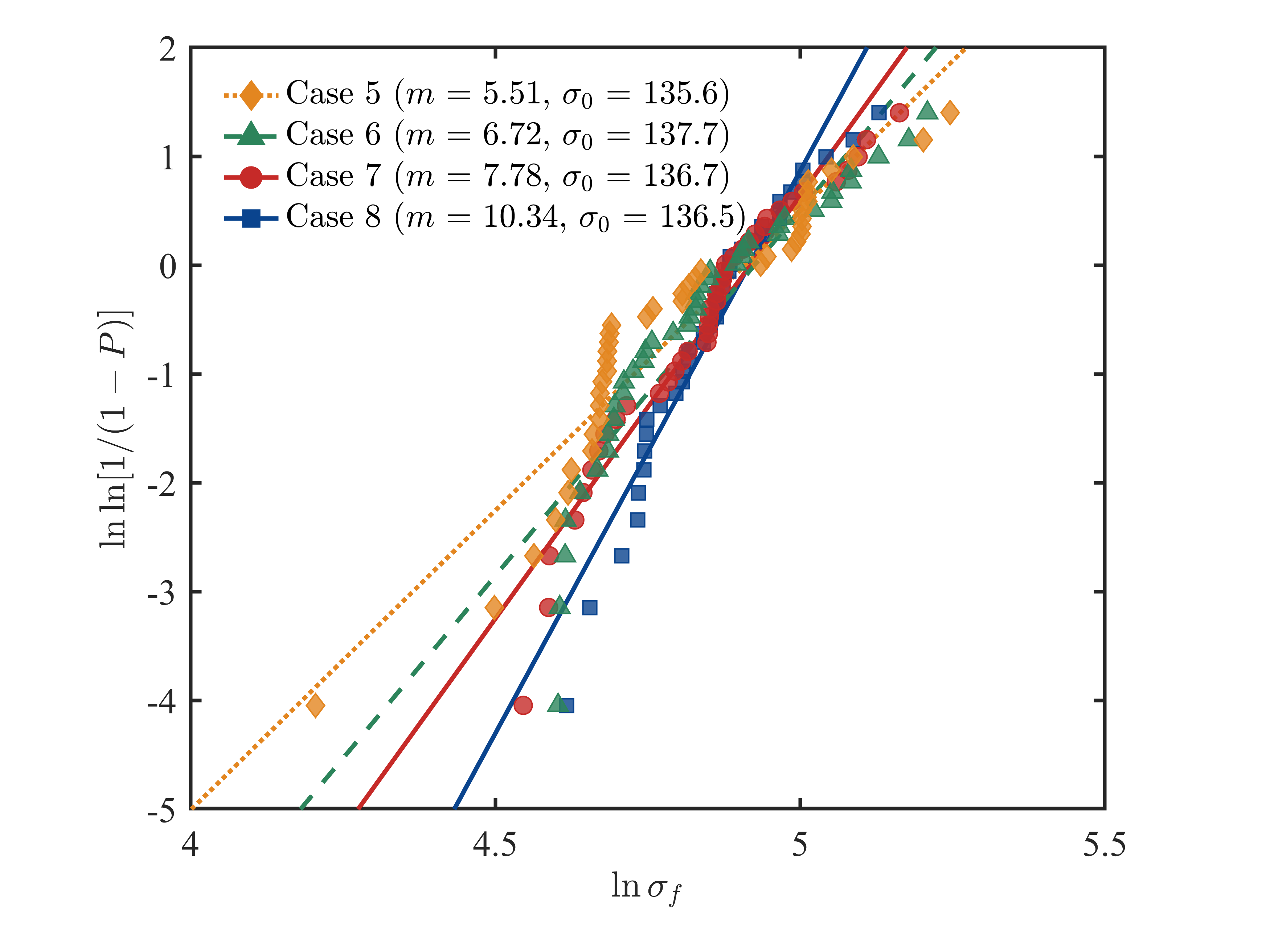}
    \caption{}\label{fig:glass_g2}
  \end{subfigure}\hspace{0.02\textwidth}
  \begin{subfigure}{0.39\textwidth}
    \centering
    \includegraphics[trim={21bp 12bp 11bp 10bp},clip,height=0.715\linewidth]{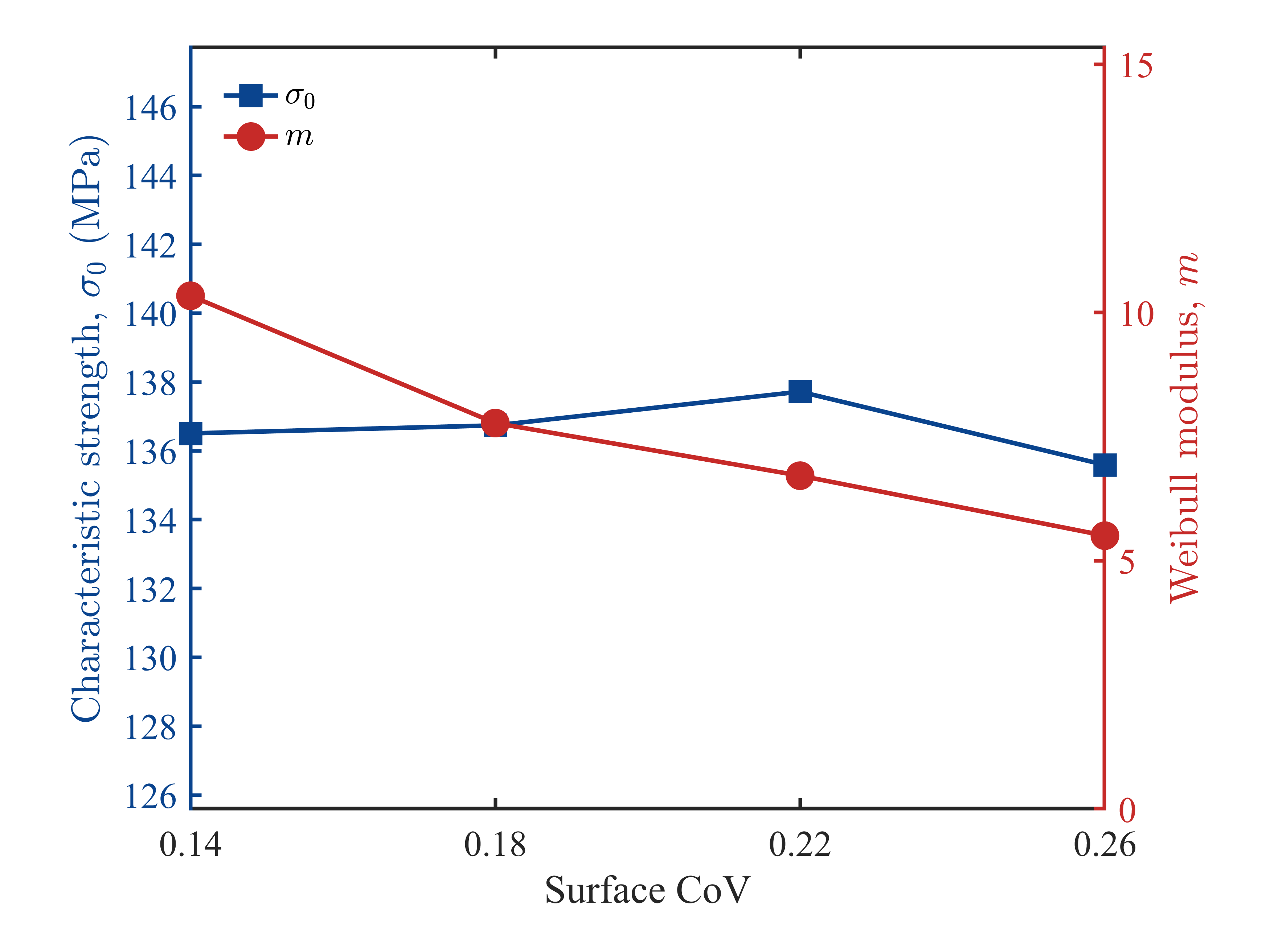}
    \caption{}\label{fig:glass_cov}
  \end{subfigure}\par

  \begin{subfigure}{0.39\textwidth}
    \centering
    \includegraphics[trim={30bp 12bp 45bp 10bp},clip,height=0.715\linewidth]{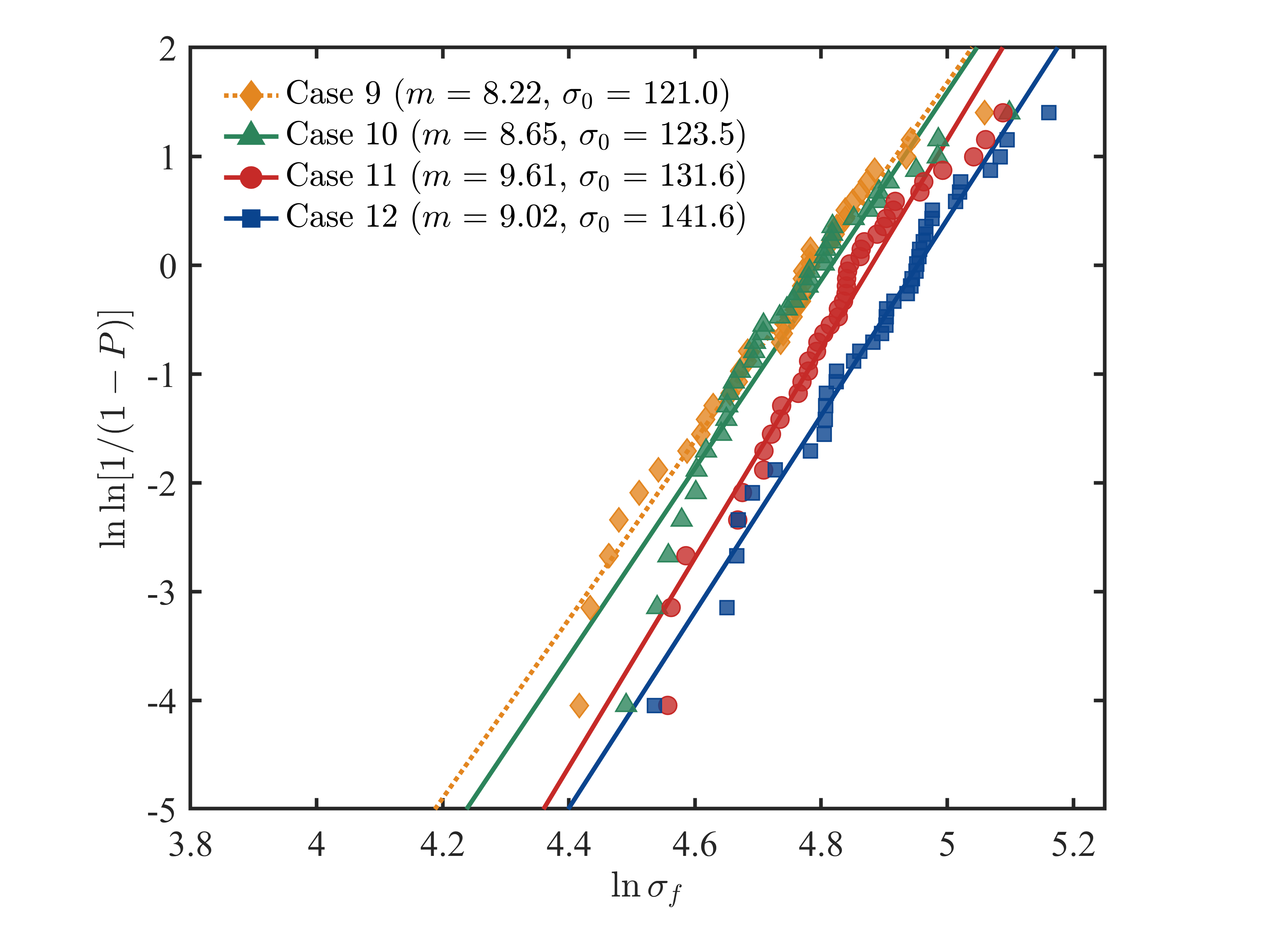}
    \caption{}\label{fig:glass_g3}
  \end{subfigure}\hspace{0.02\textwidth}
  \begin{subfigure}{0.39\textwidth}
    \centering
    \includegraphics[trim={21bp 12bp 11bp 10bp},clip,height=0.715\linewidth]{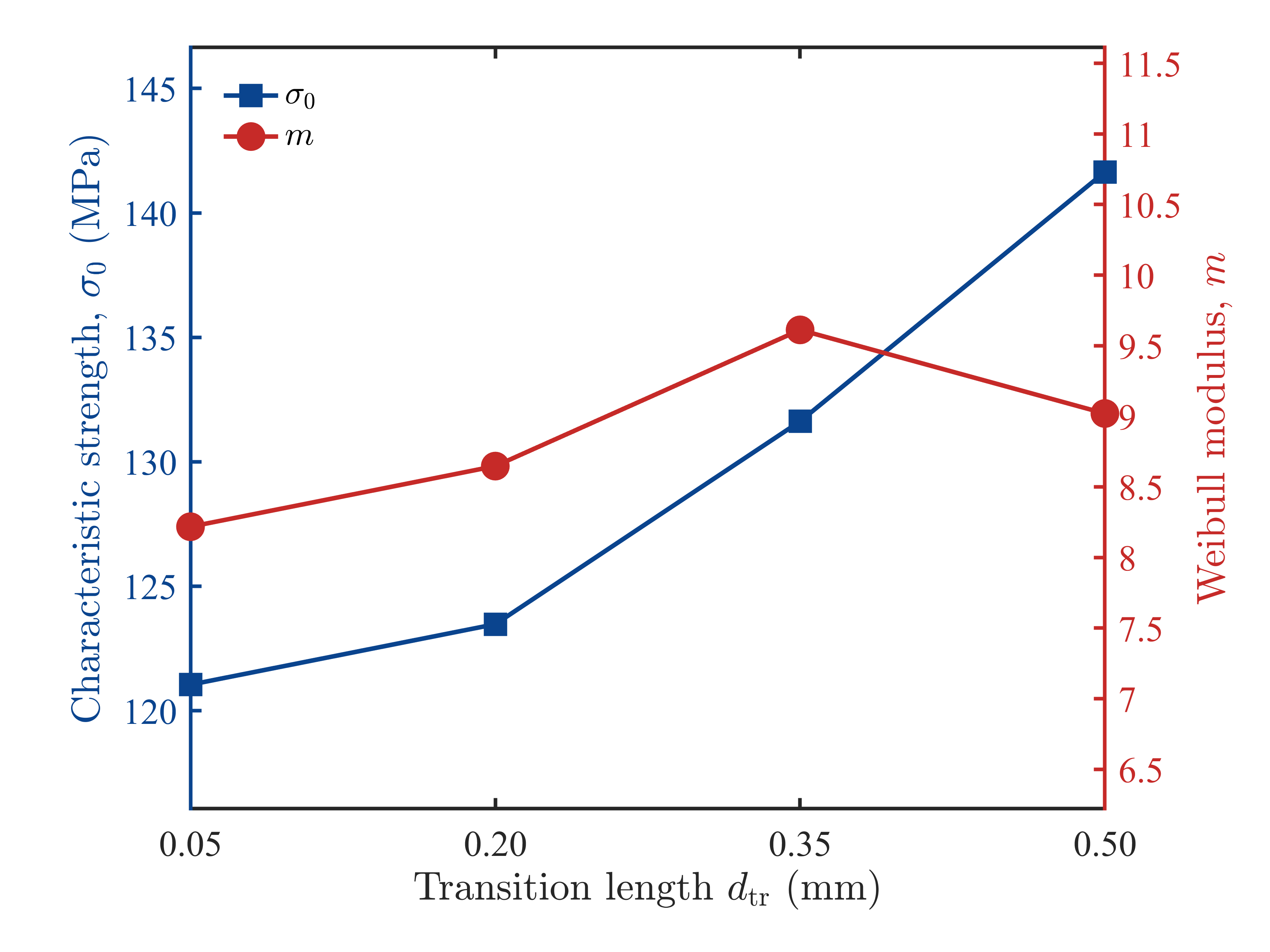}
    \caption{}\label{fig:glass_dtr}
  \end{subfigure}\par

  \begin{subfigure}{0.39\textwidth}
    \centering
    \includegraphics[trim={30bp 12bp 45bp 10bp},clip,height=0.715\linewidth]{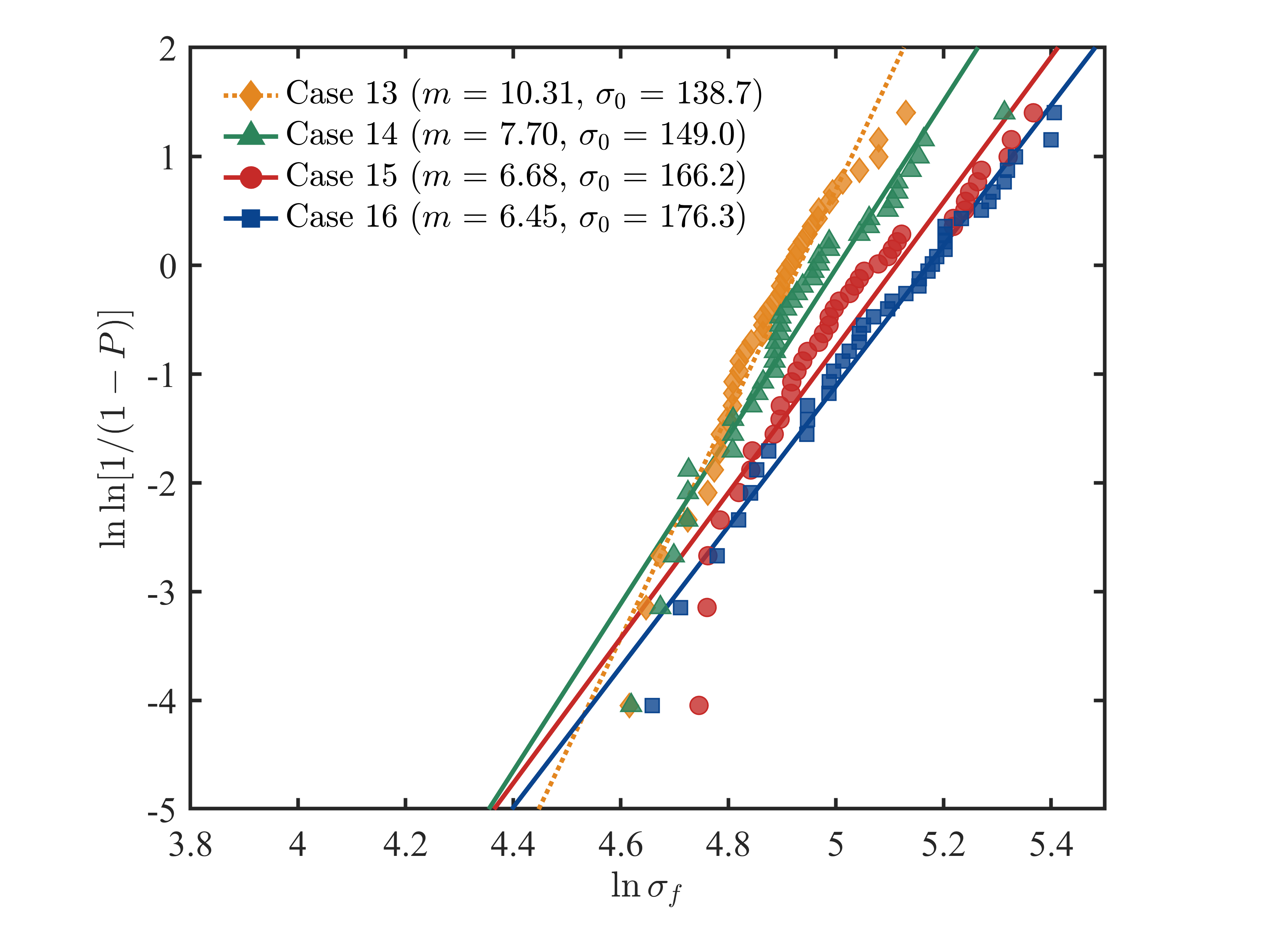}
    \caption{}\label{fig:glass_g4}
  \end{subfigure}\hspace{0.02\textwidth}
  \begin{subfigure}{0.39\textwidth}
    \centering
    \includegraphics[trim={21bp 12bp 11bp 10bp},clip,height=0.715\linewidth]{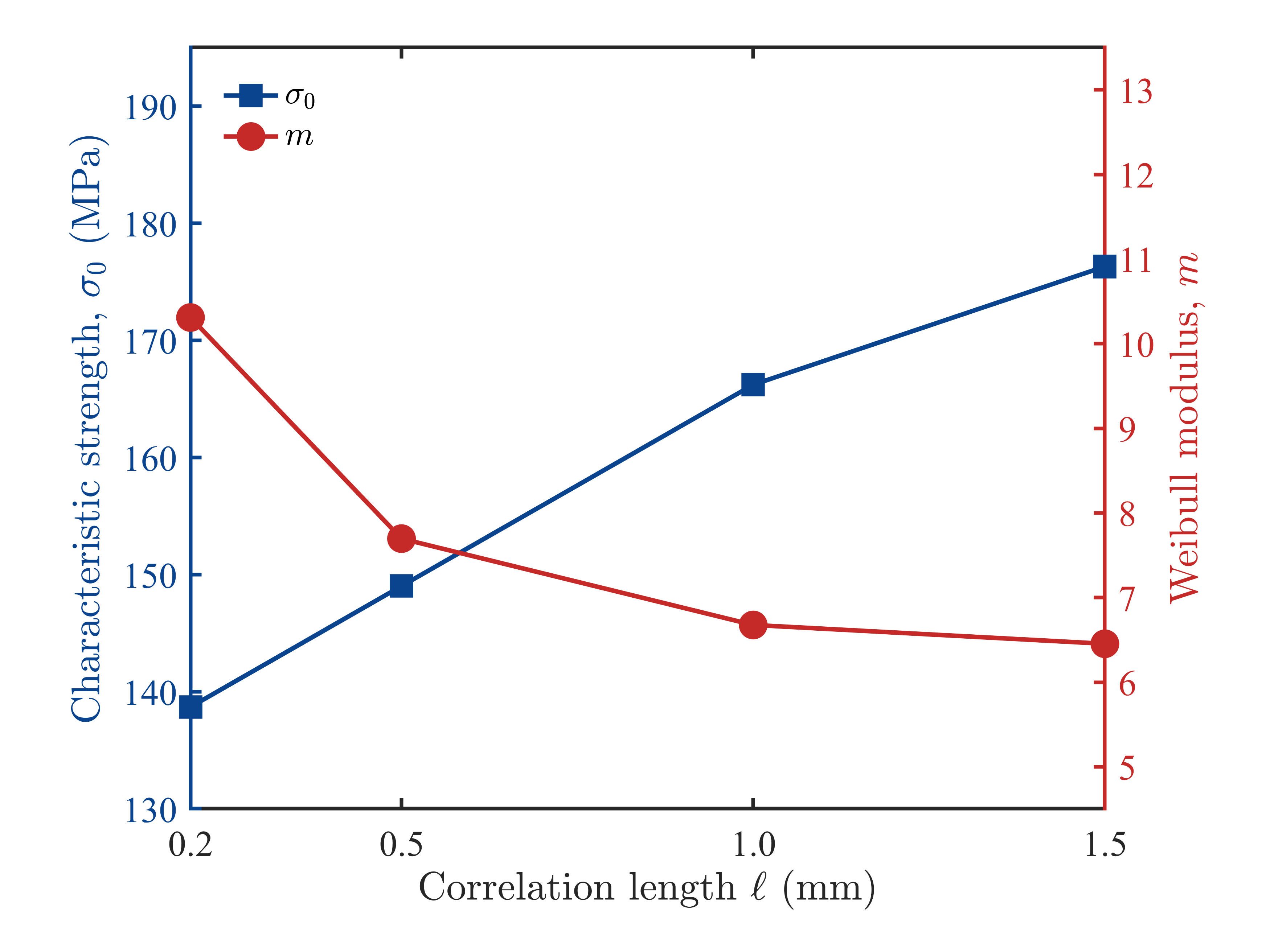}
    \caption{}\label{fig:glass_ell}
  \end{subfigure}
  \caption{Parametric study of the zoned glass model. (a,c,e,g) Weibull plots
  for Cases~\mbox{1--16}. Fitted $\sigma_0$ (MPa) and $m$ versus (b) surface tensile strength,
  (d) surface CoV, (f) transition length $d_{\mathrm{tr}}$ and (h) correlation length $\ell$.}
  \label{fig:glass_param}
\end{figure}

\begin{figure}[htbp]
  \centering
  \begin{subfigure}{0.48\textwidth}
    \includegraphics[trim={3.1bp 5bp 4.4bp 4.3bp},clip,width=\linewidth]{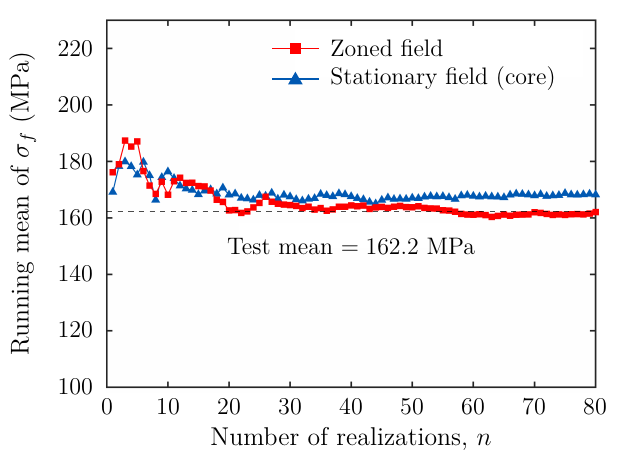}\caption{}\label{fig:glass_mean}
  \end{subfigure}\hfill
  \begin{subfigure}{0.48\textwidth}
    \includegraphics[trim={3.1bp 5bp 4.4bp 4.3bp},clip,width=\linewidth]{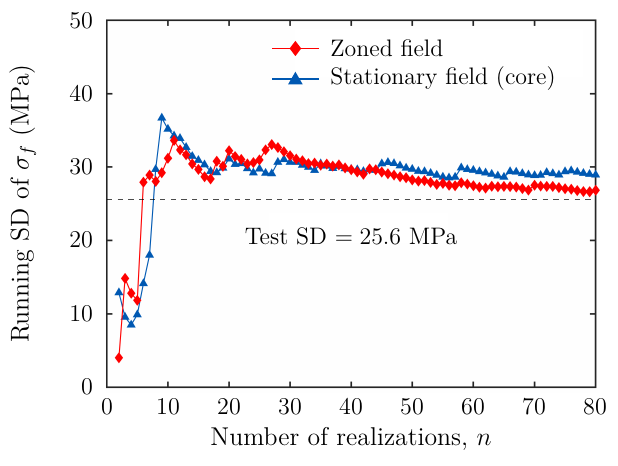}\caption{}\label{fig:glass_std}
  \end{subfigure}

  \vspace{6pt}

  \begin{subfigure}{0.48\textwidth}
    \includegraphics[trim={3.1bp 5bp 4.4bp 4.3bp},clip,width=\linewidth]{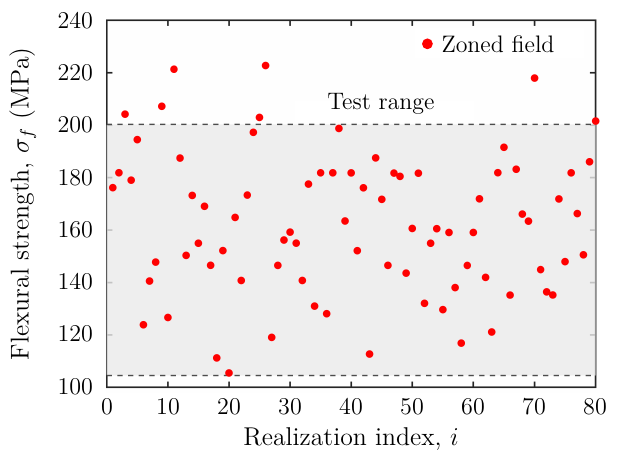}\caption{}\label{fig:glass_range}
  \end{subfigure}\hfill
  \begin{subfigure}{0.48\textwidth}
    \includegraphics[trim={3.1bp 5bp 4.4bp 4.3bp},clip,width=\linewidth]{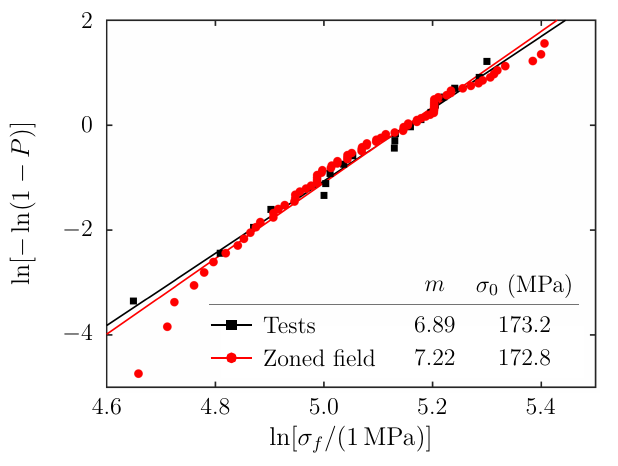}\caption{}\label{fig:glass_weibull}
  \end{subfigure}
  \caption{Flexural strength of aluminosilicate glass in three-point bending.
(a) Running mean and (b) running sample SD for the zoned field
and the stationary field with uniform core statistics. Dashed lines mark
the corresponding values from $20$ tests. (c) Flexural strengths for the $80$ realizations
of the zoned field, with the measured range shaded. (d) Weibull plots for the tests and the zoned field.
Symbols denote ranked observations and lines denote the fitted distributions.}
  \label{fig:glass_comparison}
\end{figure}

We used $E_0 = 75$~GPa and $\nu_0 = 0.22$ for all glass
simulations~\cite{sheikh2019dynamic}. Table~\ref{tab:param_study}
summarizes the four groups of simulations.
Groups~1 and~2 vary the mean tensile strengths and the CoVs, respectively,
in both the core and the surface zones. Groups~3 and~4 examine the effects of varying the transition
length $d_{\mathrm{tr}}$ and the correlation length $\ell$, respectively.
Each of the $16$ cases in Fig.~\ref{fig:glass_param} involved $40$ realizations.
Case~16 used the first $40$ of the $80$ zoned-field realizations shown in
Fig.~\ref{fig:glass_comparison}(c).

\begin{table}[htbp]
\centering
\footnotesize
\caption{Parameters for the four groups of glass simulations.
The values of $f_{\mathrm{t}}$ and $G_{\mathrm{f}}$ are the prescribed means
for each zone. Both properties have the same CoV within each zone.
The core half-thickness was fixed at $h_c=0.8$~mm in all 16 cases.}
\label{tab:param_study}
\renewcommand{\arraystretch}{0.92}
\setlength{\aboverulesep}{1.5pt}
\setlength{\belowrulesep}{1.9pt}
\begin{tabular}{llcccc}
\toprule
\multicolumn{6}{c}{\textbf{Group 1} (vary $f_{\mathrm{t}}$, Cases 1--4)} \\
\cmidrule(lr){1-6}
Region & Parameter & Case 1 & Case 2 & Case 3 & Case 4 \\
\midrule
\multirow{3}{*}{Core}
  & $f_{\mathrm{t}}$ (MPa)                   & 160 & 140 & 120 & 100 \\
  & $G_{\mathrm{f}}$ (N/m)                   & \multicolumn{4}{c}{50} \\
  & CoV ($f_{\mathrm{t}}$, $G_{\mathrm{f}}$) & \multicolumn{4}{c}{0.18} \\
\cmidrule(lr){1-6}
\multirow{3}{*}{Surface}
  & $f_{\mathrm{t}}$ (MPa)                   & 140 & 120 & 100 & 80 \\
  & $G_{\mathrm{f}}$ (N/m)                   & \multicolumn{4}{c}{35} \\
  & CoV ($f_{\mathrm{t}}$, $G_{\mathrm{f}}$) & \multicolumn{4}{c}{0.22} \\
\cmidrule(lr){1-6}
\multicolumn{2}{l}{$d_{\mathrm{tr}}$ (mm)} & \multicolumn{4}{c}{0.1} \\
\midrule
\multicolumn{6}{c}{\textbf{Group 2} (vary CoV, Cases 5--8)} \\
\cmidrule(lr){1-6}
Region & Parameter & Case 5 & Case 6 & Case 7 & Case 8 \\
\midrule
\multirow{3}{*}{Core}
  & $f_{\mathrm{t}}$ (MPa)                   & \multicolumn{4}{c}{140} \\
  & $G_{\mathrm{f}}$ (N/m)                   & \multicolumn{4}{c}{50} \\
  & CoV ($f_{\mathrm{t}}$, $G_{\mathrm{f}}$) & 0.22 & 0.18 & 0.14 & 0.10 \\
\cmidrule(lr){1-6}
\multirow{3}{*}{Surface}
  & $f_{\mathrm{t}}$ (MPa)                   & \multicolumn{4}{c}{120} \\
  & $G_{\mathrm{f}}$ (N/m)                   & \multicolumn{4}{c}{35} \\
  & CoV ($f_{\mathrm{t}}$, $G_{\mathrm{f}}$) & 0.26 & 0.22 & 0.18 & 0.14 \\
\cmidrule(lr){1-6}
\multicolumn{2}{l}{$d_{\mathrm{tr}}$ (mm)} & \multicolumn{4}{c}{0.1} \\
\midrule
\multicolumn{6}{c}{\textbf{Group 3} (vary $d_{\mathrm{tr}}$, Cases 9--12)} \\
\cmidrule(lr){1-6}
Region & Parameter & Case 9 & Case 10 & Case 11 & Case 12 \\
\midrule
\multirow{3}{*}{Core}
  & $f_{\mathrm{t}}$ (MPa)                   & \multicolumn{4}{c}{140} \\
  & $G_{\mathrm{f}}$ (N/m)                   & \multicolumn{4}{c}{50} \\
  & CoV ($f_{\mathrm{t}}$, $G_{\mathrm{f}}$) & \multicolumn{4}{c}{0.18} \\
\cmidrule(lr){1-6}
\multirow{3}{*}{Surface}
  & $f_{\mathrm{t}}$ (MPa)                   & \multicolumn{4}{c}{100} \\
  & $G_{\mathrm{f}}$ (N/m)                   & \multicolumn{4}{c}{35} \\
  & CoV ($f_{\mathrm{t}}$, $G_{\mathrm{f}}$) & \multicolumn{4}{c}{0.22} \\
\cmidrule(lr){1-6}
\multicolumn{2}{l}{$d_{\mathrm{tr}}$ (mm)} & 0.05 & 0.20 & 0.35 & 0.50 \\
\midrule
\multicolumn{6}{c}{\textbf{Group 4} (vary $\ell$, Cases 13--16)} \\
\cmidrule(lr){1-6}
Region & Parameter & Case 13 & Case 14 & Case 15 & Case 16 \\
\midrule
\multirow{3}{*}{Core}
  & $f_{\mathrm{t}}$ (MPa) & \multicolumn{4}{c}{165} \\
  & $G_{\mathrm{f}}$ (N/m) & \multicolumn{4}{c}{33} \\
  & CoV ($f_{\mathrm{t}}$, $G_{\mathrm{f}}$) & \multicolumn{4}{c}{0.18} \\
\cmidrule(lr){1-6}
\multirow{3}{*}{Surface}
  & $f_{\mathrm{t}}$ (MPa) & \multicolumn{4}{c}{150} \\
  & $G_{\mathrm{f}}$ (N/m) & \multicolumn{4}{c}{25} \\
  & CoV ($f_{\mathrm{t}}$, $G_{\mathrm{f}}$) & \multicolumn{4}{c}{0.22} \\
\cmidrule(lr){1-6}
\multicolumn{2}{l}{$d_{\mathrm{tr}}$ (mm)} & \multicolumn{4}{c}{0.3} \\
\multicolumn{2}{l}{$\ell$ (mm)} & 0.2 & 0.5 & 1.0 & 1.5 \\
\bottomrule
\end{tabular}
\end{table}

\clearpage
The trends in Fig.~\ref{fig:glass_param}(a)--(d) are consistent with those
reported for AlN in Section~\ref{sec:aln}. In Group~1, raising the mean tensile
strengths of the core and surface zones together increased the characteristic
flexural strength $\sigma_0$. In Group~2, the Weibull modulus $m$ decreased as
the CoVs of $f_{\mathrm{t}}$ and $G_{\mathrm{f}}$ increased in both zones.
In Group~3, the characteristic flexural strength increased with the
transition length $d_{\mathrm{tr}}$ [Fig.~\ref{fig:glass_param}(e,f)]. For a
given core half-thickness $h_c$, a larger $d_{\mathrm{tr}}$ slows the decay of
the core weight toward the surface [Eq.~\eqref{eq:core_surf_weight}].

In Group~4 of Table~\ref{tab:param_study}, we examined four correlation
lengths, $\ell=0.2$, $0.5$, $1.0$ and $1.5$~mm (Cases~13--16 in
Fig.~\ref{fig:glass_param}(g,h)). At the baseline value of $1.5$~mm,
Eq.~\eqref{eq:autocorr} gives a correlation of $0.986$ between the standardized Gaussian
values at the tensile surface and the core boundary directly above it.
This strong correlation limits random differences across the surface
layer. The bending stress is highest at the lower surface, where the
mean tensile strength is lowest. Cracks initiated predominantly at this
surface for all four values of $\ell$.

As $\ell$ increased from $0.2$ to $1.5$~mm, the fitted characteristic
strength $\sigma_0$ increased by $27.1\%$, from $138.7$ to $176.3$~MPa. This trend is consistent with a weakest-link
interpretation. Because the correlation is isotropic, a shorter
$\ell$ also reduces the correlation along the beam. The highly stressed
region then contains more nearly independent sites, increasing the
chance of encountering a locally weak site. The Weibull modulus $m$
decreased from $10.31$ to $6.45$ as $\ell$ increased, indicating greater
relative scatter in flexural strength.

The parameter study in Table~\ref{tab:param_study} guided the
calibration of the zoned model to the measured distribution of glass
flexural strength. Table~\ref{tab:glass_params} lists the inputs used in
the comparison with the stationary control. The surface-zone means and
CoVs enter the log-space interpolation. The local distributions at the
outer surfaces also depend on the core statistics because the core
weight remains positive there.

We treated the mean fracture energies as effective model parameters.
For linear softening, the admissibility condition in
Section~\ref{sec:admissibility} requires $b\leq 2E_0G_{\mathrm{f}}/(\pi f_{\mathrm{t}}^2)$
throughout the specimen. At fixed $E_0$ and $f_{\mathrm{t}}$, increasing
$G_{\mathrm{f}}$ raises the local upper bound on $b$, allowing a coarser
mesh at the same $h_{\mathrm{e}}/b$ ratio. To limit the cost of the MC
simulations, we adopted elevated mean fracture energies of $33$~N/m for
the core and $25$~N/m for the surface zone.

\begin{table}[htbp]
\footnotesize
  \centering
  \caption{Material and random-field parameters for aluminosilicate glass. The stationary control uses the core statistics throughout.}
  \label{tab:glass_params}
  \begin{tabular}{lcccc}
    \toprule
    Parameter & Symbol & Core & Surface & Unit \\
    \midrule
    Elastic modulus               & $E_0$                     & \multicolumn{2}{c}{75}   & GPa \\
    Poisson's ratio               & $\nu_0$                   & \multicolumn{2}{c}{0.22} & --  \\
    Mean tensile strength         & $\mu_{f_{\mathrm{t}}}$    & 165  & 150  & MPa \\
    Mean fracture energy          & $\mu_{G_{\mathrm{f}}}$    & 33   & 25   & N/m \\
    CoV of $f_{\mathrm{t}}$, $G_{\mathrm{f}}$ & $\delta$      & 0.18 & 0.22 & --  \\
    Core half-thickness           & $h_c$                     & \multicolumn{2}{c}{0.8}  & mm  \\
    Transition length             & $d_{\mathrm{tr}}$         & \multicolumn{2}{c}{0.3}  & mm  \\
    Correlation length            & $\ell$                    & \multicolumn{2}{c}{1.5}  & mm  \\
    Phase-field length scale      & $b$                       & \multicolumn{2}{c}{0.02} & mm  \\
    Random-field grid size        & $h_{\mathrm{s}}$          & \multicolumn{2}{c}{0.1}  & mm  \\
    Element size                  & $h_{\mathrm{e}}$          & \multicolumn{2}{c}{0.01} & mm  \\
    Cross-correlation coefficient & $\bar{\rho}_{12}$         & \multicolumn{2}{c}{0.5}  & --  \\
    MC realizations per field & $N$                       & \multicolumn{2}{c}{80}   & --  \\
    \bottomrule
  \end{tabular}
\end{table}

\newpage
We compared the calibrated zoned model with a stationary control that
used the core statistics in Table~\ref{tab:glass_params} throughout the
specimen. Both models used the same geometry, mesh and correlation
parameters, with $80$ realizations each.
In both models, cracks initiated predominantly at the lower surface, where
the tensile stress due to bending is highest. The stress gradient can thus
favor crack initiation at the tensile surface even when the material
statistics are independent of depth.

Fig.~\ref{fig:glass_comparison}(a,b) shows the running mean and sample SD
of the flexural strength calculated from the peak load.
After $80$ realizations, the stationary field gave a mean of $168.2$~MPa
and an SD of $28.9$~MPa. With the core statistics held fixed,
the zoned field gave $162.0$ and $26.8$~MPa, respectively, closer to the
values of $162.2$ and $25.6$~MPa measured in $20$ tests.
The lowest strength predicted by the zoned field was close to the measured
minimum, and several realizations exceeded the measured maximum
[Fig.~\ref{fig:glass_comparison}(c)]. The Weibull fits in
Fig.~\ref{fig:glass_comparison}(d) gave a characteristic strength of
$172.8$~MPa and a modulus of $7.22$ for the zoned field, compared with
$173.2$~MPa and $6.89$ for the tests. A stationary field calibrated
separately could also yield similar strength statistics.

\begin{figure}[htbp]
  \centering
  \begin{subfigure}{0.65\textwidth}
    \centering
    \includegraphics[trim={0bp 9bp 0bp 9bp},clip,width=\linewidth]{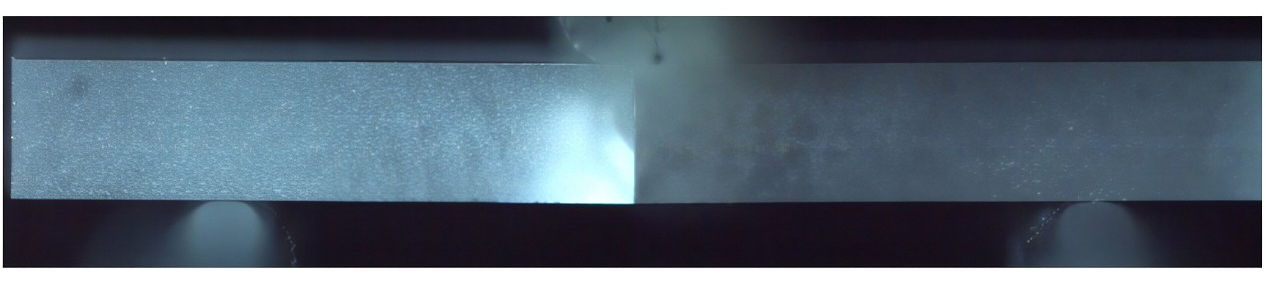}\\[2pt]
    \includegraphics[width=\linewidth]{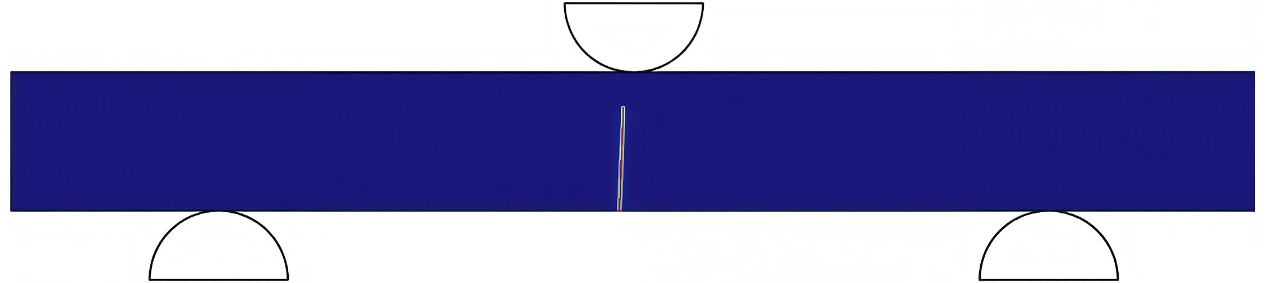}
    \caption{}\label{fig:crack1}
  \end{subfigure}

  \vspace{8pt}

  \begin{subfigure}{0.65\textwidth}
    \centering
    \includegraphics[trim={0bp 9bp 0bp 9bp},clip,width=\linewidth]{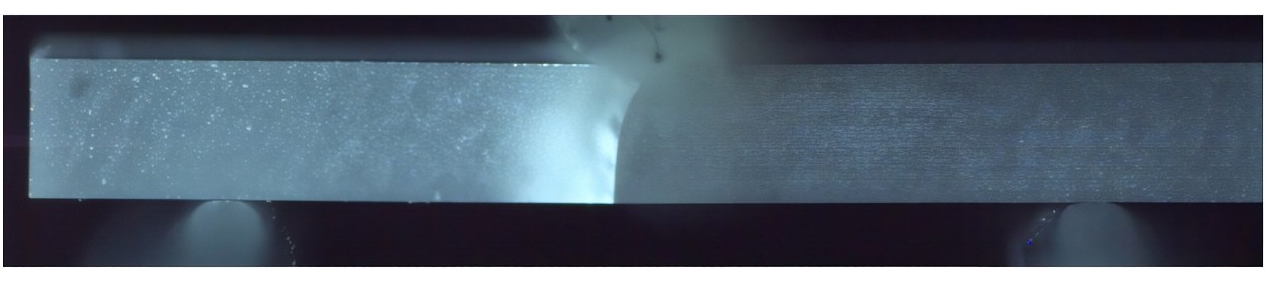}\\[2pt]
    \includegraphics[width=\linewidth]{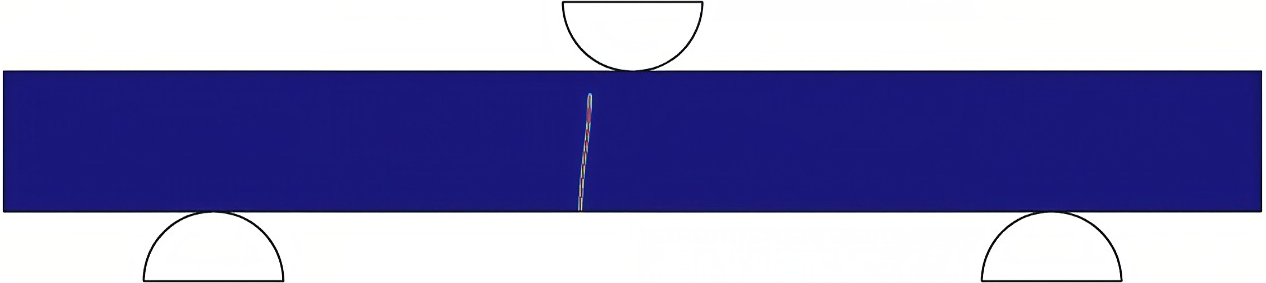}
    \caption{}\label{fig:crack2}
  \end{subfigure}

  \vspace{8pt}

  \begin{subfigure}{0.65\textwidth}
    \centering
    \includegraphics[trim={0bp 9bp 0bp 9bp},clip,width=\linewidth]{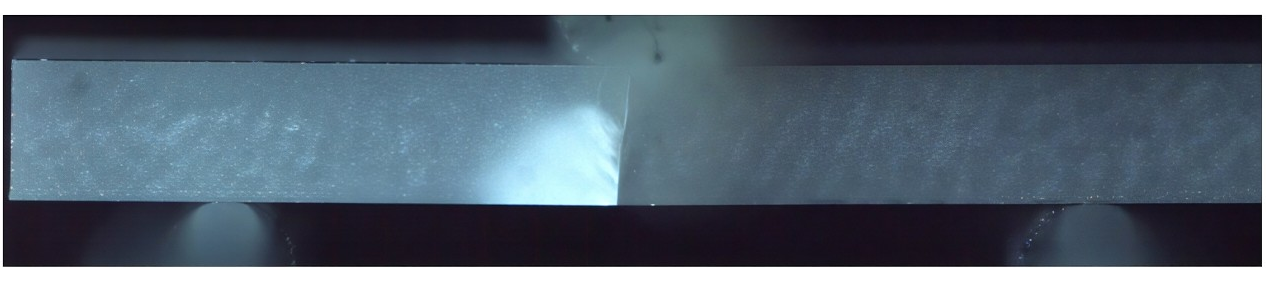}\\[2pt]
    \includegraphics[width=\linewidth]{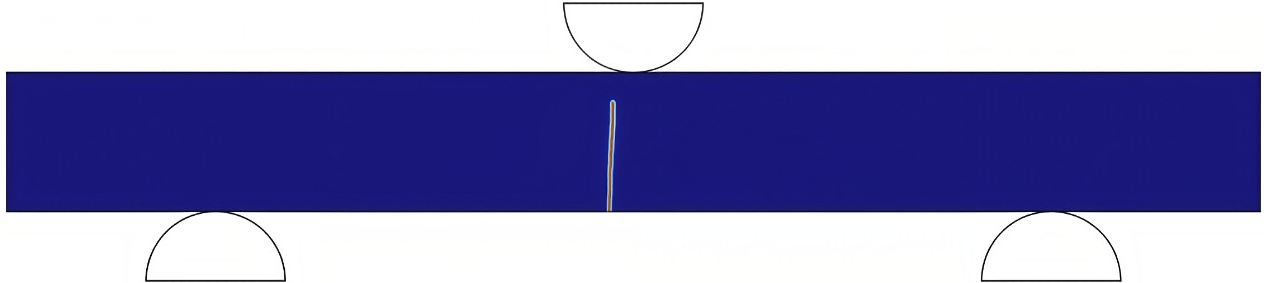}
    \caption{}\label{fig:crack3}
  \end{subfigure}
  \caption{Representative crack paths in aluminosilicate glass under three-point
bending. Each panel shows a high-speed image (top) and an independent
simulation (bottom).}
  \label{fig:crack_comparison}
\end{figure}

\begin{figure}[!htbp]
  \centering
  \includegraphics[trim={4.6bp 2.6bp 7.1bp 5.6bp},clip,width=\linewidth]{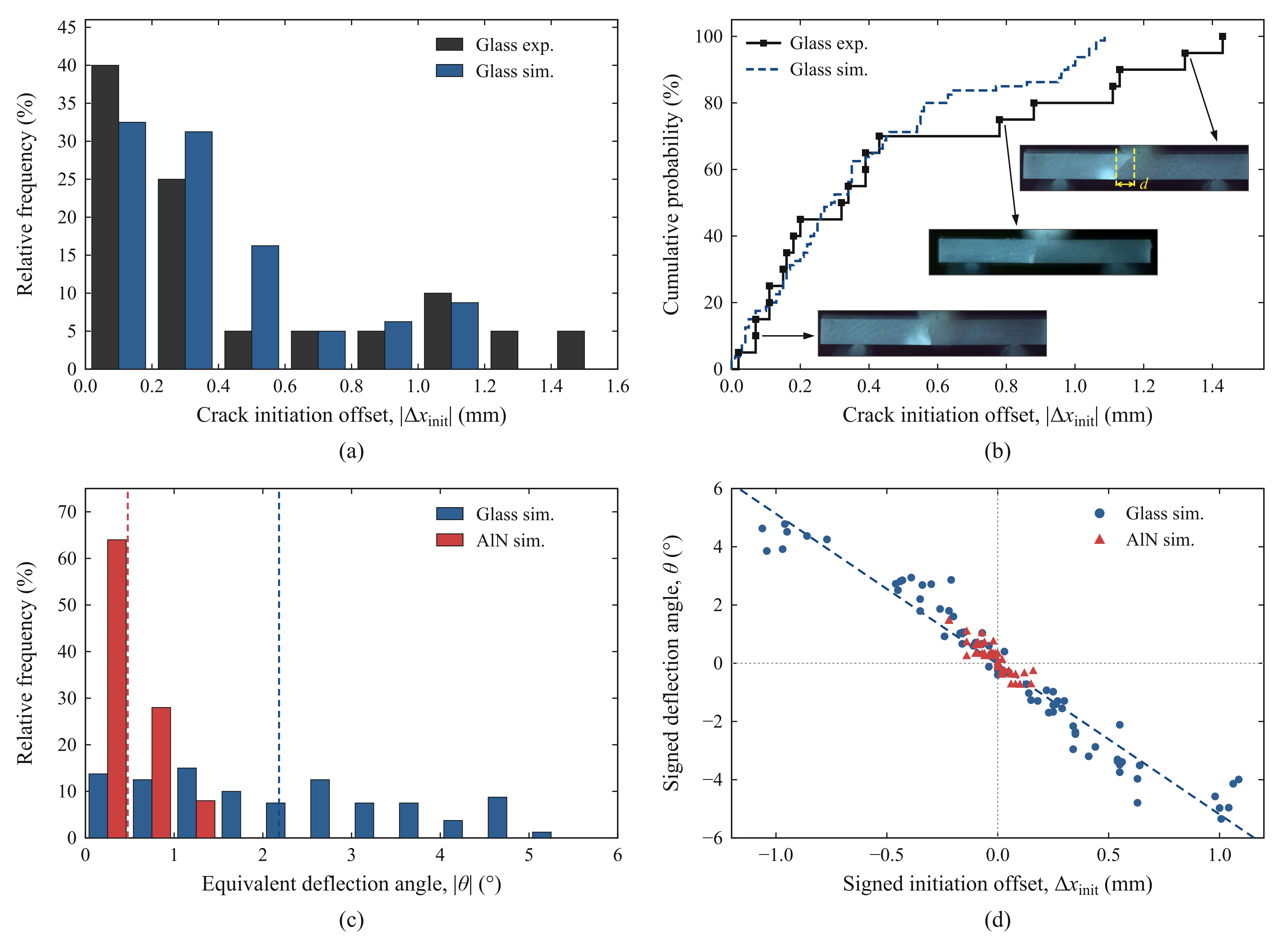}
  \caption{Crack initiation and deflection in three-point bending.
(a,b) Relative frequencies and empirical cumulative distributions of the
absolute initiation offset for glass. (c,d) Simulated deflection angles
and their dependence on the initiation offset for glass and AlN.
Vertical dashed lines in (c) indicate the mean values.}
  \label{fig:crack_statistics}
\end{figure}

\newpage
We next examined how the initiation sites were distributed along the
tensile surface.
Figure~\ref{fig:crack_comparison} illustrates representative crack paths in glass.
For each test, we measured the horizontal distance in pixels between the
crack initiation site and the midspan loading line. We converted this distance
to millimeters using the calibrated image scale.
Figure~\ref{fig:crack_statistics}(a,b) compares the distributions of the absolute
initiation offset $|\Delta x_{\mathrm{init}}|$ for the $20$ glass tests and
$80$ zoned-field simulations. The median offsets
were $0.330$~mm in the experiments and $0.295$~mm in the simulations.
Approximately two-thirds of the cracks initiated within $0.4$~mm of
midspan in both groups.

Light scattering, crack branching and specimen fragmentation
prevented consistent measurements of crack deflection across all glass tests.
Figure~\ref{fig:crack_statistics}(c,d) therefore compares the $80$ zoned-field
simulations of glass with the $50$ stationary-field simulations of AlN.
With the loading line at $x=0$, the signed initiation offset is
$\Delta x_{\mathrm{init}}=x_{\mathrm{init}}$. After excluding isolated contact
damage, we identified the crack tip $(x_{\mathrm{tip}},y_{\mathrm{tip}})$ as
the highest point of the connected region with $d\geq 0.8$ extending from
the initiation site $(x_{\mathrm{init}},y_{\mathrm{init}})$. This point need
not lie on the top surface. We define the signed deflection angle $\theta$
as the rotation from the vertical to the line joining these two points,
\[
\theta=\arctan\left(
\frac{x_{\mathrm{tip}}-x_{\mathrm{init}}}
     {y_{\mathrm{tip}}-y_{\mathrm{init}}}
\right),
\]
where $y_{\mathrm{init}}=-1$~mm and positive angles indicate rightward deflection.
The mean absolute crack deflection angle was $2.18^\circ$ for glass and
$0.48^\circ$ for AlN. The glass simulations exhibited greater variability
in both crack initiation and deflection. For both materials, the negative
correlation between the signed initiation offset and the deflection angle
indicates that cracks initiating away from midspan generally deflected
toward the loading line.

\clearpage
\section{Conclusions}
\label{sec:conclusion}

This work extends the stochastic PF-CZM by introducing a zoned,
non-stationary, cross-correlated random field for tensile strength and
fracture energy.
Partition-of-unity weights allow the statistical parameters of both
properties to vary continuously through the thickness, enabling surface
weakening to be characterized independently of the loading-induced stress
gradient. The formulation accommodates an arbitrary number of layers and
retains the Karhunen--Lo\`{e}ve basis of the underlying stationary Gaussian
fields without requiring a finite element mesh conforming to the zone
boundaries.

Three-point bending tests and Monte Carlo simulations were conducted
on AlN ceramic and aluminosilicate glass. For AlN, the stationary random
field reproduced the measured mean and scatter of flexural strength, with
both fitted Weibull parameters differing from the experimental values by
less than $1\%$.
For aluminosilicate glass, both the stationary and zoned fields
predicted crack initiation predominantly at the tensile surface. With the
core statistics held fixed, introducing surface weakening brought the
predicted mean and standard deviation of flexural strength closer to the
measured values.
The zoned model also captured the variability in crack initiation
locations around midspan and qualitatively reproduced the observed crack
deflection.

The parametric study showed that increasing the mean tensile strength
increased the characteristic flexural strength, whereas increasing the
coefficients of variation of the material properties reduced the Weibull
modulus. For glass, a longer transition length increased the contribution
of the core properties near the surface, leading to a higher characteristic
flexural strength.
Increasing the correlation length also increased the characteristic
flexural strength but reduced the Weibull modulus.

\begin{samepage}
The proposed model allows the influence of surface damage on the
strength distribution of brittle components to be quantified while keeping
the core properties fixed. Once calibrated and validated against
experimental data, it could help assess how different machining processes
affect the reliability of glass and ceramic components. In future work,
the model could be combined with a depth-dependent residual stress field
to investigate how the relative depths of the surface compressive layer
and the damaged layer affect crack initiation and the probability of
failure in thermally tempered and chemically strengthened
glass~\cite{wang2021effect}.
\par
\end{samepage}

\section*{Acknowledgments}

This research was supported by the National Natural Science Foundation of China (Grant Nos.~12672250, 12402447, and~W2431038). Yanpeng Gong gratefully acknowledges the Alexander von Humboldt Foundation for its formative role in his academic development.

\bibliographystyle{elsarticle-num}
\bibliography{SPFCZM_ref_lib.bib}

\begin{thebibliography}{10}
\expandafter\ifx\csname url\endcsname\relax
  \def\url#1{\texttt{#1}}\fi
\expandafter\ifx\csname urlprefix\endcsname\relax\def\urlprefix{URL }\fi
\expandafter\ifx\csname href\endcsname\relax
  \def\href#1#2{#2} \def\path#1{#1}\fi

\bibitem{baek2022aln}
S.-H. Baek, H.~Jeong, S.-S. Ryu, {AlN} with high strength and high thermal
  conductivity based on an {MCAS-Y$_2$O$_3$-YSZ} multi-additive system, Journal
  of the European Ceramic Society 42~(3) (2022) 898--904.
\newblock \href {https://doi.org/10.1016/j.jeurceramsoc.2021.11.012}
  {\path{doi:10.1016/j.jeurceramsoc.2021.11.012}}.

\bibitem{okuma2024synchrotron}
G.~Okuma, F.~Wakai, Synchrotron {X}-ray multiscale tomography: {V}isualization
  of heterogeneous microstructures and defects in ceramics, Journal of the
  American Ceramic Society 107~(3) (2024) 1706--1724.
\newblock \href {https://doi.org/10.1111/jace.19366}
  {\path{doi:10.1111/jace.19366}}.

\bibitem{wang2024aln}
Z.~Wang, T.~Ren, S.~Sang, F.~Qin, C.~Zhang, Experimental and numerical
  investigation on the discrete fracture property and dynamic flexural response
  of aluminum nitride ceramics, Engineering Fracture Mechanics 308 (2024)
  110384.
\newblock \href {https://doi.org/10.1016/j.engfracmech.2024.110384}
  {\path{doi:10.1016/j.engfracmech.2024.110384}}.

\bibitem{rohracker2026efficient}
M.~Rohracker, P.~Kumar, P.~Steinmann, J.~Mergheim, Efficient phase-field
  fracture simulations for fracture analysis in heterogeneous materials,
  Computational Mechanics 77~(3) (2026) 705--727.
\newblock \href {https://doi.org/10.1007/s00466-025-02685-3}
  {\path{doi:10.1007/s00466-025-02685-3}}.

\bibitem{wang2026cmame}
L.~Wang, T.~Yu, S.~Natarajan, T.~Q. Bui, A computational framework with
  gradient damage model for thermo-mechanical fatigue fracture analysis,
  Computer Methods in Applied Mechanics and Engineering 456 (2026) 118941.
\newblock \href {https://doi.org/10.1016/j.cma.2026.118941}
  {\path{doi:10.1016/j.cma.2026.118941}}.

\bibitem{gong2024thermomechanical}
Y.~Gong, Y.~Kou, Q.~Yue, X.~Zhuang, F.~Qin, Q.~Wang, T.~Rabczuk, The
  application of thermomechanically coupled phase-field models in electronic
  packaging interconnect structures, International Communications in Heat and
  Mass Transfer 159 (2024) 108033.
\newblock \href {https://doi.org/10.1016/j.icheatmasstransfer.2024.108033}
  {\path{doi:10.1016/j.icheatmasstransfer.2024.108033}}.

\bibitem{hageman2026ice}
T.~Hageman, Phase-field fracture modelling of ice: {F}rom triaxial tests to
  ice-cliff collapse, Computer Methods in Applied Mechanics and Engineering 454
  (2026) 118857.
\newblock \href {https://doi.org/10.1016/j.cma.2026.118857}
  {\path{doi:10.1016/j.cma.2026.118857}}.

\bibitem{Su2026cs}
C.~Su, D.~Lu, X.~Zhuang, T.~Rabczuk, X.~Zhou, Q.~He, X.~Du, An energy-limited
  gradient damage approach for 3{D} thermal fracture analysis, Computers \&
  Structures 321 (2026) 108084.
\newblock \href {https://doi.org/10.1016/j.compstruc.2025.108084}
  {\path{doi:10.1016/j.compstruc.2025.108084}}.

\bibitem{Ren2024CS}
H.~Ren, X.~Zhuang, H.~Zhu, T.~Rabczuk, Variational damage model: {A} novel
  consistent approach to fracture, Computers \& Structures 305 (2024) 107518.
\newblock \href {https://doi.org/10.1016/j.compstruc.2024.107518}
  {\path{doi:10.1016/j.compstruc.2024.107518}}.

\bibitem{Kumar2020jmps}
A.~Kumar, B.~Bourdin, G.~A. Francfort, O.~Lopez-Pamies, Revisiting nucleation
  in the phase-field approach to brittle fracture, Journal of the Mechanics and
  Physics of Solids 142 (2020) 104027.
\newblock \href {https://doi.org/10.1016/j.jmps.2020.104027}
  {\path{doi:10.1016/j.jmps.2020.104027}}.

\bibitem{griffith1921vi}
A.~A. Griffith, {VI. The} phenomena of rupture and flow in solids,
  Philosophical Transactions of the Royal Society of London. Series A,
  Containing Papers of a Mathematical or Physical Character 221~(582--593)
  (1921) 163--198.
\newblock \href {https://doi.org/10.1098/rsta.1921.0006}
  {\path{doi:10.1098/rsta.1921.0006}}.

\bibitem{Francfort_Marigo1998}
G.~A. Francfort, J.-J. Marigo, Revisiting brittle fracture as an energy
  minimization problem, Journal of the Mechanics and Physics of Solids 46~(8)
  (1998) 1319--1342.
\newblock \href {https://doi.org/10.1016/S0022-5096(98)00034-9}
  {\path{doi:10.1016/S0022-5096(98)00034-9}}.

\bibitem{AmbrosioTortorelli1990}
L.~Ambrosio, V.~M. Tortorelli, Approximation of functionals depending on jumps
  by elliptic functionals via {$\Gamma$}-convergence, Communications on Pure
  and Applied Mathematics 43~(8) (1990) 999--1036.
\newblock \href {https://doi.org/10.1002/cpa.3160430805}
  {\path{doi:10.1002/cpa.3160430805}}.

\bibitem{Bourdin2000}
B.~Bourdin, G.~A. Francfort, J.-J. Marigo, Numerical experiments in revisited
  brittle fracture, Journal of the Mechanics and Physics of Solids 48~(4)
  (2000) 797--826.
\newblock \href {https://doi.org/10.1016/S0022-5096(99)00028-9}
  {\path{doi:10.1016/S0022-5096(99)00028-9}}.

\bibitem{Bourdin2008}
B.~Bourdin, G.~A. Francfort, J.-J. Marigo, The Variational Approach to
  Fracture, Springer Dordrecht, 2008.

\bibitem{Miehe2010}
C.~Miehe, F.~Welschinger, M.~Hofacker, Thermodynamically consistent
  phase‐field models of fracture: {V}ariational principles and multi‐field
  {FE} implementations, International Journal for Numerical Methods in
  Engineering 83~(10) (2010) 1273--1311.
\newblock \href {https://doi.org/10.1002/nme.2861}
  {\path{doi:10.1002/nme.2861}}.

\bibitem{borden2012}
M.~J. Borden, C.~V. Verhoosel, M.~A. Scott, T.~J.~R. Hughes, C.~M. Landis, A
  phase-field description of dynamic brittle fracture, Computer Methods in
  Applied Mechanics and Engineering 217--220 (2012) 77--95.
\newblock \href {https://doi.org/10.1016/j.cma.2012.01.008}
  {\path{doi:10.1016/j.cma.2012.01.008}}.

\bibitem{Wu2017jmps}
J.-Y. Wu, A unified phase-field theory for the mechanics of damage and
  quasi-brittle failure, Journal of the Mechanics and Physics of Solids 103
  (2017) 72--99.
\newblock \href {https://doi.org/10.1016/j.jmps.2017.03.015}
  {\path{doi:10.1016/j.jmps.2017.03.015}}.

\bibitem{Wang2020cmame}
Q.~Wang, Y.~T. Feng, W.~Zhou, Y.~Cheng, G.~Ma, A phase-field model for
  mixed-mode fracture based on a unified tensile fracture criterion, Computer
  Methods in Applied Mechanics and Engineering 370 (2020) 113270.
\newblock \href {https://doi.org/10.1016/j.cma.2020.113270}
  {\path{doi:10.1016/j.cma.2020.113270}}.

\bibitem{wu2022hertzian}
J.-Y. Wu, Y.~Huang, V.~P. Nguyen, T.~K. Mandal, Crack nucleation and
  propagation in the phase-field cohesive zone model with application to
  {H}ertzian indentation fracture, International Journal of Solids and
  Structures 241 (2022) 111462.
\newblock \href {https://doi.org/10.1016/j.ijsolstr.2022.111462}
  {\path{doi:10.1016/j.ijsolstr.2022.111462}}.

\bibitem{su2023ijss}
Y.~Su, J.~Zhu, X.~Long, L.~Zhao, C.~Chen, C.~Liu, Statistical effects of pore
  features on mechanical properties and fracture behaviors of heterogeneous
  random porous materials by phase-field modeling, International Journal of
  Solids and Structures 264 (2023) 112098.
\newblock \href {https://doi.org/10.1016/j.ijsolstr.2022.112098}
  {\path{doi:10.1016/j.ijsolstr.2022.112098}}.

\bibitem{gong2025sintered}
Y.~Gong, Y.~Kou, Q.~Yue, X.~Zhuang, N.~Valizadeh, F.~Qin, Q.~Wang, T.~Rabczuk,
  A phase-field study on thermo-mechanical coupled damage evolution and failure
  mechanisms of sintered silver interconnections, Engineering Fracture
  Mechanics 320 (2025) 111039.
\newblock \href {https://doi.org/10.1016/j.engfracmech.2025.111039}
  {\path{doi:10.1016/j.engfracmech.2025.111039}}.

\bibitem{gong2026variational}
Y.~Gong, L.~Zhang, Y.~Duan, T.~An, X.~Zhuang, T.~Rabczuk, A
  variational-damage-based thermo-mechanical phase-field model for fracture
  analysis of electronic packaging structures, Engineering Fracture Mechanics
  346 (2026) 112662.
\newblock \href {https://doi.org/10.1016/j.engfracmech.2026.112662}
  {\path{doi:10.1016/j.engfracmech.2026.112662}}.

\bibitem{Zhang2024adaptive}
Q.~Zhang, Y.~Liu, N.~Nguyen-Thanh, W.~Li, S.~Li, K.~Zhou, Adaptive topology
  optimization for enhancing resistance to brittle fracture using the phase
  field model, Computer Methods in Applied Mechanics and Engineering 431 (2024)
  117237.
\newblock \href {https://doi.org/10.1016/j.cma.2024.117237}
  {\path{doi:10.1016/j.cma.2024.117237}}.

\bibitem{Kiran2025adaptive}
R.~Kiran, V.~N.~V. Hoang, X.~Chen, N.~Nguyen-Thanh, Adaptive phase-field
  modelling of brittle fracture in homogeneous piezoelectric ceramics under
  coupled electromechanical loading, Engineering Analysis with Boundary
  Elements 181 (2025) 106529.
\newblock \href {https://doi.org/10.1016/j.enganabound.2025.106529}
  {\path{doi:10.1016/j.enganabound.2025.106529}}.

\bibitem{NguyenThanh2026adaptive}
N.~Nguyen-Thanh, T.~M. Tran, V.~T.-A. Phan, R.~Kiran, T.~Rabczuk, A
  comprehensive investigation of electromechanical brittle fracture in
  functionally graded piezoceramics using an adaptive phase-field approach,
  Computers \& Structures 325 (2026) 108215.
\newblock \href {https://doi.org/10.1016/j.compstruc.2026.108215}
  {\path{doi:10.1016/j.compstruc.2026.108215}}.

\bibitem{nguyen2016complex}
T.~T. Nguyen, J.~Yvonnet, M.~Bornert, C.~Chateau, Initiation and propagation of
  complex 3{D} networks of cracks in heterogeneous quasi-brittle materials:
  {D}irect comparison between in situ testing-micro{CT} experiments and phase
  field simulations, Journal of the Mechanics and Physics of Solids 95 (2016)
  320--350.
\newblock \href {https://doi.org/10.1016/j.jmps.2016.06.004}
  {\path{doi:10.1016/j.jmps.2016.06.004}}.

\bibitem{barros2021integrated}
E.~A. Barros~de Moraes, M.~Zayernouri, M.~M. Meerschaert, An integrated
  sensitivity-uncertainty quantification framework for stochastic phase-field
  modeling of material damage, International Journal for Numerical Methods in
  Engineering 122~(5) (2021) 1352--1377.
\newblock \href {https://doi.org/10.1002/nme.6581}
  {\path{doi:10.1002/nme.6581}}.

\bibitem{gorgogianni2022jmps}
A.~Gorgogianni, J.~Eli{\'a}{\v{s}}, J.-L. Le, Mesh objective stochastic
  simulations of quasibrittle fracture, Journal of the Mechanics and Physics of
  Solids 159 (2022) 104745.
\newblock \href {https://doi.org/10.1016/j.jmps.2021.104745}
  {\path{doi:10.1016/j.jmps.2021.104745}}.

\bibitem{noii2022probabilistic}
N.~Noii, A.~Khodadadian, F.~Aldakheel, Probabilistic failure mechanisms via
  {M}onte {C}arlo simulations of complex microstructures, Computer Methods in
  Applied Mechanics and Engineering 399 (2022) 115358.
\newblock \href {https://doi.org/10.1016/j.cma.2022.115358}
  {\path{doi:10.1016/j.cma.2022.115358}}.

\bibitem{hai2022modeling}
L.~Hai, J.~Li, Modeling tensile damage and fracture of quasi-brittle materials
  using stochastic phase-field model, Theoretical and Applied Fracture
  Mechanics 118 (2022) 103283.
\newblock \href {https://doi.org/10.1016/j.tafmec.2022.103283}
  {\path{doi:10.1016/j.tafmec.2022.103283}}.

\bibitem{Wu2023}
J.-Y. Wu, J.-R. Yao, J.-L. Le, Phase-field modeling of stochastic fracture in
  heterogeneous quasi-brittle solids, Computer Methods in Applied Mechanics and
  Engineering 416 (2023) 116332.
\newblock \href {https://doi.org/10.1016/j.cma.2023.116332}
  {\path{doi:10.1016/j.cma.2023.116332}}.

\bibitem{he2022humidity}
H.~He, Q.~Qiao, T.~Xiao, J.~Yu, S.~H. Kim, Effect of humidity on friction,
  wear, and plastic deformation during nanoscratch of soda lime silica glass,
  Journal of the American Ceramic Society 105~(2) (2022) 1367--1374.
\newblock \href {https://doi.org/10.1111/jace.18147}
  {\path{doi:10.1111/jace.18147}}.

\bibitem{pan2024assessment}
Z.~Pan, J.~Yang, X.-E. Wang, C.~Zhao, Y.~Wang, Y.~Zhu, Assessment on flexural
  performance of monolithic glass considering spatial and depth characteristics
  of scratches, Engineering Fracture Mechanics 300 (2024) 109964.
\newblock \href {https://doi.org/10.1016/j.engfracmech.2024.109964}
  {\path{doi:10.1016/j.engfracmech.2024.109964}}.

\bibitem{yin2018subsurface}
J.-f. Yin, Q.~Bai, B.~Zhang, Methods for detection of subsurface damage: a
  review, Chinese Journal of Mechanical Engineering 31~(1) (2018) 41.
\newblock \href {https://doi.org/10.1186/s10033-018-0229-2}
  {\path{doi:10.1186/s10033-018-0229-2}}.

\bibitem{wang2026edge}
Z.~Wang, L.~Zhang, Y.~Gong, Effect of loading configuration and edge defect on
  the biaxial flexural behavior of annealed and chemically strengthened
  aluminosilicate glass plates, Thin-Walled Structures 226 (2026) 114927.
\newblock \href {https://doi.org/10.1016/j.tws.2026.114927}
  {\path{doi:10.1016/j.tws.2026.114927}}.

\bibitem{pan2024scratch}
Z.~Pan, J.~Yang, X.-E. Wang, D.~Xie, C.~Zhao, Scratch-induced micro-fracture
  behaviour and translational failure of glass: {A}n experimental and numerical
  study, Thin-Walled Structures 205 (2024) 112341.
\newblock \href {https://doi.org/10.1016/j.tws.2024.112341}
  {\path{doi:10.1016/j.tws.2024.112341}}.

\bibitem{johnson1986residual}
D.~Johnson-Walls, A.~Evans, D.~Marshall, M.~James, Residual stresses in
  machined ceramic surfaces, Journal of the American Ceramic Society 69~(1)
  (1986) 44--47.
\newblock \href {https://doi.org/10.1111/j.1151-2916.1986.tb04691.x}
  {\path{doi:10.1111/j.1151-2916.1986.tb04691.x}}.

\bibitem{wereszczak2014method}
A.~A. Wereszczak, M.~K. Ferber, W.~Musselwhite, Method for identifying and
  mapping flaw size distributions on glass surfaces for predicting mechanical
  response, International Journal of Applied Glass Science 5~(1) (2014) 16--21.
\newblock \href {https://doi.org/10.1111/ijag.12059}
  {\path{doi:10.1111/ijag.12059}}.

\bibitem{Tekseth2023APL}
K.~R. Tekseth, J.~Rudshaug, M.~G. Mayani, M.~N. Akram, T.~Børvik, D.~W.
  Breiby, Mapping surface flaws on float glass through fourier ptychographic
  quantitative phase imaging, Applied Physics Letters 123~(2) (2023) 021108.
\newblock \href {https://doi.org/10.1063/5.0153216}
  {\path{doi:10.1063/5.0153216}}.

\bibitem{Wu2020cmame}
J.-Y. Wu, V.~P. Nguyen, H.~Zhou, Y.~Huang, A variationally consistent
  phase-field anisotropic damage model for fracture, Computer Methods in
  Applied Mechanics and Engineering 358 (2020) 112629.
\newblock \href {https://doi.org/10.1016/j.cma.2019.112629}
  {\path{doi:10.1016/j.cma.2019.112629}}.

\bibitem{Wu2018cmame}
J.-Y. Wu, A geometrically regularized gradient-damage model with energetic
  equivalence, Computer Methods in Applied Mechanics and Engineering 328 (2018)
  612--637.
\newblock \href {https://doi.org/10.1016/j.cma.2017.09.027}
  {\path{doi:10.1016/j.cma.2017.09.027}}.

\bibitem{Le2016jam}
J.-L. Le, J.~Eli{\'a}{\v{s}}, A probabilistic crack band model for quasibrittle
  fracture, Journal of Applied Mechanics 83~(5) (2016) 051005.
\newblock \href {https://doi.org/10.1115/1.4032692}
  {\path{doi:10.1115/1.4032692}}.

\bibitem{spanos1989jem}
P.~D. Spanos, R.~Ghanem, Stochastic finite element expansion for random media,
  Journal of engineering mechanics 115~(5) (1989) 1035--1053.
\newblock \href {https://doi.org/10.1061/(ASCE)0733-9399(1989)115:5(1035)}
  {\path{doi:10.1061/(ASCE)0733-9399(1989)115:5(1035)}}.

\bibitem{phoon2002pem}
K.~Phoon, S.~Huang, S.~Quek, Implementation of {K}arhunen--{L}oeve expansion
  for simulation using a wavelet-{G}alerkin scheme, Probabilistic Engineering
  Mechanics 17~(3) (2002) 293--303.
\newblock \href {https://doi.org/10.1016/S0266-8920(02)00013-9}
  {\path{doi:10.1016/S0266-8920(02)00013-9}}.

\bibitem{ghanem2003stochastic}
R.~G. Ghanem, P.~D. Spanos, Stochastic finite elements: a spectral approach,
  Courier Corporation, 2003.

\bibitem{vovrechovsky2008}
M.~Vo{\v{r}}echovsk{\`y}, Simulation of simply cross correlated random fields
  by series expansion methods, Structural safety 30~(4) (2008) 337--363.
\newblock \href {https://doi.org/10.1016/j.strusafe.2007.05.002}
  {\path{doi:10.1016/j.strusafe.2007.05.002}}.

\bibitem{kurkjian2003jns}
C.~R. Kurkjian, P.~Gupta, R.~K. Brow, N.~Lower, The intrinsic strength and
  fatigue of oxide glasses, Journal of Non-Crystalline Solids 316~(1) (2003)
  114--124.
\newblock \href {https://doi.org/10.1016/S0022-3093(02)01943-9}
  {\path{doi:10.1016/S0022-3093(02)01943-9}}.

\bibitem{vandebroek2014}
M.~Vandebroek, C.~Louter, R.~Caspeele, F.~Ensslen, J.~Belis, Size effect model
  for the edge strength of glass with cut and ground edge finishing,
  Engineering structures 79 (2014) 96--105.
\newblock \href {https://doi.org/10.1016/j.engstruct.2014.08.004}
  {\path{doi:10.1016/j.engstruct.2014.08.004}}.

\bibitem{ahn1998basic}
Y.~Ahn, S.-S. Park, The basic study about the effect of single point grinding
  on the bending strength of brittle material, {KSME} International Journal
  12~(4) (1998) 598--605.
\newblock \href {https://doi.org/10.1007/BF02945720}
  {\path{doi:10.1007/BF02945720}}.

\bibitem{fu2014weibull}
Y.~Fu, Z.~Tao, X.~Hou, Weibull distribution of the fracture strength of 99$\%$
  alumina ceramic reshaped by cold isostatic pressing, Ceramics International
  40~(6) (2014) 7661--7667.
\newblock \href {https://doi.org/10.1016/j.ceramint.2013.12.053}
  {\path{doi:10.1016/j.ceramint.2013.12.053}}.

\bibitem{wang2021effect}
Z.~Wang, T.~Suo, A.~Manes, Effect of chemical strengthening residual stress on
  the flexural performance and fracture behavior of aluminosilicate glass,
  Engineering Fracture Mechanics 258 (2021) 108104.
\newblock \href {https://doi.org/10.1016/j.engfracmech.2021.108104}
  {\path{doi:10.1016/j.engfracmech.2021.108104}}.

\bibitem{benjeddou2020weibull}
O.~Benjeddou, Weibull statistical analysis and experimental investigation of
  size effects on tensile behavior of dry unidirectional carbon fiber sheets,
  Polymer Testing 86 (2020) 106498.
\newblock \href {https://doi.org/10.1016/j.polymertesting.2020.106498}
  {\path{doi:10.1016/j.polymertesting.2020.106498}}.

\bibitem{li2015microstructure}
Q.~Li, Z.~Wang, C.~Wu, X.~Cheng, Microstructure and mechanical properties of
  aluminum nitride co-doped with cerium oxide via hot-pressing sintering,
  Journal of Alloys and Compounds 640 (2015) 275--279.
\newblock \href {https://doi.org/10.1016/j.jallcom.2015.03.235}
  {\path{doi:10.1016/j.jallcom.2015.03.235}}.

\bibitem{xu2011effects}
F.~Xu, Z.~Zhang, X.~Shi, Y.~Tan, J.~Yang, Effects of adding yttrium nitrate on
  the mechanical properties of hot-pressed {AlN} ceramics, Journal of alloys
  and compounds 509~(35) (2011) 8688--8691.
\newblock \href {https://doi.org/10.1016/j.jallcom.2011.05.110}
  {\path{doi:10.1016/j.jallcom.2011.05.110}}.

\bibitem{sheikh2019dynamic}
M.~Z. Sheikh, W.~Zhen, S.~Tao, L.~Yulong, Z.~Fenghua, A.~Majeed, M.~Muzamil,
  U.~A. Dar, G.~Gao, Dynamic failure of un-strengthened aluminosilicate glass,
  Theoretical and Applied Fracture Mechanics 104 (2019) 102325.
\newblock \href {https://doi.org/10.1016/j.tafmec.2019.102325}
  {\path{doi:10.1016/j.tafmec.2019.102325}}.

\end{thebibliography}
\end{document}